\documentclass[a4paper,11pt]{article}

\usepackage{jheppub}
\usepackage{graphicx,tabularx}
\usepackage{amsmath, amssymb, amsthm, amsfonts, mathrsfs}
\usepackage{bm}
\usepackage[dvipsnames]{xcolor}
\usepackage{soul}
\usepackage{comment}
\usepackage{slashed}
\usepackage{braket}
\usepackage[yyyymmdd,hhmmss]{datetime}
 
\usepackage{pbox}
\usepackage{multirow}
\usepackage{tikz-cd}

\usepackage{booktabs}
\usepackage{array}
\usepackage{longtable}
\usepackage{needspace}

\title{One-Loop Renormalization of Lepton-Number-Violating Higgs Effective Field Theory with Custodial Symmetry Breaking}

\author[a]{Huayang Song}
\affiliation[a]{Particle Theory and Cosmology Group, Center for Theoretical Physics of the Universe, Institute for Basic Science (IBS), Daejeon 34126, Republic of Korea}
\emailAdd{huayangs1990@ibs.re.kr}

\abstract{We calculate the one-loop divergences of Higgs effective field theory (HEFT) with lepton-number violation (LNV) and custodial symmetry breaking at leading order (LO) using the background-field method and the super-heat-kernel expansion. We derive the functional renormalization-group equations (RGEs) for the LO Lagrangian and the beta functions of the next-to-leading-order operators with LO insertions through $\mathcal O(p^4)$ in both the lepton-number-conserving and LNV sectors. We find that Majorana interactions break custodial symmetry in the scalar metric under RG evolution even for vanishing hypercharge coupling and can generate four-lepton interactions with $|\Delta L|=4$. In the Standard Model effective field theory (SMEFT) limit, we recover the Weinberg and double-Weinberg running and selected dimension-seven contributions. Furthermore, we obtain the one-loop self-mixing of nonderivative Majorana operators with Standard Model couplings at odd canonical dimensions $d\geq9$. We also derive the dimension-ten $|\Delta L|=4$ sources from nonderivative Majorana interactions for a flat scalar metric and the direct contributions from scalar-metric deformations.}

\hypersetup{pdftitle={One-Loop Renormalization of Lepton-Number-Violating Higgs Effective Field Theory with Custodial Symmetry Breaking},pdfauthor={Huayang Song}}

\begin{document}
\maketitle
\hypersetup{pdftitle={One-Loop Renormalization of Lepton-Number-Violating Higgs Effective Field Theory with Custodial Symmetry Breaking},pdfauthor={Huayang Song}}

\section{Introduction~\label{sec:introduction}}

Neutrino oscillations imply nonzero neutrino masses, which cannot be accommodated in the renormalizable Standard Model (SM) with its minimal field content. Whether neutrinos are Dirac or Majorana particles is still unknown. In the latter case, the interactions responsible for their masses violate lepton number and may also induce neutrinoless double-beta decay and same-sign dilepton production. If the new particles responsible for lepton-number violation (LNV) are sufficiently heavy, their effects can be described by an effective field theory (EFT) with the SM particle content.

There are two commonly used EFTs at the electroweak scale, the SM effective field theory (SMEFT) and Higgs effective field theory (HEFT). In SMEFT, the Higgs field and the electroweak Goldstone bosons form a scalar doublet, while in HEFT the Higgs field is a gauge singlet and the electroweak symmetry is realized nonlinearly on the Goldstone fields~\cite{Alonso:2015fsp,Buchalla:2013rka}. The leading LNV interaction in SMEFT is the dimension-five Weinberg operator~\cite{Weinberg:1979sa}, and higher-dimensional $|\Delta L|=2$ interactions have been classified in Refs.~\cite{Babu:2001ex,deGouvea:2007qla}. In HEFT, the neutrino mass matrix and the couplings of neutrinos to different numbers of Higgs bosons are given by the Taylor coefficients of a Higgs-dependent Majorana mass function. Unlike SMEFT truncated at a given canonical dimension, HEFT allows these coefficients to be independent.

In Ref.~\cite{Ge:2026dxh}, we constructed the LNV HEFT operator basis and matched the type-II seesaw model onto HEFT at tree level. The triplet vacuum expectation value in this model generates Majorana neutrino masses through the triplet Yukawa interaction and breaks custodial symmetry in the scalar sector. A custodial-breaking scalar kinetic term can also arise at tree level in other scalar triplet extensions~\cite{Song:2025kjp,Ge:2026dxh}. To accommodate both effects, we include the custodial-breaking scalar kinetic term and the Majorana mass function at leading order (LO) in HEFT. The Wilson coefficients obtained by matching are defined at the matching scale and have to be evolved to the scales of interest using the renormalization-group equations (RGEs).

The one-loop divergences and RGEs of lepton-number-conserving (LNC) HEFT have been studied in Refs.~\cite{Guo:2015isa,Alonso:2015fsp,Alonso:2017tdy,Buchalla:2017jlu,Buchalla:2020kdh}. More general functional and geometric methods for EFT renormalization have been developed in Refs.~\cite{Helset:2022pde,Assi:2023zid,Gattus:2024ird,Assi:2025fsm,Jenkins:2023bls,Aigner:2025xyt,Fonseca:2025zjb,Fonseca:2025cls}. In SMEFT, the renormalization of the Weinberg operator and Majorana-induced contributions through dimension seven have been studied in Refs.~\cite{Chankowski:1993tx,Babu:1993qv,Antusch:2001ck,Liao:2016hru,Liao:2019tep,Chala:2021juk,DasBakshi:2023htx,Wang:2023bdw,Zhang:2023kvw,Zhang:2023ndw}. The Weinberg-operator RGE is also known at two loops~\cite{Ibarra:2024tpt}.

We follow the chiral loop expansion of HEFT~\cite{Buchalla:2013eza} and derive the RGEs induced by the LO Lagrangian through $\mathcal O(p^4)$, keeping two independent Goldstone kinetic functions and general Higgs-dependent Dirac and Majorana mass matrices. For the LNC operators, we use the conventions of Buchalla, Cat\`a and Krause (BCK)~\cite{Buchalla:2013rka,Buchalla:2012qq}, and for the $|\Delta L|=2$ and $|\Delta L|=4$ operators, those of Ref.~\cite{Ge:2026dxh}, with explicit flavor indices. In particular, we find that the Majorana interaction alone can induce custodial breaking in the scalar kinetic term and generate $|\Delta L|=4$ four-lepton operators. We also consider the SMEFT limit of our results. Besides recovering the Weinberg and double-Weinberg running and selected dimension-seven contributions, we obtain the self-mixing of nonderivative Majorana operators with SM couplings at odd canonical dimensions $d\geq9$ and contributions to the RGEs of the dimension-ten four-lepton LNV operators.

The rest of the paper is organized as follows. In Sec.~\ref{sec:setup}, we introduce the LO HEFT Lagrangian. In Secs.~\ref{sec:master-formula} and \ref{sec:complete-one-loop-divergences}, we present the method of calculation and the one-loop divergences, respectively. The RGEs for the LO Lagrangian and the next-to-leading-order (NLO) coefficients are given in Sec.~\ref{sec:RGE}, and the custodial limit and Majorana contributions are discussed in Sec.~\ref{sec:properties}. In Sec.~\ref{sec:SMEFT-limit}, we discuss the SMEFT limit and derive the higher-dimensional SMEFT contributions. We conclude in Sec.~\ref{sec:con}, with the details of the calculation given in the appendices.

\section{LNV HEFT at leading order~\label{sec:setup}}
We consider the LO HEFT Lagrangian with Higgs-dependent Dirac and Majorana mass terms and two independent Goldstone kinetic functions,
\begin{align}
    \mathcal L_2=&-\frac12\braket{G_{\mu\nu}G^{\mu\nu}}-\frac12\braket{W_{\mu\nu}W^{\mu\nu}}-\frac14 B_{\mu\nu}B^{\mu\nu}+\frac12\partial_\mu h\partial^\mu h-V(\eta) \nonumber \\
    &-\frac{v^2}{4}F_\perp(\eta)\braket{V_\mu V^\mu}-\frac{v^2}{8}\bigl[F_\parallel(\eta)-F_\perp(\eta)\bigr]\braket{TV_\mu}\braket{TV^\mu} \nonumber \\
    &+i\bar\psi_L\slashed{D}\psi_L+i\bar\psi_R\slashed{D}\psi_R-\left[\bar\psi_L U\mathcal M(\eta)\psi_R+\frac12 L_L^TC\,S\,\mathcal N(\eta)L_L+\mathrm{h.c.}\right],~\label{eq:LO-full}
\end{align}
where $G_{\mu\nu}=G_{\mu\nu}^AT_C^A$, $W_{\mu\nu}=W_{\mu\nu}^aT^a$ and $B_{\mu\nu}$ are the field strengths of $SU(3)_C$, $SU(2)_L$ and $U(1)_Y$, respectively, and $g_s,g,g'$ are the corresponding gauge couplings. The color and weak adjoint indices are $A,B,C=1,\ldots,8$ and $a,b,c=1,2,3$, respectively. The brackets $\braket{\cdots}$ denote traces over weak-isospin or color indices, as appropriate. The generators are normalized as $\braket{T_C^AT_C^B}=\delta^{AB}/2$ and $\braket{T^aT^b}=\delta^{ab}/2$, with $T^a=\sigma^a/2$, where $\sigma^a$ are the Pauli matrices acting on weak indices.

The Goldstone matrix $U=\exp(i\pi^a\sigma^a/v)$ transforms as a bi-doublet under $SU(2)_L\times SU(2)_R$. We use the dimensionless Higgs coordinate $\eta=h/v$, where $h$ is the canonically normalized Higgs field and $v$ is the electroweak scale. Primes on Higgs-dependent functions denote derivatives with respect to $\eta$ at fixed renormalization scale $\mu$. The chiral building blocks are
\begin{align}
    V_\mu\equiv(D_\mu U)U^\dagger,\qquad T\equiv U\sigma_3 U^\dagger,~\label{eq:basic-HEFT-conventions}
\end{align}
where $V_\mu$ is anti-Hermitian and $T$ is Hermitian, and both transform in the adjoint of $SU(2)_L$. With $W_\mu=W_\mu^aT^a$, the covariant derivative is
\begin{align}
    D_\mu U=\partial_\mu U+igW_\mu U-\frac{ig'}{2}B_\mu U\sigma_3.
\end{align}

The functions $F_\perp(\eta)$ and $F_\parallel(\eta)$ describe the two Goldstone directions orthogonal to $\sigma_3$ and the direction along $\sigma_3$, respectively. We assume that both functions are positive in the field-space region of interest. In unitary gauge, they determine the Higgs dependence of the charged and neutral massive gauge-boson terms. Custodial symmetry in the scalar sector requires $F_\parallel=F_\perp$. We normalize $F_\perp(0)=1$ and choose the minimum of the Higgs potential $V(\eta)$ at $\eta=0$.

The Dirac interaction is written in terms of the left- and right-handed fermions $\psi_{L,R}$, where $\mathcal M(\eta)$ denotes the Higgs-dependent Dirac mass matrix $\mathcal M_f(\eta)$ of each multiplet $f=q,\ell$, with the multiplet sum understood. To describe the Majorana interaction with the left-handed lepton doublet $L_L$, we use the charge-conjugation matrix $C$, with $\psi^c=C\bar\psi^T$, and the weak tensor
\begin{align}
    S\equiv U^*P_+U^\dagger,\qquad P_+\equiv\frac{\mathbf1+\sigma_3}{2},~\label{eq:Majorana-building-block}
\end{align}
which makes the Majorana bilinear gauge invariant. In unitary gauge, this interaction reduces to the Higgs-dependent neutrino Majorana mass term. The complex Majorana mass matrix $\mathcal N(\eta)$ satisfies $\mathcal N^T=\mathcal N$ in flavor space. While the vacuum values of the generally complex matrices $\mathcal M$ and $\mathcal N$ determine the fermion mass matrices, their higher Taylor coefficients describe independent Higgs interactions. With $\tau_\pm=(\sigma_1\pm i\sigma_2)/2$ and $\epsilon=i\sigma_2$, we have $\epsilon\tau_-=P_+$. Thus $S$ corresponds to the dressed LNV spurion of Ref.~\cite{Ge:2026dxh} with the charged scalar spurion absorbed into $\mathcal N$ and the LNV coefficients.

For $n_g$ complete fermion generations, with flavor indices $p,r,s,t=1,\ldots,n_g$, the quark and lepton fields in Eq.~\eqref{eq:LO-full} are $Q_L=(u_L,d_L)^T$, $L_L=(\nu_L,e_L)^T$, $Q_R=(u_R,d_R)^T$ and $L_R=(0,e_R)^T$. There is no right-handed neutrino. With $P_-=\mathbf1-P_+$, the Dirac mass matrices are $\mathcal M_q=P_+\mathcal M_u+P_-\mathcal M_d$ and $\mathcal M_\ell=P_-\mathcal M_e$. We use $x=u,d,\nu,e$ for the individual fermion species, with $\mathcal M_\nu=0$.
With the chiral projectors $P_{L,R}=(1\mp\gamma_5)/2$, the fermion covariant derivative is $D_\mu\psi_\chi=(\partial_\mu+ig_sG_\mu+igW_\mu P_L+ig'B_\mu Y_\chi)\psi_\chi$ for $\chi=L,R$, where $G_\mu=G_\mu^AT_C^A$ and the gluon term is absent for leptons. We take $Q=T^3+Y$ and
\begin{align}
    Y_L^q=\frac16\mathbf1,\qquad Y_R^q=\operatorname{diag}(\frac23,-\frac13),\qquad Y_L^\ell=-\frac12\mathbf1,\qquad Y_R^\ell=\operatorname{diag}(0,-1).
\end{align}
We follow the chiral loop expansion of HEFT~\cite{Buchalla:2013eza}, assigning chiral dimension one to derivatives, gauge couplings, field strengths, fermion bilinears and the Dirac and Majorana mass functions, zero to scalar and gauge fields, and two to the scalar potential. Equation~\eqref{eq:LO-full} is then of $\mathcal O(p^2)$, and we calculate the RGEs induced by its one-loop divergences at $\mathcal O(p^4)$.

\section{Calculation of the one-loop divergences~\label{sec:master-formula}}
We calculate the one-loop divergences using the background-field method and the super-heat-kernel expansion~\cite{Jack:1984vj,Neufeld:1998js,Neufeld:1998mb,Buchalla:2017jlu}. The scalar fields are expanded in geodesic coordinates~\cite{Alonso:2015fsp,Alonso:2016oah}, while the gauge and fermion fields are expanded linearly. We use dimensional regularization with $d=4-2\varepsilon$ and the $\overline{\mathrm{MS}}$ scheme.

\subsection{Background-field expansion and master formula~\label{subsec:universal-master-divergence}}
The gauge-fixed quadratic Lagrangian of fluctuations from Eq.~\eqref{eq:LO-full} can be written as
\begin{align}
    \mathcal L^{(2)}=-\frac12\varphi^I A_I{}^J\varphi_J+\sum_f\omega_f\left(\bar \chi_f B_f \chi_f+\bar \chi_f\Gamma_f^I\varphi_I+\varphi^I\bar\Gamma_{f,I}\chi_f\right),~\label{eq:quadratic-master}
\end{align}
where $\varphi^I=(\xi,a_\mu)$ and $\varphi_I=(\xi,-a^\mu)$ collect the canonically normalized scalar and gauge fluctuations (with mostly-minus spacetime signature and internal indices suppressed). For the fermion fluctuations $\chi_f$, $\omega_f=1$ for Dirac multiplets and $\omega_f=1/2$ for Majorana multiplets. The operators $A$ and $B_f$ can be parametrized as
\begin{gather}
    A=(\partial^\mu+N^\mu)(\partial_\mu+N_\mu)+Y,~\label{eq:bosonic-quadratic-operator} \\
    B_f=i\slashed{\partial}-\mathcal G_f,\qquad \mathcal G_f=(r_f+\rho_{f,\mu}\gamma^\mu)P_R+(l_f+\lambda_{f,\mu}\gamma^\mu)P_L,~\label{eq:general-quadratic-blocks}
\end{gather}
where $N_\mu$ and $Y$ are the bosonic connection and nonderivative matrix, $r_f$ and $l_f=r_f^\dagger$ are the mass matrices, and $\lambda_{f,\mu}$ and $\rho_{f,\mu}$ are the left- and right-handed fermion connections. These quantities depend on the background fields, as do the Grassmann-odd mixed vertices $\Gamma_f,\bar\Gamma_f$, which contain no derivatives on quantum fields at LO. For Majorana multiplets, $l_f^T=l_f$, $\rho_{f,\mu}=-\lambda_{f,\mu}^T$ and $\Gamma_{f,I}=C\bar\Gamma_{f,I}^T$.

Collecting the fermion operators and mixed vertices as
\begin{align}
    \mathbf B&=\operatorname{diag}(B_1,\ldots,B_n),\qquad \boldsymbol\omega=\operatorname{diag}(\omega_1,\ldots,\omega_n), \nonumber \\
    \boldsymbol\Gamma&=\begin{pmatrix}\Gamma_1\\ \vdots\\ \Gamma_n\end{pmatrix},\qquad \overline{\boldsymbol\Gamma}=\begin{pmatrix}\bar\Gamma_1&\cdots&\bar\Gamma_n\end{pmatrix},
\end{align}
we express the one-loop effective action in terms of the second-order operator
\begin{align}
    \Delta=\begin{pmatrix}
    A & \overline{\boldsymbol\Gamma}\sqrt{2\boldsymbol\omega}\,\gamma_5\mathbf B\gamma_5 \\
    -\sqrt{2\boldsymbol\omega}\,\boldsymbol\Gamma & \mathbf B\gamma_5\mathbf B\gamma_5
    \end{pmatrix},~\label{eq:graded-fluctuation-operator}
\end{align}
where $\gamma_5$ acts diagonally in multiplet space. The divergent part of the one-loop effective action is
\begin{align}
    S_{\rm eff}^{(1)}\big|_{\rm div}=\left[\frac{i}{2}\operatorname{Str}\ln\Delta+\frac{i}{2}\operatorname{Tr}_F\left[(\mathbf 1-\boldsymbol\omega)\ln(\mathbf B\gamma_5\mathbf B\gamma_5)\right]+S_{\rm gh}^{(1)}\right]_{\rm div},~\label{eq:graded-effective-action}
\end{align}
where $\operatorname{Str}=\operatorname{Tr}_B-\operatorname{Tr}_F$, with functional traces over the bosonic and fermionic fluctuations, respectively. The second term accounts for the Majorana weight in closed fermion loops, and $S_{\rm gh}^{(1)}$ denotes the ghost contribution.

For a second-order operator $\mathcal P=(\partial^\mu+\Lambda^\mu)(\partial_\mu+\Lambda_\mu)+\Sigma$, the one-loop divergence is determined by the local heat-kernel coefficient $a_2[\mathcal P]$ (up to total derivatives in the trace),
\begin{align}
    a_2[\mathcal P]=\frac1{12}\Lambda_{\mu\nu}\Lambda^{\mu\nu}+\frac12\Sigma^2,~\label{eq:local-heat-kernel-coefficient}
\end{align}
where $\Lambda_{\mu\nu}=[\partial_\mu+\Lambda_\mu,\partial_\nu+\Lambda_\nu]$. Applying this formula to the operators in Eq.~\eqref{eq:graded-effective-action}, we obtain
\begin{align}
    \mathcal L_{\rm div}^{(1)}=\frac1{32\pi^2\varepsilon}(\mathcal I_B+\mathcal I_F+\mathcal I_{BF}),~\label{eq:master-one-loop-divergence}
\end{align}
where
\begin{align}
    \mathcal I_B&=\operatorname{tr}_B\left[\frac1{12}N_{\mu\nu}N^{\mu\nu}+\frac12Y^2\right]+\mathcal I_{\rm gh},~\label{eq:bosonic-master-expanded} \\
    \mathcal I_F&=\sum_f\omega_f\operatorname{tr}_F\left[-\frac13(\lambda_{f,\mu\nu}\lambda_f^{\mu\nu}+\rho_{f,\mu\nu}\rho_f^{\mu\nu})+2D_\mu l_f D^\mu r_f-2l_fr_fl_fr_f\right],~\label{eq:fermionic-master-expanded} \\
    \mathcal I_{BF}&=\sum_f\omega_f\bar\Gamma_f\left(i\slashed{\partial}+i\slashed{N}+\frac12\gamma^\mu\mathcal G_f\gamma_\mu\right)\Gamma_f.~\label{eq:majorana-mixed-master}
\end{align}
The three terms $\mathcal I_B$, $\mathcal I_F$ and $\mathcal I_{BF}$ correspond to bosonic (including ghost), closed-fermion and mixed loops, respectively. The local trace $\operatorname{tr}_B$ runs over the bosonic fluctuation indices, while $\operatorname{tr}_F$ runs over the weak, flavor and color indices of each fermion multiplet, with the Dirac trace already evaluated in $\mathcal I_F$. For the collective Dirac mass matrix $\mathcal M$, the multiplet sum is implicit in $\operatorname{tr}_F$, while $\operatorname{tr}_f$ denotes the flavor trace alone. The corresponding field strengths and covariant derivatives are
\begin{align}
    N_{\mu\nu}&=[\partial_\mu+N_\mu,\partial_\nu+N_\nu], \nonumber \\
    i\lambda_{f,\mu\nu}&=[\partial_\mu+i\lambda_{f,\mu},\partial_\nu+i\lambda_{f,\nu}], \nonumber \\
    D_\mu l_f&=\partial_\mu l_f+i\rho_{f,\mu}l_f-il_f\lambda_{f,\mu},
\end{align}
with $\rho_{f,\mu\nu}$ and $D_\mu r_f$ obtained by interchanging $\lambda_f\leftrightarrow\rho_f$ and $l_f\leftrightarrow r_f$.

\subsection{HEFT quadratic operators~\label{subsec:quadratic-heft-blocks}}
Writing the scalar kinetic term as $\frac12 g_{ij}D_\mu\phi^i D^\mu\phi^j$, where $\phi^i=(h,\pi^a)$ and $i,j,k,l$ denote scalar coordinate indices, we introduce the one-forms $\vartheta^a$ by $U^\dagger dU=i\sigma^a\vartheta^a/2$. The field-space metric is
\begin{align}
    ds^2=g_{ij}d\phi^i d\phi^j=dh^2+\frac{v^2}{4}\left[F_\perp\big((\vartheta^1)^2+(\vartheta^2)^2\big)+F_\parallel(\vartheta^3)^2\right].~\label{eq:scalar-metric}
\end{align}
The geodesic expansion of the scalar fields about $\bar\phi^i$ is
\begin{align*}
    \phi^i=\bar\phi^i+\xi^i-\frac12\Gamma_{\rm LC}{}^i{}_{jk}(\bar\phi)\xi^j\xi^k+\mathcal O(\xi^3),
\end{align*}
where $\xi^i$ is the tangent fluctuation and $\Gamma_{\rm LC}$ is the Levi--Civita connection of $g_{ij}$. The quadratic variation of a scalar-dependent function $f(\phi)$ is $\frac12\xi^i\xi^j\nabla_i\nabla_j f$, where the second covariant derivative (known as the covariant Hessian in differential geometry) is
\begin{align}
    \nabla_i\nabla_j f=\partial_i\partial_j f-\Gamma_{\rm LC}{}^k{}_{ij}\partial_k f,~\label{eq:scalar-covariant-hessian}
\end{align}
with $\partial_i=\partial/\partial\phi^i$. For matrix-valued functions such as $U\mathcal M_f$ and $S\mathcal N$, the scalar derivatives act componentwise, with the fermion and gauge backgrounds held fixed.

The gauge interactions of the scalar fields are described by Killing vectors $t_{\mathsf A}^i$ (including the gauge couplings), where $\mathsf A$ labels the gauge generators. They satisfy $\nabla_i t_{\mathsf A j}+\nabla_j t_{\mathsf A i}=0$~\cite{Alonso:2016oah,Alonso:2017tdy,Nagai:2019tgi}. Denoting the background gauge fields and field strengths by $\mathcal A_\mu^{\mathsf A}$ and $X_{\mu\nu}^{\mathsf A}$, respectively, we write $u_\mu^i=D_\mu\bar\phi^i=\partial_\mu\bar\phi^i+\mathcal A_\mu^{\mathsf A}t_{\mathsf A}^i$. With $(\Omega_{\mu\nu})^i{}_j=[\mathcal D_\mu,\mathcal D_\nu]^i{}_j$, the covariant derivative of the scalar fluctuations and its curvature are
\begin{align}
    (\mathcal D_\mu\xi)^i&=\partial_\mu\xi^i+\Gamma_{\rm LC}{}^i{}_{kj}\partial_\mu\bar\phi^k\xi^j+\mathcal A_\mu^{\mathsf A}\nabla_j t_{\mathsf A}^i\xi^j,~\label{eq:scalar-pullback-connection} \\
    (\Omega_{\mu\nu})^i{}_j&=R^i{}_{jkl}u_\mu^ku_\nu^l+X_{\mu\nu}^{\mathsf A}\nabla_jt_{\mathsf A}^i,~\label{eq:scalar-connection-curvature}
\end{align}
where the curvature convention is $[\nabla_k,\nabla_l]Z^i=R^i{}_{jkl}Z^j$. The curvature follows from the Killing-vector identity $\nabla_k\nabla_j t_{\mathsf A}^i=R^i{}_{jkl}t_{\mathsf A}^l$.

To canonically normalize the scalar fluctuations, we use the orthonormal coframe $e^{\hat a}=e^{\hat a}_i d\phi^i$, satisfying $g_{ij}=\delta_{\hat a\hat b}e^{\hat a}_i e^{\hat b}_j$. Equation~\eqref{eq:scalar-metric} gives
\begin{align*}
    e^{\hat 0}=dh,\qquad e^{\hat 1,\hat 2}=\frac{v}{2}\sqrt{F_\perp}\,\vartheta^{1,2},\qquad e^{\hat 3}=\frac{v}{2}\sqrt{F_\parallel}\,\vartheta^3,
\end{align*}
where the hatted indices $\hat a,\hat b,\hat c,\hat d=0,1,2,3$ denote orthonormal-frame components. The fluctuation, background derivative and Killing-vector components are $\xi^{\hat a}=e^{\hat a}_i\xi^i$, $u_\mu^{\hat a}=e^{\hat a}_i u_\mu^i$ and $t_{\mathsf A\hat a}=e_{\hat a}{}^i t_{\mathsf A i}$, where $e_{\hat a}{}^i$ is the inverse vielbein. The covariant derivatives and curvature in the orthonormal frame are
\begin{align*}
    \nabla_{\hat a}f&=e_{\hat a}{}^i\nabla_i f,\qquad \nabla_{\hat a}\nabla_{\hat b} f=e_{\hat a}{}^i e_{\hat b}{}^j\nabla_i\nabla_j f, \\
    \nabla_{\hat a}t_{\mathsf A\hat b}&=e_{\hat a}{}^i e_{\hat b}{}^j\nabla_i t_{\mathsf A j},\qquad R_{\hat a\hat b\hat c\hat d}=e_{\hat a}{}^i e_{\hat b}{}^j e_{\hat c}{}^k e_{\hat d}{}^l R_{ijkl}.
\end{align*}

By $SU(2)_L$ covariance, we evaluate the tensors at $U=\mathbf1$ after taking the scalar derivatives and restore their general $U$ dependence.

To eliminate the derivative mixing between scalar and gauge fluctuations, we choose the background Feynman--'t Hooft gauge~\cite{Alonso:2017tdy,Buchalla:2017jlu,Helset:2022pde},
\begin{align}
    \mathcal L_{\rm gf}=-\frac12\big[(D_{\rm adj}^\mu a_\mu)^{\mathsf A}-t^{\mathsf A}{}_{\hat a}\xi^{\hat a}\big]\big[(D_{\rm adj}^\nu a_\nu)_{\mathsf A}-t_{\mathsf A\hat b}\xi^{\hat b}\big],~\label{eq:covariant-gauge-fixing}
\end{align}
where $D_{\rm adj,\mu}$ is the adjoint covariant derivative and $a_\mu^{\mathsf A}$ denotes the gauge fluctuations. This gauge choice leaves only nonderivative scalar--gauge mixing, so the bosonic matrices in Eq.~\eqref{eq:bosonic-quadratic-operator} have the block structure
\begin{align}
    N_\mu=\begin{pmatrix}N_{s,\mu}&0\\0&N_{g,\mu}\end{pmatrix},\qquad Y=\begin{pmatrix}Y_s&Y_{sg}\\Y_{gs}&Y_g\end{pmatrix}.~\label{eq:bosonic-block-structure}
\end{align}

For the scalar fluctuations, the connection $N_{s,\mu}$ is defined by $e^{\hat a}_i(\mathcal D_\mu\xi)^i=\partial_\mu\xi^{\hat a}+(N_{s,\mu})^{\hat a}{}_{\hat b}\xi^{\hat b}$, with the curvature in Eq.~\eqref{eq:scalar-connection-curvature} expressed in the orthonormal frame as
\begin{align*}
    (N_{s,\mu\nu})^{\hat a}{}_{\hat b}=R^{\hat a}{}_{\hat b\hat c\hat d}u_\mu^{\hat c}u_\nu^{\hat d}+X_{\mu\nu}^{\mathsf A}\nabla_{\hat b}t_{\mathsf A}^{\hat a}.
\end{align*}
The nonderivative matrix separates into the bosonic, Dirac and Majorana contributions,
\begin{align}
    (Y_s)_{\hat a\hat b}=E_{\hat a\hat b}+H^D_{\hat a\hat b}+H^M_{\hat a\hat b},~\label{eq:bosonic-hessian-geometric}
\end{align}
where the three contributions are
\begin{align}
    E_{\hat a\hat b}&=R_{\hat a\hat c\hat b\hat d}u_\mu^{\hat c}u^{\hat d\mu}+\nabla_{\hat a}\nabla_{\hat b}V+t_{\mathsf A\hat a}t_{\mathsf A\hat b},~\label{eq:bosonic-endomorphism-content} \\
    H^D_{\hat a\hat b}&=\bar\psi_L\nabla_{\hat a}\nabla_{\hat b}(U\mathcal M)\psi_R+\mathrm{h.c.},~\label{eq:dirac-mass-hessian} \\
    H^M_{\hat a\hat b}&=\frac12\big[L_L^TC\nabla_{\hat a}\nabla_{\hat b}(S\mathcal N)L_L+\mathrm{h.c.}\big],~\label{eq:majorana-mass-hessian}
\end{align}
where $E$ comes from the scalar kinetic term, potential and gauge fixing, and $H^D$ and $H^M$ come from the second covariant derivatives of the Dirac and Majorana mass terms, respectively, with the overall minus sign in the mass Lagrangian removed.

For the gauge fluctuations, $D_{\rm adj,\mu}=\partial_\mu+N_{g,\mu}$ determines the connection $(N_{g,\mu})_{\mathsf A}{}^{\mathsf B}=-g_r f^{\mathsf A\mathsf C\mathsf B}\mathcal A_\mu^{\mathsf C}$ in each gauge-group factor $r$, where $g_r$ and $f^{\mathsf A\mathsf C\mathsf B}$ are its coupling and structure constants. The gauge connection acts trivially on Lorentz indices. With the gauge-boson mass matrix $(\mathsf m_g^2)_{\mathsf A\mathsf B}=t_{\mathsf A\hat a}t_{\mathsf B}^{\hat a}$, the nonderivative gauge matrix and ghost operator are
\begin{align}
    (Y_g)^\mu{}_{\nu}&=\mathsf m_g^2\delta^\mu{}_{\nu}+2[D_{\rm adj}^\mu,D_{\rm adj,\nu}],~\label{eq:vector-hessian} \\
    A_{\rm gh}&=D_{\rm adj}^2+\mathsf m_g^2.~\label{eq:HEFT-ghost-operator}
\end{align}

The nonderivative mixing between the scalar and gauge fluctuations is
\begin{align}
    \mathcal L^{(2)}_{sg}=2\xi^{\hat a}\nabla_{\hat a} t_{\mathsf A\hat b}u_\mu^{\hat b} a^{\mathsf A\mu}.~\label{eq:scalar-vector-mixing}
\end{align}
Comparing with Eq.~\eqref{eq:quadratic-master}, we obtain the off-diagonal blocks of $Y$,
\begin{align*}
    (Y_{sg})_{\hat a}{}^{\mathsf A}{}_{\mu}=2\nabla_{\hat a} t^{\mathsf A}{}_{\hat b} u_\mu^{\hat b},\qquad (Y_{gs})_{\mathsf A}{}^{\mu\hat a}=-2\nabla^{\hat a} t_{\mathsf A\hat b}u^{\hat b\mu}.
\end{align*}
The complete expressions for $N_{s,\mu}$ and the independent scalar-manifold curvature components are collected in Appendix~\ref{subsec:scalar-geometry}, while the explicit expressions for $E$ and the second covariant derivatives of the dressed mass matrices entering $H^D$ and $H^M$ are given in Appendix~\ref{subsec:scalar-hessians}.

For quarks, we use the Dirac fluctuation $\chi_q=\delta Q_L+\delta Q_R$, with $\omega_q=1$ and $r_q=U\mathcal M_q$. To accommodate both Dirac and Majorana mass interactions in the lepton sector, we combine the independent left-handed fields into $\Xi_L=(L_L,e_R^c)^T$. The lepton mass term is $-\frac12[\Xi_L^TC\mathbf M_\ell\Xi_L+\mathrm{h.c.}]$, with the symmetric mass matrix
\begin{align}
    \mathbf M_\ell=\begin{pmatrix}
    S\mathcal N & (Un_-\mathcal M_e)^* \\
    (Un_-\mathcal M_e)^\dagger & 0
    \end{pmatrix},~\label{eq:left-Weyl-mass-matrix}
\end{align}
where $n_+=(1,0)^T$ and $n_-=(0,1)^T$. The symmetric matrix $\mathbf M_\ell$ acts on the combined weak and flavor components of $\Xi_L$. The corresponding Majorana fluctuation is $\chi_\ell=\delta\Xi_L+(\delta\Xi_L)^c$, with $\omega_\ell=1/2$ and $l_\ell=\mathbf M_\ell$~\cite{Jack:1984vj,Kramer:2019fwz,Assi:2023zid}. The explicit expressions for the fermion connections are collected in Appendix~\ref{subsec:fermion-quadratic-blocks}.

The scalar and gauge variations of the fermion quadratic operators give the mixed vertices for both multiplets,
\begin{align}
    \Gamma_{f,\hat a}&=-\big[(\nabla_{\hat a}r_f)P_R+(\nabla_{\hat a}l_f)P_L\big]\Psi_{f,\rm b}, \nonumber \\
    \Gamma_{f,\mathsf A\mu}&=-\gamma^\mu(t_{f,\mathsf A}^L P_L+t_{f,\mathsf A}^R P_R)\Psi_{f,\rm b},~\label{eq:HEFT-mixed-vertices}
\end{align}
where $\Psi_{q,\rm b}=Q_L+Q_R$ and $\Psi_{\ell,\rm b}=\Xi_L+\Xi_L^c$ are the background multiplets, $\lambda_{f,\mu}=\mathcal A_\mu^{\mathsf A}t_{f,\mathsf A}^L$ and $\rho_{f,\mu}=\mathcal A_\mu^{\mathsf A}t_{f,\mathsf A}^R$ define the gauge generators including their couplings, and $\bar\Gamma_{f,I}=\Gamma_{f,I}^\dagger\gamma^0$. In the following, we denote the background fields by the same symbols as the original fields.

\section{Complete one-loop divergences~\label{sec:complete-one-loop-divergences}}
Using the quadratic operators in Sec.~\ref{subsec:quadratic-heft-blocks}, we separate $\mathcal I_B=\mathcal I_S+\mathcal I_G$ in Eq.~\eqref{eq:master-one-loop-divergence}, where $\mathcal I_S$ contains the scalar loops and $\mathcal I_G$ the gauge, mixed scalar--gauge and ghost loops. The scalar and gauge contributions are
\begin{align}
    \mathcal I_S&=\operatorname{tr}_s\left[\frac1{12}N_{s,\mu\nu}N_s^{\mu\nu}+\frac12Y_s^2\right],~\label{eq:divergence-sector-decomposition} \\
    \mathcal I_G&=\operatorname{tr}_g\left[\frac1{12}N_{g,\mu\nu}N_g^{\mu\nu}+\frac12Y_g^2\right]+\operatorname{tr}_s(Y_{sg}Y_{gs})+\mathcal I_{\rm gh},
\end{align}
where $\operatorname{tr}_s$ runs over the scalar orthonormal-frame indices and $\operatorname{tr}_g$ over gauge and Lorentz indices. The poles in this section are given before field redefinitions and reduction by the equations of motion (EOM), with sums over fermion multiplets implicit unless shown.

\begingroup
\allowdisplaybreaks[2]
\subsection{Gauge, mixed scalar--vector, and ghost contribution}

Evaluating the gauge trace and the off-diagonal contribution $\operatorname{tr}_s(Y_{sg}Y_{gs})$, and including the complex Faddeev--Popov ghosts with weight $-2$, we obtain
\begin{align}
    \mathcal I_G=\sum_r\frac{11}{6}C_A^{(r)}g_r^2 X_{\mu\nu}^{\mathsf A_r}X^{\mathsf A_r\mu\nu}+\operatorname{tr}_{\rm adj}[(\mathsf m_g^2)^2]-4(\nabla_{\hat a} t^{\mathsf A}{}_{\hat b})(\nabla^{\hat a} t_{\mathsf A\hat c})u_\mu^{\hat b}u^{\hat c\mu},~\label{eq:gauge-ghost-geometric-pole}
\end{align}
where $C_A^{(r)}$ and $\mathsf A_r$ denote the adjoint Casimir and adjoint indices of gauge-group factor $r$, and $\operatorname{tr}_{\rm adj}$ is the trace over gauge indices. The result corresponds to the scalar-independent gauge-kinetic limit of Ref.~\cite{Helset:2022pde}. Writing $\mathcal I_G=\mathcal I_G^{\rm EW}+\mathcal I_G^{\rm QCD}$ and using the functions $\kappa_\perp,\kappa_\parallel,q,s$ defined in Eq.~\eqref{eq:connection-radial-components}, we obtain
\begin{align}
    \mathcal I_G^{\rm EW} =&\frac{22}{3}g^2\braket{W_{\mu\nu}W^{\mu\nu}} -4v^2\left[2g^2\kappa_\perp^2/4+(g^2+g'^2)\kappa_\parallel^2/4\right] \partial_\mu\eta\,\partial^\mu\eta \nonumber \\
    &+2v^2F_\perp\left[ g^2(\kappa_\perp^2/4+q^2+s^2)+g'^2(1-q)^2 \right]\braket{V_\mu V^\mu} \nonumber \\
    &-v^2\Bigg\{ F_\perp\left[g^2(\kappa_\perp^2/4+q^2+s^2)+g'^2(1-q)^2\right] \nonumber \\
    &\hspace{25mm} -F_\parallel\left[(g^2+g'^2)\kappa_\parallel^2/4+2g^2s^2\right] \Bigg\} \braket{T V_\mu}\braket{T V^\mu} \nonumber \\
    &+\frac{v^4}{16}\left[ 2g^4F_\perp^2+(g^2+g'^2)^2F_\parallel^2 \right].~\label{eq:I29G-final}
\end{align}
For the gluon and corresponding ghost loops, we obtain
\begin{align}
    \mathcal I_G^{\rm QCD} = 11g_s^2\braket{G_{\mu\nu}G^{\mu\nu}}.~\label{eq:gluon-ghost-final}
\end{align}
\subsection{Scalar-loop contribution}

Expanding $Y_s=E+H^D+H^M$ in Eq.~\eqref{eq:divergence-sector-decomposition} gives the following decomposition, where $B$, $2F$ and $4F$ denote zero, two and four background fermions, respectively, and $M$ and $\mathcal N$ label Dirac and Majorana mass insertions. Two Majorana insertions give both LNC ($0$) and $|\Delta L|=4$ terms:
\begin{align}
    \mathcal I_S =& \mathcal I_S^{B} +\mathcal I_S^{2F,M} +\mathcal I_S^{2F,\mathcal N} +\mathcal I_S^{4F,MM} +\mathcal I_S^{4F,M\mathcal N} +\mathcal I_S^{4F,\mathcal N\mathcal N;0} +\mathcal I_S^{4F,\mathcal N\mathcal N;4}.~\label{eq:I30-I31-split}
\end{align}

\subsubsection{Bosonic background terms}
Using Eqs.~\eqref{eq:curvature-components} and \eqref{eq:D-functions-final}, the bosonic scalar trace $\operatorname{tr}_s(N_{s,\mu\nu}N_s^{\mu\nu}/12+E^2/2)$ gives
\begin{align}
    \mathcal I_S^B=&\frac12(D_h^2+2D_\perp^2+D_\parallel^2) +v^2(D_\parallel R_{h\parallel}+2D_\perp R_{h\perp})\partial_\mu\eta\partial^\mu\eta \nonumber \\
    &-\frac{v^2 F_\perp}{2}(D_h R_{h\perp}+D_\parallel R_{\perp\parallel}+D_\perp R_{\perp\perp})\braket{V_\mu V^\mu} \nonumber \\
    &-\frac{v^2}{4}\Big[F_\parallel(D_hR_{h\parallel}+2D_\perp R_{\perp\parallel}) \nonumber \\
    &\qquad-F_\perp(D_h R_{h\perp}+D_\parallel R_{\perp\parallel}+D_\perp R_{\perp\perp})\Big]\braket{TV_\mu}\braket{TV^\mu} \nonumber \\
    &+\frac{v^4}{2}(2R_{h\perp}^2+R_{h\parallel}^2)(\partial_\mu\eta\partial^\mu\eta)^2 \nonumber \\
    &+\frac{v^4 F_\perp}{6}(R_{h\perp}^2+R_{\rm mix}^2-3R_{h\perp}R_{\perp\perp}-3R_{h\parallel}R_{\perp\parallel}) \times (\partial_\rho\eta\partial^\rho\eta)\braket{V_\mu V^\mu} \nonumber \\
    &+\frac{v^4}{12}\Big[F_\perp(3R_{h\perp}R_{\perp\perp}+3R_{h\parallel}R_{\perp\parallel}-R_{h\perp}^2-R_{\rm mix}^2) \nonumber \\
    &\qquad+F_\parallel(R_{h\parallel}^2+4R_{\rm mix}^2-6R_{h\perp}R_{\perp\parallel})\Big] \times(\partial_\rho\eta\partial^\rho\eta)\braket{TV_\mu}\braket{TV^\mu} \nonumber \\
    &-\frac{2v^4F_\perp}{3}(R_{h\perp}^2+7R_{\rm mix}^2)\partial_\mu\eta\partial_\nu\eta\braket{V^\mu V^\nu} \nonumber \\
    &+\frac{v^4}{3}\Big[F_\perp(R_{h\perp}^2+7R_{\rm mix}^2)-F_\parallel(R_{h\parallel}^2+R_{\rm mix}^2)\Big] \times\partial_\mu\eta\partial_\nu\eta\braket{TV^\mu}\braket{TV^\nu} \nonumber \\
    &+\frac{v^4F_\perp^2}{24}(3R_{h\perp}^2+3R_{\perp\parallel}^2-R_{\perp\perp}^2-4R_{\rm mix}^2)\braket{V_\mu V^\mu}^2 \nonumber \\
    &+\frac{v^4F_\perp}{24}\Big[F_\parallel(3R_{h\perp}R_{h\parallel}+3R_{\perp\perp}R_{\perp\parallel}-R_{\perp\parallel}^2-R_{\rm mix}^2) \nonumber \\
    &\qquad+F_\perp(R_{\perp\perp}^2+4R_{\rm mix}^2-3R_{h\perp}^2-3R_{\perp\parallel}^2)\Big] \times\braket{V_\mu V^\mu}\braket{TV_\nu}\braket{TV^\nu} \nonumber \\
    &+\frac{v^4}{32}\Big[(F_\perp R_{h\perp}-F_\parallel R_{h\parallel})^2+(F_\perp R_{\perp\perp}-F_\parallel R_{\perp\parallel})^2 \nonumber \\
    &\qquad+(F_\perp-F_\parallel)^2R_{\perp\parallel}^2-18F_\perp F_\parallel R_{\rm mix}^2\Big] \nonumber \\
    &\qquad\times(\braket{TV_\mu}\braket{TV^\mu})^2 +\frac{v^4F_\perp^2}{6}(R_{\perp\perp}^2+R_{\rm mix}^2)\braket{V_\mu V_\nu}\braket{V^\mu V^\nu} \nonumber \\
    &+\frac{v^4F_\perp}{6}\Big[F_\parallel(R_{\perp\parallel}^2+7R_{\rm mix}^2)-F_\perp(R_{\perp\perp}^2+R_{\rm mix}^2)\Big] \times\braket{TV_\mu}\braket{TV_\nu}\braket{V^\mu V^\nu} \nonumber \\
    &-\frac{v^4F_\perp\sqrt{F_\parallel}}{6}R_{\rm mix}(R_{h\parallel}+5R_{h\perp}+5R_{\perp\parallel}+R_{\perp\perp}) \nonumber \\
    &\qquad\times\partial_\mu\eta\braket{TV_\nu}\braket{T[V^\mu,V^\nu]} -\frac{g^2}{3}(\kappa_\perp^2/4+s^2)\braket{W_{\mu\nu}W^{\mu\nu}} \nonumber \\
    &-\frac{g^2}{6}(\kappa_\parallel^2/4-\kappa_\perp^2/4+q^2-s^2)\braket{TW_{\mu\nu}}\braket{TW^{\mu\nu}} \nonumber \\
    &-\frac{g'^2}{6}[\kappa_\parallel^2/4+(1-q)^2]B_{\mu\nu}B^{\mu\nu}+\frac{gg'}{3}(\kappa_\parallel^2/4+q^2-q)B_{\mu\nu}\braket{TW^{\mu\nu}} \nonumber \\
    &-\frac{2igv^2\sqrt{F_\perp}}{3}(\frac12\kappa_\perp R_{h\perp}+sR_{\rm mix})\partial_\mu\eta\braket{W^{\mu\nu}V_\nu} \nonumber \\
    &+\frac{igv^2}{3}\Big[\sqrt{F_\perp}(\frac12\kappa_\perp R_{h\perp}+sR_{\rm mix})-\sqrt{F_\parallel}(\frac12\kappa_\parallel R_{h\parallel}-2qR_{\rm mix})\Big] \nonumber \\
    &\qquad\times\partial_\mu\eta\braket{TW^{\mu\nu}}\braket{TV_\nu} \nonumber \\
    &+\frac{ig'v^2\sqrt{F_\parallel}}{3}[\frac12\kappa_\parallel R_{h\parallel}+2(1-q)R_{\rm mix}]\partial_\mu\eta B^{\mu\nu}\braket{TV_\nu} \nonumber \\
    &-\frac{igv^2\sqrt{F_\perp F_\parallel}}{6}(\frac12\kappa_\perp R_{\rm mix}+sR_{\perp\parallel})\braket{W^{\mu\nu}[V_\mu,V_\nu]} \nonumber \\
    &-\frac{igv^2}{12}\Big[F_\perp(qR_{\perp\perp}-\kappa_\parallel R_{\rm mix})-\sqrt{F_\perp F_\parallel}(\frac12\kappa_\perp R_{\rm mix}+sR_{\perp\parallel})\Big] \nonumber \\*
    &\qquad\times\braket{TW^{\mu\nu}}\braket{T[V_\mu,V_\nu]} \nonumber \\*
    &-\frac{ig'v^2F_\perp}{12}[\kappa_\parallel R_{\rm mix}+(1-q)R_{\perp\perp}]B^{\mu\nu}\braket{T[V_\mu,V_\nu]},~\label{eq:I30B-final}
\end{align}
where the commutator square has been eliminated using the $SU(2)$ identity
\begin{align}
    \braket{T[V_\mu,V_\nu]}\braket{T[V^\mu,V^\nu]} =4\Big[&\braket{V_\mu V_\nu}\braket{V^\mu V^\nu}-\braket{V_\mu V^\mu}^2 \nonumber \\
    &+\braket{V_\mu V^\mu}\braket{TV_\nu}\braket{TV^\nu}-\braket{TV_\mu}\braket{TV_\nu}\braket{V^\mu V^\nu}\Big].~\label{eq:collected-su2-identity}
\end{align}

\subsubsection{Dirac background terms}
For $\operatorname{tr}_s(EH^D)$, we define the coefficient functions in terms of the mass-derivative functions in Eq.~\eqref{eq:Dirac-Hessian-functions}, with $\mathcal D_\alpha=\mathcal D_\alpha[\mathcal M_f]$ and $\mathcal T_\alpha=\mathcal T_\alpha[\mathcal M_f]$ for $\alpha=\perp,\parallel$:
\begin{align}
    \mathcal C_{V,f}^{\mathcal M}&=-\frac{F_\perp}{2}(R_{h\perp}\mathcal M_f''+R_{\perp\perp}\mathcal D_\perp+R_{\perp\parallel}\mathcal D_\parallel), \nonumber \\
    \mathcal C_{T,f}^{\mathcal M}&=-\frac12\mathcal C_{V,f}^{\mathcal M}-\frac{F_\parallel}{4}(R_{h\parallel}\mathcal M_f''+2R_{\perp\parallel}\mathcal D_\perp), \nonumber \\
    \mathcal C_{h,f}^{\mathcal M}&=2R_{h\perp}\mathcal D_\perp+R_{h\parallel}\mathcal D_\parallel,\qquad \mathcal C_{hV,f}^{\mathcal M}=\sqrt{F_\perp}(-2R_{h\perp}\mathcal T_\perp+6R_{\rm mix}k\mathcal M_f), \nonumber \\
    \mathcal C_{hT,f}^{\mathcal M}&=-\sqrt{F_\parallel}R_{h\parallel}\mathcal T_\parallel-\frac12\mathcal C_{hV,f}^{\mathcal M},\qquad \mathcal C_{VT,f}^{\mathcal M}=\frac12\sqrt{F_\perp F_\parallel}(3R_{\rm mix}\mathcal T_\perp-R_{\perp\parallel}k\mathcal M_f).~\label{eq:dirac-scalar-coefficients-main}
\end{align}
The resulting two-fermion pole is
\begin{align}
    \mathcal I_S^{2F,M}=&\sum_f\Big\{\frac1{v^2}\bar\psi_L U(D_h\mathcal M_f''+2D_\perp\mathcal D_\perp+D_\parallel\mathcal D_\parallel)\psi_R \nonumber \\
    &+\partial_\mu\eta\partial^\mu\eta\,\bar\psi_L U\mathcal C_{h,f}^{\mathcal M}\psi_R +\braket{V_\mu V^\mu}\bar\psi_L U\mathcal C_{V,f}^{\mathcal M}\psi_R \nonumber \\
    &+\braket{TV_\mu}\braket{TV^\mu}\bar\psi_L U\mathcal C_{T,f}^{\mathcal M}\psi_R +\partial_\mu\eta\,\bar\psi_L V^\mu U\mathcal C_{hV,f}^{\mathcal M}\psi_R \nonumber \\
    &+\partial_\mu\eta\braket{TV^\mu}\bar\psi_L TU\mathcal C_{hT,f}^{\mathcal M}\psi_R +\braket{TV_\mu}\bar\psi_L[T,V^\mu]U\mathcal C_{VT,f}^{\mathcal M}\psi_R+\mathrm{h.c.}\Big\}.~\label{eq:I30-dirac-2f}
\end{align}

The four-fermion pole from $\frac12\operatorname{tr}_s[(H^D)^2]$ includes products of bilinears of different species:
\begin{align}
    v^4\mathcal I_S^{4F,MM}=&\frac12\left[\sum_f\bar\psi_L U \mathcal M_f''\psi_R+\mathrm{h.c.}\right]^2 +\left[\sum_f\bar\psi_L U \mathcal D_\perp\psi_R+\mathrm{h.c.}\right]^2 \nonumber \\
    &+\frac12\left[\sum_f\bar\psi_L U \mathcal D_\parallel\psi_R+\mathrm{h.c.}\right]^2 \nonumber \\
    &+4\sum_{a=1,2}\left[\sum_f i\bar\psi_L UT^a \mathcal T_\perp\psi_R+\mathrm{h.c.}\right]^2 \nonumber \\
    &+4\left[\sum_f i\bar\psi_L UT^3 \mathcal T_\parallel\psi_R+\mathrm{h.c.}\right]^2 \nonumber \\*
    &+4k^2\sum_{a=1,2}\left[\sum_f i\bar\psi_L UT^a\mathcal M_f\psi_R+\mathrm{h.c.}\right]^2.~\label{eq:I31-dirac-4f}
\end{align}

\subsubsection{Majorana background terms}
For the LNV two-fermion pole $\operatorname{tr}_s(EH^M)$, we use the Majorana mass derivative functions in Eq.~\eqref{eq:Majorana-Hessian-components} and define $\widetilde S=\epsilon S^\dagger\epsilon$. We obtain
\begin{align}
    \mathcal I_S^{2F,\mathcal N}=&\frac12\Big\{\frac1{v^2}L_L^TCS(D_h\mathcal N''+2D_\perp\mathcal D_\perp^{\mathcal N}+D_\parallel\mathcal D_\parallel^{\mathcal N})L_L \nonumber \\
    &+\partial_\mu\eta\partial^\mu\eta\,L_L^TCS\mathcal C_h^{\mathcal N}L_L -\braket{V_\mu V^\mu} L_L^TCS\mathcal C_V^{\mathcal N}L_L \nonumber \\
    &-\frac14\braket{TV_\mu}\braket{TV^\mu}L_L^TCS\mathcal C_T^{\mathcal N}L_L -\frac i2\partial_\mu\eta\,\braket{TV^\mu}L_L^TCS\mathcal C_{hT}^{\mathcal N}L_L \nonumber \\
    &+\partial_\mu\eta\, L_L^TCSV^\mu\mathcal C_{hV}^{\mathcal N}L_L +\braket{TV_\mu} L_L^TCSV^\mu\mathcal C_{VT}^{\mathcal N}L_L \nonumber \\
    &+2R_{\perp\perp}\braket{\epsilon SV_\mu}\braket{\epsilon SV^\mu}L_L^TC\widetilde S\mathcal N L_L+\mathrm{h.c.}\Big\}.~\label{eq:I30-majorana-2f}
\end{align}
The coefficient functions are
\begin{align}
    \mathcal C_h^{\mathcal N}&=2R_{h\perp}\mathcal D_\perp^{\mathcal N}+R_{h\parallel}\mathcal D_\parallel^{\mathcal N},\qquad \mathcal C_V^{\mathcal N}=\frac{F_\perp}{2}(R_{h\perp}\mathcal N''+R_{\perp\perp}\mathcal D_\perp^{\mathcal N}+R_{\perp\parallel}\mathcal D_\parallel^{\mathcal N}), \nonumber \\
    \mathcal C_{hV}^{\mathcal N}&=4\sqrt{F_\perp}(R_{h\perp}\mathcal T_\perp^{\mathcal N}-3R_{\rm mix}\mathcal D_m^{\mathcal N}), \nonumber \\
    \mathcal C_{VT}^{\mathcal N}&=-2\sqrt{F_\perp F_\parallel}(-R_{\perp\parallel}\mathcal D_m^{\mathcal N}+3R_{\rm mix}\mathcal T_\perp^{\mathcal N}).~\label{eq:majorana-scalar-coefficients-main}
\end{align}
\begin{align}
    \mathcal C_T^{\mathcal N}&=(-R_{h\perp}F_\perp+R_{h\parallel}F_\parallel)\mathcal N''+(-R_{\perp\perp}F_\perp+2R_{\perp\parallel}F_\parallel)\mathcal D_\perp^{\mathcal N} \nonumber \\
    &\quad-R_{\perp\parallel}F_\perp\mathcal D_\parallel^{\mathcal N}+2\mathcal C_{VT}^{\mathcal N},\qquad \mathcal C_{hT}^{\mathcal N}=i\left(4\sqrt{F_\parallel}R_{h\parallel}\mathcal T_\parallel^{\mathcal N}-\mathcal C_{hV}^{\mathcal N}\right).~\label{eq:C-majorana-2f}
\end{align}

The mixed contraction $\operatorname{tr}_s(H^D H^M)$ gives the $|\Delta L|=2$ four-fermion contribution,
\begin{align}
    v^4\mathcal I_S^{4F,M\mathcal N}=&\sum_f\Big\{\frac12\left[\bar\psi_LU\mathcal M_f''\psi_R+\mathrm{h.c.}\right](L_L^TCS\mathcal N'' L_L) \nonumber \\
    &+\left[\bar\psi_LU\mathcal D_\perp\psi_R+\mathrm{h.c.}\right](L_L^TCS\mathcal D_\perp^{\mathcal N} L_L) \nonumber \\
    &+\frac12\left[\bar\psi_LU\mathcal D_\parallel\psi_R+\mathrm{h.c.}\right](L_L^TCS\mathcal D_\parallel^{\mathcal N} L_L) \nonumber \\
    &+2\left[\bar\psi_LU\sigma_3\mathcal T_\parallel\psi_R-(\bar\psi_LU\sigma_3\mathcal T_\parallel\psi_R)^\dagger\right](L_L^TCS\mathcal T_\parallel^{\mathcal N} L_L) \nonumber \\
    &-2\left[(\bar\psi_LU\tau_+\mathcal T_\perp\psi_R)^\dagger-\bar\psi_LU\tau_-\mathcal T_\perp\psi_R\right] \times(L_L^TCU^*\sigma_1U^\dagger\mathcal T_\perp^{\mathcal N} L_L) \nonumber \\
    &-2k\left[(\bar\psi_LU\tau_+\mathcal M_f\psi_R)^\dagger-\bar\psi_LU\tau_-\mathcal M_f\psi_R\right] \nonumber \\
    &\qquad\times(L_L^TCU^*\sigma_1U^\dagger\mathcal D_m^{\mathcal N} L_L)+\mathrm{h.c.}\Big\}.~\label{eq:I31-majorana-DL2}
\end{align}

The LNC part of $\frac12\operatorname{tr}_s[(H^M)^2]$ is
\begin{align}
    \mathcal I_S^{4F,\mathcal N\mathcal N;0}=&\frac1{4v^4}\Big[ \left|L_L^TCS\mathcal N'' L_L\right|^2+2\left|L_L^TCS\mathcal D_\perp^{\mathcal N} L_L\right|^2 +\left|L_L^TCS\mathcal D_\parallel^{\mathcal N} L_L\right|^2 \nonumber \\
    &\qquad+4\left|L_L^TCU^*\sigma_1U^\dagger\mathcal T_\perp^{\mathcal N} L_L\right|^2 +8\left|L_L^TCS\mathcal T_\parallel^{\mathcal N} L_L\right|^2 \nonumber \\
    &\qquad+\frac{16}{F_\perp^2}\left|L_L^TC\widetilde S\mathcal N L_L\right|^2 +4\left|L_L^TCU^*\sigma_1U^\dagger\mathcal D_m^{\mathcal N} L_L\right|^2\Big],~\label{eq:I31-majorana-LNC}
\end{align}
where $|B|^2\equiv BB^\dagger$ for each displayed bilinear. The $|\Delta L|=4$ pole is
\begin{align}
    v^4\mathcal I_S^{4F,\mathcal N\mathcal N;4}=&\frac18(L_L^TCS\mathcal N'' L_L)^2+\frac14(L_L^TCS\mathcal D_\perp^{\mathcal N} L_L)^2 \nonumber \\
    &+\frac18(L_L^TCS\mathcal D_\parallel^{\mathcal N} L_L)^2-(L_L^TCS\mathcal T_\parallel^{\mathcal N} L_L)^2+\mathrm{h.c.}~\label{eq:I31-majorana-DL4}
\end{align}

\subsection{Closed fermion loops}

We separate the closed-fermion trace in Eq.~\eqref{eq:fermionic-master-expanded} into the gauge-curvature and mass-dependent contributions,
\begin{align}
    \mathcal I_F=\mathcal I_F^X+\mathcal I_F^M.
\end{align}
Including QCD, the first term is
\begin{align}
    \mathcal I_F^{X} =& -\frac43n_g\,g^2\braket{W_{\mu\nu}W^{\mu\nu}} \nonumber \\
    & -\frac{10}{9}n_g\,g'^2B_{\mu\nu}B^{\mu\nu} -\frac43n_g g_s^2\braket{G_{\mu\nu}G^{\mu\nu}}.~\label{eq:I32-final}
\end{align}
The mass-dependent pole is
\begin{align}
    \mathcal I_F^{M} =&2\operatorname{tr}_F(\mathcal M'^\dagger\mathcal M')(\partial_\mu\eta\partial^\mu\eta) +H_c\partial_\mu\eta\,\braket{T V^\mu} \nonumber \\
    & -\operatorname{tr}_F(\mathcal M^\dagger\mathcal M)\braket{V_\mu V^\mu} -2\operatorname{tr}_F\left[(\mathcal M^\dagger\mathcal M)^2\right] \nonumber \\
    & +\operatorname{tr}_f(\mathcal N'^\dagger\mathcal N')(\partial_\mu\eta\partial^\mu\eta) -\operatorname{tr}_f(\mathcal N^\dagger\mathcal N) \left[\braket{V_\mu V^\mu}+\frac12\braket{T V_\mu}\braket{T V^\mu}\right] \nonumber \\
    & -\operatorname{tr}_f\left[(\mathcal N^\dagger\mathcal N)^2\right].~\label{eq:I33N-final}
\end{align}
The coefficient of the Higgs--neutral-Goldstone kinetic mixing in Eq.~\eqref{eq:I33N-final} is
\begin{align}
    H_c=&2\operatorname{tr}_F[(\mathcal M'^\dagger\mathcal M-\mathcal M^\dagger\mathcal M')T^3] +\operatorname{tr}_f(\mathcal N'\mathcal N^\dagger-\mathcal N\mathcal N'^\dagger).
\end{align}
The mixed Dirac--Majorana trace vanishes:
\[
\operatorname{tr}_F[(S\mathcal N)^\dagger(S\mathcal N)\,U\mathcal M_\ell\mathcal M_\ell^\dagger U^\dagger]=0,
\]
since $S^\dagger S=UP_+U^\dagger$ and $P_+P_-=0$.

\subsection{Mixed boson--fermion contribution}

Inserting the vertices in Eq.~\eqref{eq:HEFT-mixed-vertices} into Eq.~\eqref{eq:majorana-mixed-master}, we obtain the derivative poles from the covariant derivative of the mixed vertices and the mass poles from $2(r_fP_L+l_fP_R)$. We write the mixed boson--fermion contribution as
\begin{align}
    \mathcal I_{BF} = \mathcal I_{BF}^{(0)} +\mathcal I_{BF}^{\Delta L=0} +\mathcal I_{BF}^{\Delta L=2}.~\label{eq:I34-split-final}
\end{align}
where $\mathcal I_{BF}^{(0)}$ is the contribution without Majorana insertions, and $\mathcal I_{BF}^{\Delta L=0}$ and $\mathcal I_{BF}^{\Delta L=2}$ are the additional Majorana contributions with the indicated lepton-number changes.

For a first scalar derivative $X_{\hat a}$ of a dressed mass matrix, the covariant derivative is
\begin{align}
    \mathcal D_\mu X_{\hat a}=D_\mu X_{\hat a}+(N_{s,\mu})_{\hat a}{}^{\hat b} X_{\hat b},~\label{eq:mixed-tensor-derivative}
\end{align}
where $D_\mu$ acts in the gauge representation of its argument. We define the kinetic and current matrices by
\begin{align}
    \mathcal Z[X]&=X^{\hat a\dagger}X_{\hat a}, & \mathcal J_\mu[X]&=v^2X^{\hat a\dagger}\mathcal D_\mu X_{\hat a}.
\end{align}
For $X_{\hat a}=\nabla_{\hat a}f$, with $f$ a gauge-covariant scalar-dependent mass matrix, Eq.~\eqref{eq:scalar-pullback-connection} gives
\begin{align}
    \mathcal D_\mu\nabla_{\hat a}f=u_\mu^{\hat b}\nabla_{\hat b}\nabla_{\hat a}f,~\label{eq:mixed-covariant-chain-rule}
\end{align}
so that the current can be evaluated using the first scalar derivatives and the second derivatives in Appendix~\ref{subsec:scalar-hessians}. The covariant product rule gives
\begin{align}
    \bar\psi X^{\hat a\dagger}i\slashed{\mathcal D}(X_{\hat a}\psi) =\bar\psi\mathcal Z[X]i\slashed{D}\psi +\frac{i}{v^2}\bar\psi\gamma^\mu\mathcal J_\mu[X]\psi,~\label{eq:mixed-derivative-decomposition}
\end{align}
where $\mathcal Z[X]$ is the kinetic residue and $\mathcal J_\mu[X]$ the scalar-dependent current matrix.

\subsubsection{Dirac contribution}

For the Dirac interactions, the scalar and gauge contractions give
\begin{align}
    \mathcal I_{BF}^{(0)} \equiv \mathcal I_{BF}^{S,(0)} +\mathcal I_{BF}^{V,(0)} +\mathcal I_{BF}^{V,{\rm QCD}}.
\end{align}

We write the scalar--fermion pole as $\mathcal I_{BF}^{S,(0)}=\mathcal I_D^{(0)}+\mathcal I_M^{(0)}$, where $D$ and $M$ label the derivative and internal fermion-mass contributions, respectively. We define $R_{\hat a}=\nabla_{\hat a}(U\mathcal M_f)$, whose orthonormal-frame components are
\begin{align}
    R_{\hat 0}&=\frac{U\mathcal M_f'}{v},\qquad R_{\hat 1,\hat 2}=\frac{2iUT^{1,2}\mathcal M_f}{v\sqrt{F_\perp}},\qquad R_{\hat 3}=\frac{2iUT^3\mathcal M_f}{v\sqrt{F_\parallel}}.
\end{align}
Applying Eq.~\eqref{eq:mixed-derivative-decomposition} to the two chiral components of the scalar vertex in Eq.~\eqref{eq:HEFT-mixed-vertices}, we obtain
\begin{align}
    \mathcal I_D^{(0)}=\sum_f\Big[&\bar\psi_L\mathcal Z_L^{\mathcal M}i\slashed{D}\psi_L+\bar\psi_R\mathcal Z_R^{\mathcal M}i\slashed{D}\psi_R +\frac{i}{v^2}\big(\bar\psi_L\gamma^\mu\mathcal J_{L\mu}^{\mathcal M}\psi_L+\bar\psi_R\gamma^\mu\mathcal J_{R\mu}^{\mathcal M}\psi_R\big)\Big],~\label{eq:I34-dirac-D}
\end{align}
where the left- and right-handed matrices are obtained by taking $X_{\hat a}=R_{\hat a}^\dagger$ and $R_{\hat a}$, respectively, in $\mathcal Z[X]$ and $\mathcal J_\mu[X]$, with $\mathcal M=\mathcal M_f$,
\begin{align}
    \mathcal Z_L^{\mathcal M}&=R^{\hat a}R_{\hat a}^\dagger, & \mathcal Z_R^{\mathcal M}&=(R^{\hat a})^\dagger R_{\hat a}, \nonumber \\
    \mathcal J_{L\mu}^{\mathcal M}&=v^2 R^{\hat a}\mathcal D_\mu R_{\hat a}^\dagger, & \mathcal J_{R\mu}^{\mathcal M}&=v^2(R^{\hat a})^\dagger\mathcal D_\mu R_{\hat a}.
\end{align}
Using $\sigma_1 A\sigma_1=\sigma_2 A\sigma_2$ for a weak-diagonal matrix $A$, we sum over the scalar directions and obtain
\begin{align}
    \mathcal Z_L^{\mathcal M}&=\frac1{v^2}U\left[\mathcal M'\mathcal M'^\dagger+\frac{\mathcal M\mathcal M^\dagger}{F_\parallel}+\frac{2\sigma_1\mathcal M\mathcal M^\dagger\sigma_1}{F_\perp}\right]U^\dagger, \nonumber \\
    \mathcal Z_R^{\mathcal M}&=\frac1{v^2}\left[\mathcal M'^\dagger\mathcal M'+\left(\frac2{F_\perp}+\frac1{F_\parallel}\right)\mathcal M^\dagger\mathcal M\right].~\label{eq:Z-dirac-final}
\end{align}
With the scalar connection in Eq.~\eqref{eq:I34-dirac-N}, the currents are
\begingroup\allowdisplaybreaks[1]
\begin{align}
    \mathcal J_{L\mu}^{\mathcal M}=&U\left[\mathcal M'\mathcal M''^\dagger+\frac{2\sigma_1\mathcal M\mathcal T_\perp^\dagger\sigma_1}{\sqrt{F_\perp}}+\frac{\mathcal M\mathcal T_\parallel^\dagger}{\sqrt{F_\parallel}}\right]U^\dagger\partial_\mu\eta \nonumber \\
    &-v^2\mathcal Z_L^{\mathcal M} V_\mu+\frac{F_\perp'}{2F_\perp}\left(U\mathcal M'\mathcal M^\dagger U^\dagger V_\mu+V_\mu U\mathcal M\mathcal M'^\dagger U^\dagger\right) \nonumber \\
    &+\frac1{F_\perp}U(\mathcal M\mathcal M^\dagger+\sigma_1\mathcal M\mathcal M^\dagger\sigma_1)U^\dagger V_\mu \nonumber \\
    &+\left(\frac{F_\parallel'}{4F_\parallel}-\frac{F_\perp'}{4F_\perp}\right)\braket{TV_\mu}U(\mathcal M'\mathcal M^\dagger\sigma_3+\sigma_3\mathcal M\mathcal M'^\dagger)U^\dagger \nonumber \\
    &+\frac{\braket{TV_\mu}}{2F_\perp}U\left[(4q-1)\sigma_1\mathcal M\mathcal M^\dagger\sigma_1-\mathcal M\mathcal M^\dagger\right]\sigma_3 U^\dagger.~\label{eq:I34-dirac-D-left}
\end{align}
and
\begin{align}
    \mathcal J_{R\mu}^{\mathcal M}=&\left[\mathcal M'^\dagger\mathcal M''+\frac{2\mathcal M^\dagger\mathcal T_\perp}{\sqrt{F_\perp}}+\frac{\mathcal M^\dagger\mathcal T_\parallel}{\sqrt{F_\parallel}}\right]\partial_\mu\eta \nonumber \\
    &+\mathcal M'^\dagger U^\dagger V_\mu U\mathcal M'+\left(\frac2{F_\perp}-\frac1{F_\parallel}\right)\mathcal M^\dagger U^\dagger V_\mu U\mathcal M \nonumber \\
    &-\frac{F_\perp'}{2F_\perp}\left(\mathcal M'^\dagger U^\dagger V_\mu U\mathcal M+\mathcal M^\dagger U^\dagger V_\mu U\mathcal M'\right) +\left(\frac1{F_\parallel}-\frac{F_\parallel}{F_\perp^2}\right)\braket{TV_\mu}\mathcal M^\dagger\sigma_3\mathcal M \nonumber \\
    &-\left(\frac{F_\parallel'}{4F_\parallel}-\frac{F_\perp'}{4F_\perp}\right)\braket{TV_\mu}(\mathcal M'^\dagger\sigma_3\mathcal M+\mathcal M^\dagger\sigma_3\mathcal M').~\label{eq:I34-dirac-D-right}
\end{align}
\endgroup
The terms containing the hypercharge connection cancel, while the $-v^2\mathcal Z_L^{\mathcal M}V_\mu$ term comes from differentiating $U^\dagger$.

The mass insertion in the scalar--fermion contribution gives $2[\bar\psi_L R^{\hat a}l_f R_{\hat a}\psi_R+\mathrm{h.c.}]$ for each Dirac multiplet. Summing the scalar directions, we obtain
\begin{align}
    \mathcal I_M^{(0)} =& -\frac8{v^2F_\perp}\sum_{a=1,2} \left[ \bar\psi_LUT^a\mathcal M\mathcal M^\dagger T^a\mathcal M\psi_R +\mathrm{h.c.} \right] \nonumber \\
    & -\frac8{v^2F_\parallel} \left[ \bar\psi_LUT^3\mathcal M\mathcal M^\dagger T^3\mathcal M\psi_R +\mathrm{h.c.} \right] \nonumber \\
    & +\frac2{v^2} \left[ \bar\psi_LU\mathcal M'\mathcal M^\dagger\mathcal M'\psi_R +\mathrm{h.c.} \right].~\label{eq:I34-dirac-M}
\end{align}

Using the gauge vertex in Eq.~\eqref{eq:HEFT-mixed-vertices}, the electroweak vector--fermion contribution is
\begin{align}
    \mathcal I_{BF}^{V,(0)} =& \bar\psi_L\left(\frac32g^2+2g'^2Y_L^2\right)i\slashed{D}\psi_L +\bar\psi_R\,2g'^2Y_R^2i\slashed{D}\psi_R \nonumber \\
    & -8g'^2\left[ \bar\psi_LY_LU\mathcal M Y_R\psi_R+\mathrm{h.c.} \right],~\label{eq:I34-vector-dirac}
\end{align}
and for the quark multiplet $q=Q_L+Q_R$,
\begin{align}
    \mathcal I_{BF}^{V,{\rm QCD}} = \frac83g_s^2\bar q \left[ i\slashed{D} -4\left(U\mathcal M_qP_R+\mathcal M_q^\dagger U^\dagger P_L\right) \right]q.~\label{eq:I34-QCD}
\end{align}
\subsubsection{Additional Majorana contributions~\label{subsec:majorana-mixed-div}}

For the Majorana lepton multiplet, Eqs.~\eqref{eq:majorana-mixed-master} and \eqref{eq:HEFT-mixed-vertices} give the derivative pole, modulo a total derivative,
\begin{align}
    \mathcal I_{BF,D}^{S,\ell}=&\frac12\bar\Xi_L(\nabla^{\hat a}\mathbf M_\ell)^\dagger i\slashed{\mathcal D} \big[(\nabla_{\hat a}\mathbf M_\ell)\Xi_L\big] +\frac12\overline{\Xi_L^c}(\nabla^{\hat a}\mathbf M_\ell)i\slashed{\mathcal D} \big[(\nabla_{\hat a}\mathbf M_\ell)^\dagger\Xi_L^c\big] \nonumber \\
    =&\bar\Xi_L(\nabla^{\hat a}\mathbf M_\ell)^\dagger i\slashed{\mathcal D} \big[(\nabla_{\hat a}\mathbf M_\ell)\Xi_L\big],~\label{eq:completed-lepton-derivative-pole}
\end{align}
where charge conjugation, $\mathbf M_\ell^T=\mathbf M_\ell$ and integration by parts make the two terms equal, cancelling the factor $1/2$. After subtracting the Dirac pole, the upper-left block of Eq.~\eqref{eq:completed-lepton-derivative-pole} gives the Majorana kinetic and current matrices,
\begin{align}
    \mathcal Z_L^{\mathcal N}&=[\nabla^{\hat a}(S\mathcal N)]^\dagger\nabla_{\hat a}(S\mathcal N),\qquad \mathcal J_{L\mu}^{\mathcal N}=v^2[\nabla^{\hat a}(S\mathcal N)]^\dagger\mathcal D_\mu\nabla_{\hat a}(S\mathcal N).~\label{eq:completed-lepton-normal-contraction}
\end{align}

The off-diagonal kinetic residues vanish, but the corresponding Dirac--Majorana current and its conjugate do not. The contractions entering both the $\Delta L=0$ and $|\Delta L|=2$ derivative poles are evaluated in Appendix~\ref{app:completed-lepton-contractions}. We therefore separate the Majorana derivative contribution according to lepton number,
\begin{align}
    \delta\mathcal I_{BF,D}^{(\mathcal N)} = \delta\mathcal I_{BF,D}^{\Delta L=0} +\delta\mathcal I_{BF,D}^{\Delta L=2}.
\end{align}
For the LNC part we obtain
\begin{align}
    \delta\mathcal I_{BF,D}^{\Delta L=0} =&\bar L_L\mathcal Z_L^{\mathcal N}i\slashed{D}L_L +\frac{i}{v^2}\bar L_L\gamma^\mu\mathcal J_{L\mu}^{\mathcal N}L_L,~\label{eq:I34-majorana-LNC-deriv}
\end{align}
The kinetic residue is
\begin{align}
    \mathcal Z_L^{\mathcal N}=\frac1{v^2}\left[\frac2{F_\perp}\mathcal N^\dagger\mathcal N+\Pi_+\left(\mathcal N'^\dagger\mathcal N'+\frac4{F_\parallel}\mathcal N^\dagger\mathcal N\right)\right],~\label{eq:ZN-final}
\end{align}
where $\Pi_\pm=UP_\pm U^\dagger=(\mathbf1\pm T)/2$ are the dressed weak projectors, with $\Pi_+=S^\dagger S$. The corresponding current matrix is
\begin{align}
    \mathcal J_{L\mu}^{\mathcal N}=&\Big\{\frac2{\sqrt{F_\perp}}\mathcal N^\dagger\mathcal T_\perp^{\mathcal N} +\Pi_+\big[\mathcal N'^\dagger\mathcal N''+\frac4{\sqrt{F_\parallel}}\mathcal N^\dagger\mathcal T_\parallel^{\mathcal N}\big]\Big\}\partial_\mu\eta \nonumber \\
    &-\Pi_+V_\mu\Pi_-\left[\sqrt{F_\perp}\mathcal N'^\dagger\mathcal T_\perp^{\mathcal N}+\left(\frac2{F_\perp}+\frac4{F_\parallel}\right)\mathcal N^\dagger\mathcal N\right] +\Pi_-V_\mu\Pi_+\mathcal N^\dagger\mathcal D_\perp^{\mathcal N} \nonumber \\
    &+\Big\{\Pi_+\big[-\sqrt{F_\parallel}\mathcal N'^\dagger\mathcal T_\parallel^{\mathcal N}+\mathcal N^\dagger\mathcal D_\parallel^{\mathcal N}\big] +\frac{F_\parallel-2F_\perp}{F_\perp^2}\mathcal N^\dagger\mathcal N\Big\}\braket{TV_\mu}.~\label{eq:J-majorana-final}
\end{align}
The $|\Delta L|=2$ part is
\begin{align}
    \delta\mathcal I_{BF,D}^{\Delta L=2} = \frac{1}{v^2} \left[ iL_L^TCS\gamma^\mu V_\mu UP_-\, \mathcal K_{LV}L_R +\mathrm{h.c.} \right],~\label{eq:I34-majorana-DL2-deriv}
\end{align}
where
\begin{align}
    \mathcal K_{LV}=&\mathcal N'\mathcal M_e'-\frac{F_\perp'}{2F_\perp}(\mathcal N'\mathcal M_e+\mathcal N\mathcal M_e') +\left(\frac3{F_\perp}-\frac2{F_\parallel}\right)\mathcal N\mathcal M_e.~\label{eq:KLV-final}
\end{align}

For the mass contribution, the term $2(r_\ell P_L+l_\ell P_R)$ in the mixed master formula gives the contraction $(\nabla^{\hat a}\mathbf M_\ell)\mathbf M_\ell^\dagger(\nabla_{\hat a}\mathbf M_\ell)$, whose off-diagonal and upper-left blocks yield the Dirac and Majorana mass corrections, respectively. Subtracting the ordinary Dirac contribution, we obtain the LNC contribution
\begin{align}
    \delta\mathcal I_{BF,M}^{\Delta L=0} = -\frac4{v^2F_\perp} \left[ \bar L_LUP_-\left(\mathcal N^\dagger\mathcal N\mathcal M_e\right)L_R +\mathrm{h.c.} \right].~\label{eq:I34-majorana-LNC-mass}
\end{align}
The $|\Delta L|=2$ mass contribution is
\begin{align}
    \delta\mathcal I_{BF,M}^{\Delta L=2} = \frac1{v^2} \left[ L_L^TCS\mathcal K_{\mathcal N}L_L+\mathrm{h.c.} \right],~\label{eq:I34-majorana-DL2-mass}
\end{align}
where
\begin{align}
    \mathcal K_{\mathcal N}&=\mathcal N'\mathcal N^\dagger\mathcal N'-\frac4{F_\parallel}\mathcal N\mathcal N^\dagger\mathcal N -\frac2{F_\perp}\left[\mathcal N\mathcal M_e\mathcal M_e^\dagger+(\mathcal M_e\mathcal M_e^\dagger)^T\mathcal N\right].~\label{eq:KN-final}
\end{align}
The mixed electroweak vector--fermion loop gives the final additional contribution,
\begin{align}
    \delta\mathcal I_{BF,V}^{\Delta L=2} = (g^2+g'^2) \left[ \bar L_L(S\mathcal N)^\dagger L_L^c+\mathrm{h.c.} \right].~\label{eq:I34-majorana-vector}
\end{align}
The additional Majorana poles are therefore
\begin{align}
    \mathcal I_{BF}^{\Delta L=0} &= \delta\mathcal I_{BF,D}^{\Delta L=0} +\delta\mathcal I_{BF,M}^{\Delta L=0}, \\
    \mathcal I_{BF}^{\Delta L=2} &= \delta\mathcal I_{BF,D}^{\Delta L=2} +\delta\mathcal I_{BF,M}^{\Delta L=2} +\delta\mathcal I_{BF,V}^{\Delta L=2}.~\label{eq:I34-majorana-total}
\end{align}

\endgroup

\section{One-loop renormalization-group equations~\label{sec:RGE}}

We reduce the poles in Sec.~\ref{sec:complete-one-loop-divergences} using integration by parts, the LO EOM and field redefinitions~\cite{Buchalla:2020kdh} before identifying the counterterms. For a Higgs-dependent function $X(\eta,\mu)$, we define
\begin{align}
    \dot X\equiv16\pi^2\left.\frac{\partial X}{\partial\ln\mu}\right|_\eta.~\label{eq:dot-definition}
\end{align}
For a Higgs-independent parameter $c$, $\dot c=16\pi^2dc/d\ln\mu$. The notation $\left.\dot X\right|_h$ denotes the corresponding derivative at fixed $h$.
For a Taylor expansion $X(\eta,\mu)=\sum_{n\geq0}X_n(\mu)\eta^n$, the individual coefficients obey
\begin{align}
    \dot X_n=\frac{1}{n!}\left.\frac{\partial^n\dot X}{\partial\eta^n}\right|_{\eta=0}.
\end{align}
Note that $\dot X_n$ also includes the running of the powers of $v$ in $X_n$.

\subsection{Decomposition into counterterms~\label{subsec:reduced-counterterms}}
For the operator reduction, we use the BCK LNC operators~\cite{Buchalla:2013rka,Buchalla:2012qq} and the LNV operators of Ref.~\cite{Ge:2026dxh}, with arbitrary Higgs-dependent coefficients. The BCK vector and spurion are $-iV_\mu$ and $T/2$ in our conventions, while operators with odd powers of $V_\mu$ acquire a minus sign relative to Ref.~\cite{Ge:2026dxh}. We sum the flavor indices in the order of the fermion fields over their full ranges, without additional symmetry factors. The coefficients obey the exchange and Hermiticity relations of the corresponding operators. We include self-conjugate families once and add Hermitian conjugates for the others. The $X^3Uh$ class lies beyond NLO in the BCK counting~\cite{Buchalla:2013rka}. For the LNV $L^2V$ operator, the LO-induced pole is bilinear in the Dirac and Majorana mass functions and is therefore of $\mathcal O(p^4)$.

After the field redefinitions and EOM reduction in Appendix~\ref{app:counterterm-reduction} and the four-fermion reduction in Appendix~\ref{app:LNC-beta}, we separate the LO and NLO contributions as
\begin{align}
    \mathcal L_{\rm div,red}^{(1)}=\Delta\mathcal L_2+\Delta\mathcal L_4,\qquad \Delta\mathcal L_4=\frac{\mathcal I_4^{\rm red}}{32\pi^2\varepsilon},~\label{eq:LO-NLO-div-split}
\end{align}
where the LO pole coefficients are defined by
\begin{align}
    32\pi^2\varepsilon\,\Delta\mathcal L_2=&\Gamma_V+\frac{v^2}{2}\Gamma_h\partial_\mu\eta\partial^\mu\eta+\frac{v^2}{4}\Gamma_\perp^{\rm red}\braket{V_\mu V^\mu} \nonumber \\
    &+\frac{v^2}{8}(\Gamma_\parallel^{\rm red}-\Gamma_\perp^{\rm red})\braket{TV_\mu}\braket{TV^\mu} \nonumber \\
    &+\Gamma_{WW}^{\rm red}\braket{W_{\mu\nu}W^{\mu\nu}}+\Gamma_{BB}^{\rm red}B_{\mu\nu}B^{\mu\nu}+\Gamma_{GG}^{\rm red}\braket{G_{\mu\nu}G^{\mu\nu}} \nonumber \\
    &+\left[\sum_f\bar\psi_L U\Gamma_{\mathcal M_f}^{\rm red}\psi_R+\frac12 L_L^TCS\Gamma_{\mathcal N}^{\rm red}L_L+\mathrm{h.c.}\right].~\label{eq:reduced-LO-pole}
\end{align}
We denote the Goldstone kinetic residues before gauge-EOM reduction by $\Gamma_\perp$ and $\Gamma_\parallel$, with the same normalization as $\Gamma_\perp^{\rm red}$ and $\Gamma_\parallel^{\rm red}$ in Eq.~\eqref{eq:reduced-LO-pole}.

We write the NLO Lagrangian and its reduced pole as
\begin{align}
    \mathcal L_4=\sum_i C_i(\eta)\mathcal O_i,\qquad \mathcal I_4^{\rm red}=\sum_i\Gamma_i(\eta)\mathcal O_i,~\label{eq:reduced-NLO-pole}
\end{align}
where $i$ labels the operator structures and $C_i(\eta,\mu)=\sum_{n\geq0}C_{i,n}(\mu)\eta^n$, with flavor indices suppressed.\footnote{For brevity, we often suppress the Higgs and scale arguments of the coefficient functions. Thus $C_i$ denotes the full function, not its constant term $C_{i,0}$, while $X_n$ and $C_{i,n}$ denote Taylor coefficients.} The counterterms are $\delta C_i=-\Gamma_i/(32\pi^2\varepsilon)$. In $d$ dimensions, the LO-induced pole coefficients $\Gamma_i$ have mass dimension $2\varepsilon$ higher than that of the corresponding $C_i$, with all powers of $v$ in the operator normalization taken into account. Scale independence of the bare coefficients thus gives~\cite{Buchalla:2020kdh}
\begin{align}
    \dot C_i(\eta)=-\Gamma_i(\eta).~\label{eq:NLO-compact-beta}
\end{align}
Equation~\eqref{eq:NLO-compact-beta} gives the inhomogeneous beta functions at $\mathcal O(p^4)$, without insertions of the NLO operators. The running of the individual Taylor coefficients follows by expanding about $\eta=0$.

\paragraph{Scalar-sector pole coefficients.}
Collecting the potential and diagonal scalar kinetic terms in Eqs.~\eqref{eq:I29G-final}, \eqref{eq:I30B-final} and \eqref{eq:I33N-final}, we obtain
\begin{align}
    \Gamma_h=&-2[2g^2\kappa_\perp^2+(g^2+g'^2)\kappa_\parallel^2]+2(D_\parallel R_{h\parallel}+2D_\perp R_{h\perp}) \nonumber \\
    &+\frac4{v^2}\operatorname{tr}_F(\mathcal M'^\dagger\mathcal M')+\frac2{v^2}\operatorname{tr}_f(\mathcal N'^\dagger\mathcal N'),~\label{eq:Ph-explicit} \\
    \Gamma_\perp=&2F_\perp\left[g^2\left(\kappa_\perp^2+4-3\frac{F_\parallel}{F_\perp}+\frac{F_\parallel^2}{F_\perp^2}\right)+g'^2\frac{F_\parallel^2}{F_\perp^2}\right] \nonumber \\
    &-2F_\perp(D_hR_{h\perp}+D_\parallel R_{\perp\parallel}+D_\perp R_{\perp\perp}) -\frac4{v^2}[\operatorname{tr}_F(\mathcal M^\dagger\mathcal M)+\operatorname{tr}_f(\mathcal N^\dagger\mathcal N)],~\label{eq:Gamma-perp-explicit} \\
    \Gamma_\parallel=&2F_\parallel[(g^2+g'^2)\kappa_\parallel^2+2g^2F_\parallel/F_\perp] -2F_\parallel(D_h R_{h\parallel}+2D_\perp R_{\perp\parallel}) \nonumber \\
    &-\frac4{v^2}\operatorname{tr}_F(\mathcal M^\dagger\mathcal M)-\frac8{v^2}\operatorname{tr}_f(\mathcal N^\dagger\mathcal N),~\label{eq:Gamma-parallel-explicit} \\
    \Gamma_V=&\frac{v^4}{16}[2g^4F_\perp^2+(g^2+g'^2)^2F_\parallel^2]+\frac12(D_h^2+2D_\perp^2+D_\parallel^2) \nonumber \\
    &-2\operatorname{tr}_F[(\mathcal M^\dagger\mathcal M)^2]-\operatorname{tr}_f[(\mathcal N^\dagger\mathcal N)^2].~\label{eq:Gamma-V-explicit}
\end{align}

\paragraph{Gauge equations of motion and the field-strength poles.}
After integration by parts, the field-strength poles contain terms proportional to derivatives of the gauge field strengths. Using the LO gauge EOM, we reduce these terms to Goldstone kinetic terms and fermion currents, as detailed in Appendix~\ref{app:gauge-EOM-reduction}. The resulting metric residues are
\begin{align}
    \Gamma_\perp^{\rm red}&=\Gamma_\perp+2g^2 a_W F_\perp,\qquad \Gamma_\parallel^{\rm red}=\Gamma_\parallel+\left[2g^2a_W+4(g'^2a_B-g^2a_T)\right]F_\parallel,~\label{eq:gauge-EOM-metric-residues}
\end{align}
where $a_W,a_T,a_B$ are given in Eq.~\eqref{eq:gauge-EOM-coefficients}.

\subsection{Higgs-field redefinition and renormalization of the vacuum}
The LO counterterms must preserve the canonical Higgs kinetic term, the vacuum condition $V'(0)=0$ and the normalization $F_\perp(0)=1$. The Higgs kinetic pole in Eq.~\eqref{eq:reduced-LO-pole} is removed by the redefinition
\begin{align}
    \eta\rightarrow\eta-\frac{I_h(\eta)}{32\pi^2\varepsilon}.
\end{align}
where $I_h(\eta)=\frac12\int_0^\eta ds\,\Gamma_h(s)$. We also introduce a constant vacuum shift $\widetilde\delta$ and renormalize $v^2$ as
\begin{align}
    v_0^2=v^2\left[1+\frac{\Delta\widetilde Z_\varphi}{32\pi^2\varepsilon}\right],
\end{align}
so that the bare Higgs coordinate is
\begin{align}
    \eta_0=\eta+\frac{1}{32\pi^2\varepsilon}\left[-I_h+\widetilde\delta-\frac{\eta}{2}\Delta\widetilde Z_\varphi\right].~\label{eq:eta0-complete}
\end{align}
We write $X_0(\eta_0)=X(\eta_0)+\delta X(\eta_0)$ for $X=F_\perp,F_\parallel,V,\mathcal M_f,\mathcal N$, with the dimensional-regularization scale factors understood. Expanding the bare Lagrangian in $\eta$ and retaining the factor $v^2$ in the Goldstone kinetic terms, we find from Eq.~\eqref{eq:reduced-LO-pole}
\begin{align}
    \Gamma_\alpha^{\rm red}&=32\pi^2\varepsilon\,\delta F_\alpha+F_\alpha\Delta\widetilde Z_\varphi+F_\alpha'\left(-I_h+\widetilde\delta-\frac\eta2\Delta\widetilde Z_\varphi\right),\qquad \alpha=\perp,\parallel,~\label{eq:scalar-metric-counterterm} \\
    \Gamma_X^{\rm red}&=32\pi^2\varepsilon\,\delta X+X'\left(-I_h+\widetilde\delta-\frac\eta2\Delta\widetilde Z_\varphi\right),\qquad X=V,\mathcal M_f,\mathcal N,~\label{eq:scalar-potential-counterterm}
\end{align}
where $\Gamma_V^{\rm red}=\Gamma_V$. With the signs and normalizations of these terms in $\mathcal L_2$, the simple-pole prescription gives $\dot X=32\pi^2\varepsilon\,\delta X$ at one loop for the metric, potential and mass functions. Thus,
\begin{align}
    \dot F_\alpha&=\Gamma_\alpha^{\rm red}+F_\alpha'(I_h-\widetilde\delta)-\left(F_\alpha-\frac\eta2 F_\alpha'\right)\Delta\widetilde Z_\varphi,\qquad \alpha=\perp,\parallel, \nonumber \\
    \dot X&=\Gamma_X^{\rm red}+X'\left(I_h-\widetilde\delta+\frac\eta2\Delta\widetilde Z_\varphi\right),\qquad X=V,\mathcal M_f,\mathcal N.~\label{eq:potential-mass-coordinate-running}
\end{align}
Since $I_h(0)=0$, preserving the vacuum condition, $\dot V'(0)=0$, fixes
\begin{align}
    \widetilde\delta=\frac{\Gamma_V'(0)}{V''(0)}.~\label{eq:tadpole-delta-explicit}
\end{align}
The normalization condition $\dot F_\perp(0)=0$ gives
\begin{align}
    \Delta\widetilde Z_\varphi=\Gamma_\perp^{\rm red}(0)-F_\perp'(0)\widetilde\delta,\qquad \dot{(v^2)}=v^2\Delta\widetilde Z_\varphi.~\label{eq:v-running}
\end{align}
Since $\eta=h/v$ depends on the running scale $v$, the RG derivatives at fixed $h$ and fixed $\eta$ are related by
\begin{align}
    \left.\dot X\right|_h =\dot X-\frac{\eta X'}{2}\frac{\dot{(v^2)}}{v^2} =\dot X-\frac{\eta X'}{2}\Delta\widetilde Z_\varphi .~\label{eq:fixed-h-running}
\end{align}

\subsection{Renormalization-group equations for the LO coefficient functions~\label{subsec:LO-functional-RGEs}}
\paragraph{Gauge couplings and electroweak scale.}
Absorbing the constant field-strength poles of Eqs.~\eqref{eq:gauge-ghost-geometric-pole}, \eqref{eq:I32-final} and \eqref{eq:gauge-pole-before-EOM} into the LO gauge kinetic terms, background-field gauge invariance gives
\begin{align}
    \dot g&=-g^3\left[\frac{43}{6}-\frac43n_g-2\zeta(0)\right], \nonumber \\
    \dot{g'}&=g'^3\left[\frac{20}{9}n_g+\frac16-2\zeta(0)\right],\qquad \dot g_s=-g_s^3\left(11-\frac43n_g\right).~\label{eq:gauge-beta-complete}
\end{align}
where $\zeta(0)$ is the vacuum value of the function in Eq.~\eqref{eq:zeta-definition}. Its appearance reflects our choice of absorbing the constant commutator pole into the gauge kinetic and EOM terms, as described in Appendix~\ref{app:gauge-EOM-reduction}. The running of $v^2$ is given in Eq.~\eqref{eq:v-running}.
\paragraph{Scalar sector.}
Substituting the scalar residues and the gauge-EOM coefficients into Eqs.~\eqref{eq:scalar-metric-counterterm} and \eqref{eq:scalar-potential-counterterm}, we obtain
\begin{align}
    \dot F_\perp=&\frac{g^2 F_\perp}{6}\left(13\kappa_\perp^2+46-35\frac{F_\parallel}{F_\perp}+12\frac{F_\parallel^2}{F_\perp^2}-24\zeta(0)\right)+2g'^2\frac{F_\parallel^2}{F_\perp} \nonumber \\
    &-2F_\perp(D_hR_{h\perp}+D_\parallel R_{\perp\parallel}+D_\perp R_{\perp\perp})-\frac4{v^2}[\operatorname{tr}_F(\mathcal M^\dagger\mathcal M)+\operatorname{tr}_f(\mathcal N^\dagger\mathcal N)] \nonumber \\
    &+F_\perp'(I_h-\widetilde\delta)-\left(F_\perp-\frac\eta2 F_\perp'\right)\Delta\widetilde Z_\varphi,~\label{eq:dot-Fperp} \\
    \dot F_\parallel=&\frac{g^2 F_\parallel}{6}\left(13\kappa_\parallel^2+2+20\frac{F_\parallel}{F_\perp}+\frac{F_\parallel^2}{F_\perp^2}-24\zeta(0)\right) \nonumber \\
    &+\frac{g'^2 F_\parallel}{6}\left(13\kappa_\parallel^2+\frac{F_\parallel^2}{F_\perp^2}-2+24\zeta(0)\right) \nonumber \\
    &-2F_\parallel(D_h R_{h\parallel}+2D_\perp R_{\perp\parallel})-\frac4{v^2}\operatorname{tr}_F(\mathcal M^\dagger\mathcal M)-\frac8{v^2}\operatorname{tr}_f(\mathcal N^\dagger\mathcal N) \nonumber \\
    &+F_\parallel'(I_h-\widetilde\delta)-\left(F_\parallel-\frac\eta2 F_\parallel'\right)\Delta\widetilde Z_\varphi,~\label{eq:dot-Fparallel} \\
    \dot V=&\frac{v^4}{16}[2g^4F_\perp^2+(g^2+g'^2)^2F_\parallel^2]+\frac12(D_h^2+2D_\perp^2+D_\parallel^2) \nonumber \\
    &-2\operatorname{tr}_F[(\mathcal M^\dagger\mathcal M)^2]-\operatorname{tr}_f[(\mathcal N^\dagger\mathcal N)^2] +V'\left(I_h-\widetilde\delta+\frac\eta2\Delta\widetilde Z_\varphi\right).~\label{eq:dot-potential}
\end{align}
\paragraph{Dirac and Majorana sectors.}
Including the contributions induced by the field redefinitions in Appendix~\ref{app:field-rotations}, we obtain the Dirac RGEs
\begin{align}
    \dot{\mathcal M}_f=&\frac1{v^2}(D_h\mathcal M_f''+2D_\perp\mathcal D_\perp+D_\parallel\mathcal D_\parallel) \nonumber \\*
    &+\frac1{v^2}\bigg[2\mathcal M_f'\mathcal M_f^\dagger\mathcal M_f'+\frac12\mathcal M_f'\mathcal M_f'^\dagger\mathcal M_f+\frac12\mathcal M_f\mathcal M_f'^\dagger\mathcal M_f' \nonumber \\*
    &\qquad+\left(\frac1{F_\perp}-\frac1{F_\parallel}\right)\mathcal M_f\mathcal M_f^\dagger\mathcal M_f -\frac3{F_\perp}\sigma_1\mathcal M_f\mathcal M_f^\dagger\sigma_1\mathcal M_f\bigg] \nonumber \\*
    &+\left(\frac34g^2+g'^2Y_L^2-8g_s^2\delta_{f,q}\right)\mathcal M_f+g'^2\mathcal M_fY_R^2-8g'^2Y_L\mathcal M_fY_R \nonumber \\*
    &-\frac{3\delta_{f,\ell}}{v^2F_\perp}P_-\mathcal N^\dagger\mathcal N\mathcal M_e \nonumber \displaybreak[3] \\
    &-\frac1{2v^2}\int_0^\eta dz\,\bigg[\mathcal M_f'\mathcal M_f''^\dagger-\mathcal M_f''\mathcal M_f'^\dagger +\frac{\mathcal M_f\mathcal M_f'^\dagger-\mathcal M_f'\mathcal M_f^\dagger}{F_\parallel} \nonumber \\*
    &\qquad+\frac{2\sigma_1(\mathcal M_f\mathcal M_f'^\dagger-\mathcal M_f'\mathcal M_f^\dagger)\sigma_1}{F_\perp}\bigg](z)\,\mathcal M_f(\eta) \nonumber \displaybreak[3] \\
    &+\frac{\mathcal M_f(\eta)}{2v^2}\int_0^\eta dz\,\bigg[\mathcal M_f'^\dagger\mathcal M_f''-\mathcal M_f''^\dagger\mathcal M_f' \nonumber \\*
    &\qquad+\left(\frac2{F_\perp}+\frac1{F_\parallel}\right)(\mathcal M_f^\dagger\mathcal M_f'-\mathcal M_f'^\dagger\mathcal M_f)\bigg](z) \nonumber \displaybreak[3] \\
    &-\frac{\delta_{f,\ell}P_-}{v^2}\int_0^\eta dz\,\frac{(\mathcal N^\dagger\mathcal N'-\mathcal N'^\dagger\mathcal N)(z)}{F_\perp(z)}\,\mathcal M_e(\eta) \nonumber \\*
    &-\frac2{v^2}\sigma_3\mathcal M_f(\eta)\int_0^\eta dz\,\frac{H_c(z)}{F_\parallel(z)} +\mathcal M_f'\left(I_h-\widetilde\delta+\frac\eta2\Delta\widetilde Z_\varphi\right).~\label{eq:dot-M-complete}
\end{align}
where $\delta_{f,f'}$ is the Kronecker delta on the multiplet labels and $\mathcal M_e$ is embedded in the lower weak component in products with $P_-$. The Majorana RGE is
\begin{align}
    \dot{\mathcal N}=&\frac1{v^2}(D_h\mathcal N''+2D_\perp\mathcal D_\perp^{\mathcal N}+D_\parallel\mathcal D_\parallel^{\mathcal N}) +\left(\frac72g^2+\frac52g'^2\right)\mathcal N \nonumber \\
    &+\frac1{v^2}\bigg[2\mathcal N'\mathcal N^\dagger\mathcal N' +\frac12\left((\mathcal N'^\dagger\mathcal N')^T\mathcal N+\mathcal N\mathcal N'^\dagger\mathcal N'\right) \nonumber \\
    &\qquad+\left(\frac2{F_\perp}-\frac4{F_\parallel}\right)\mathcal N\mathcal N^\dagger\mathcal N -\frac3{F_\perp}\left(\mathcal N\mathcal M_e\mathcal M_e^\dagger+(\mathcal M_e\mathcal M_e^\dagger)^T\mathcal N\right)\bigg] \nonumber \\
    &+\frac1{v^2}\Bigg\{\mathcal N(\eta)\int_0^\eta dz\,\bigg[\frac{\mathcal M_e\mathcal M_e'^\dagger-\mathcal M_e'\mathcal M_e^\dagger}{F_\perp} +\frac12(\mathcal N'^\dagger\mathcal N''-\mathcal N''^\dagger\mathcal N') \nonumber \\
    &\qquad+\left(\frac1{F_\perp}+\frac2{F_\parallel}\right)(\mathcal N^\dagger\mathcal N'-\mathcal N'^\dagger\mathcal N)\bigg](z) +\text{transp.}\Bigg\} \nonumber \\
    &+\frac4{v^2}\mathcal N(\eta)\int_0^\eta dz\,\frac{H_c(z)}{F_\parallel(z)} +\mathcal N'\left(I_h-\widetilde\delta+\frac\eta2\Delta\widetilde Z_\varphi\right).~\label{eq:dot-N-complete}
\end{align}
where $\text{transp.}$ denotes the flavor transpose of the preceding product $\mathcal N(\eta)\int dz\,[\cdots]$.

The Majorana interaction contributes to the charged-lepton mass function through the mixed scalar--fermion poles and lepton-field redefinitions, and to all Dirac mass functions through the scalar-field redefinitions. In the SMEFT limit, these contributions reproduce the double-Weinberg mixing into the dimension-six Yukawa-like operators, as shown in Sec.~\ref{sec:double-Weinberg}.

\subsection{Renormalization-group equations for the NLO coefficients~\label{sec:LNV-running}}
In the following tables, the Higgs argument is suppressed and the two-fermion matrix expressions give the $(p,r)$ entries. For the LNC operators, we group zero entries within each family, with a dash indicating that the operator expressions are not displayed. These entries refer to the LO-induced running in the adopted representatives; they do not constrain the matching coefficients. We retain the explicit LNV structures.

\subsubsection{LNC bosonic coefficients~\label{subsec:bosonic-physical-beta}}
Table~\ref{tab:bosonic-basis} gives the $UhD^4$ operators and their beta functions obtained from the four-derivative scalar pole in Eq.~\eqref{eq:I30B-final}.
\begingroup
\small
\setlength{\tabcolsep}{3pt}
\renewcommand{\arraystretch}{1.25}
\begin{longtable}{@{}>{\raggedright\arraybackslash}p{0.09\textwidth}>{\raggedright\arraybackslash}p{0.34\textwidth}>{\raggedright\arraybackslash}p{0.54\textwidth}@{}}
\caption{BCK scalar four-derivative operators and their LO-induced functional beta functions.}\label{tab:bosonic-basis}\\
\toprule $C_i(\eta)$ & $\mathcal O_i$ & $\dot C_i(\eta)$\\\midrule\endfirsthead
\toprule $C_i(\eta)$ & $\mathcal O_i$ & $\dot C_i(\eta)$\\\midrule\endhead
$C_{D1}$ & $\braket{V_\mu V^\mu}\braket{V_\nu V^\nu}$ & $\displaystyle -\frac{v^4F_\perp^2}{24}\big(3R_{h\perp}^2+3R_{\perp\parallel}^2 -R_{\perp\perp}^2-4R_{\rm mix}^2\big)$\\*[1pt]
$C_{D2}$ & $\braket{V_\mu V_\nu}\braket{V^\mu V^\nu}$ & $\displaystyle -\frac{v^4F_\perp^2}{6}(R_{\perp\perp}^2+R_{\rm mix}^2)$\\[1pt]
$C_{D3}$ & $\frac{1}{16}\big(\braket{TV_\mu}\braket{TV^\mu}\big)^2$ & $\begin{aligned}[t]&-\frac{v^4}{2}\big[(F_\perp R_{h\perp}-F_\parallel R_{h\parallel})^2 +(F_\perp R_{\perp\perp}-F_\parallel R_{\perp\parallel})^2\\
&\quad +(F_\perp-F_\parallel)^2R_{\perp\parallel}^2 -18F_\perp F_\parallel R_{\rm mix}^2\big]\end{aligned}$\\[1pt]
$C_{D4}$ & $\frac14\braket{TV_\mu}\braket{TV^\mu}\braket{V_\nu V^\nu}$ & $\begin{aligned}[t]&-\frac{v^4F_\perp}{6}\big[F_\parallel(3R_{h\perp}R_{h\parallel} +3R_{\perp\perp}R_{\perp\parallel}-R_{\perp\parallel}^2-R_{\rm mix}^2)\\
&\quad +F_\perp(R_{\perp\perp}^2+4R_{\rm mix}^2 -3R_{h\perp}^2-3R_{\perp\parallel}^2)\big]\end{aligned}$\\[1pt]
$C_{D5}$ & $\frac14\braket{TV_\mu}\braket{TV_\nu}\braket{V^\mu V^\nu}$ & $\displaystyle -\frac{2v^4F_\perp}{3}\big[F_\parallel(R_{\perp\parallel}^2+7R_{\rm mix}^2) -F_\perp(R_{\perp\perp}^2+R_{\rm mix}^2)\big]$\\[1pt]
$C_{D6}$ & $\frac18\partial_\mu\eta\,\braket{TV_\nu}\braket{T[V^\mu,V^\nu]}$ & $\displaystyle \frac{4v^4F_\perp\sqrt{F_\parallel}}{3}R_{\rm mix}(R_{h\parallel}+5R_{h\perp} +5R_{\perp\parallel}+R_{\perp\perp})$\\[1pt]
$C_{D7}$ & $-\partial_\mu\eta\,\partial^\mu\eta\,\braket{V_\nu V^\nu}$ & $\displaystyle \frac{v^4F_\perp}{6}(R_{h\perp}^2+R_{\rm mix}^2 -3R_{h\perp}R_{\perp\perp}-3R_{h\parallel}R_{\perp\parallel})$\\[1pt]
$C_{D8}$ & $-\partial_\mu\eta\,\partial_\nu\eta\,\braket{V^\mu V^\nu}$ & $\displaystyle -\frac{2v^4F_\perp}{3}(R_{h\perp}^2+7R_{\rm mix}^2)$\\[1pt]
$C_{D9}$ & $-\frac14\partial_\mu\eta\,\partial^\mu\eta\,\braket{TV_\nu}\braket{TV^\nu}$ & $\begin{aligned}[t]&\frac{v^4}{3}\big[F_\perp(3R_{h\perp}R_{\perp\perp} +3R_{h\parallel}R_{\perp\parallel}-R_{h\perp}^2-R_{\rm mix}^2)\\
&\quad +F_\parallel(R_{h\parallel}^2+4R_{\rm mix}^2 -6R_{h\perp}R_{\perp\parallel})\big]\end{aligned}$\\[1pt]
$C_{D10}$ & $-\frac14\partial_\mu\eta\,\partial_\nu\eta\,\braket{TV^\mu}\braket{TV^\nu}$ & $\displaystyle \frac{4v^4}{3}\big[F_\perp(R_{h\perp}^2+7R_{\rm mix}^2) -F_\parallel(R_{h\parallel}^2+R_{\rm mix}^2)\big]$\\[1pt]
$C_{D11}$ & $\big(\partial_\mu\eta\,\partial^\mu\eta\big)^2$ & $\displaystyle -\frac{v^4}{2}(2R_{h\perp}^2+R_{h\parallel}^2)$\\*[1pt]
$C_{D12\text{--}15}$ & --- & $0$\\[1pt]
\bottomrule\end{longtable}
\endgroup
Table~\ref{tab:bosonic-field-strength-RGE} gives the field-strength beta functions.
\begingroup
\small
\setlength{\tabcolsep}{3pt}
\renewcommand{\arraystretch}{1.35}
\begin{longtable}{@{}>{\raggedright\arraybackslash}p{0.23\textwidth}>{\raggedright\arraybackslash}p{0.42\textwidth}>{\raggedright\arraybackslash}p{0.3\textwidth}@{}}
\caption{Bosonic field-strength operators and their beta functions after gauge-EOM and kinetic reduction.}\label{tab:bosonic-field-strength-RGE}\\
\toprule $C_i(\eta)$ & $\mathcal O_i$ & $\dot C_i(\eta)$\\\midrule\endfirsthead
\toprule $C_i(\eta)$ & $\mathcal O_i$ & $\dot C_i(\eta)$\\\midrule\endhead
$C_{XU7}$ & $-ig'B^{\mu\nu}\braket{T[V_\mu,V_\nu]}/2$ & $2[\zeta(\eta)-\zeta(0)]$\\*[2pt]
$C_{XU8}$ & $-ig\braket{W^{\mu\nu}[V_\mu,V_\nu]}$ & $-2[\zeta(\eta)-\zeta(0)]$\\[2pt]
$C_{Xh1\text{--}6}$ & --- & $0$\\*[2pt]
$C_{XU1\text{--}6,9\text{--}12}$ & --- & $0$\\[2pt]
\bottomrule\end{longtable}
\endgroup
\subsubsection{LNC two-fermion coefficients}
\paragraph{Vector currents.}
We obtain the vector-current beta functions from the mixed boson--fermion and gauge-EOM poles, including the field-redefinition contributions, using the projection in Appendix~\ref{app:current-reduction}.
In Table~\ref{tab:LNC-vector-RGE}, the sums over $x$ run over $u,d$ for quarks and $\nu,e$ for leptons, with $s_u=s_\nu=+1$ and $s_d=s_e=-1$. The Majorana contributions to $\dot C_{\psi V7}$, $\dot C_{\psi V8}$ and $\dot C_{\psi V9}$ are added from Table~\ref{tab:LNC-vector-Majorana-RGE}.
\begingroup
\small
\setlength{\tabcolsep}{3pt}
\renewcommand{\arraystretch}{1.35}
\begin{longtable}{@{}>{\raggedright\arraybackslash}p{0.10\textwidth}>{\raggedright\arraybackslash}p{0.29\textwidth}>{\raggedright\arraybackslash}p{0.58\textwidth}@{}}
\caption{Dirac and gauge contributions to the LNC vector-current beta functions.}\label{tab:LNC-vector-RGE}\\
\toprule $C_i^{pr}(\eta)$ & $\mathcal O_i^{pr}$ & $\left.\dot C_i^{pr}(\eta)\right|_{D,g}$\\\midrule\endfirsthead
\toprule $C_i^{pr}(\eta)$ & $\mathcal O_i^{pr}$ & $\left.\dot C_i^{pr}(\eta)\right|_{D,g}$\\\midrule\endhead
$C_{\psi V1}$ & $\frac i2(\bar Q_{Lp}\gamma^\mu Q_{Lr})\braket{TV_\mu}$ & $\begin{aligned}[t]&\textstyle -\frac23g'^2a_B\mathbf1+\frac{1}{2v^2}\sum_x s_x\Big[ \mathcal M_x'\mathcal M_x'^\dagger +\left(\frac1{F_\parallel}+\frac{2(F_\perp-F_\parallel)}{F_\perp^2}\right)\\
&\textstyle \quad \times\mathcal M_x\mathcal M_x^\dagger -\frac{F_\parallel'}{2F_\parallel}(\mathcal M_x'\mathcal M_x^\dagger +\mathcal M_x\mathcal M_x'^\dagger)\Big]\end{aligned}$\\*[2pt]
$C_{\psi V2}$ & $\frac i4(\bar Q_{Lp}\gamma^\mu TQ_{Lr})\braket{TV_\mu}$ & $\begin{aligned}[t]&(2g^2a_W-4g^2a_T)\mathbf1 +\frac{1}{v^2}\sum_x\Big[\mathcal M_x'\mathcal M_x'^\dagger\\
&\quad +\left(\frac1{F_\parallel}-\frac{2(F_\perp-F_\parallel)}{F_\perp^2}\right) \times\mathcal M_x\mathcal M_x^\dagger\\
&\quad -\frac{F_\parallel'}{2F_\parallel}(\mathcal M_x'\mathcal M_x^\dagger +\mathcal M_x\mathcal M_x'^\dagger)\Big]\end{aligned}$\\[2pt]
$C_{\psi V3}$ & $\begin{aligned}[t]&i(\bar Q_{Lp}\gamma^\mu U\tau_+U^\dagger Q_{Lr})\\
&\quad\braket{U\tau_-U^\dagger V_\mu}\end{aligned}$ & $\begin{aligned}[t]&g^2a_W\mathbf1 +\frac1{2v^2}\Big[\sum_x(\mathcal M_x'\mathcal M_x'^\dagger +\mathcal M_x\mathcal M_x^\dagger/F_\parallel)\\
&\quad -\frac{F_\perp'}{F_\perp}(\mathcal M_u'\mathcal M_u^\dagger +\mathcal M_d\mathcal M_d'^\dagger)\Big]\\
&\quad -\frac1{2v^2}\int_0^\eta dz\,\sum_x s_x\Big[ \mathcal M_x'\mathcal M_x''^\dagger-\mathcal M_x''\mathcal M_x'^\dagger\\
&\quad +\left(\frac1{F_\parallel}-\frac2{F_\perp}\right) \times(\mathcal M_x\mathcal M_x'^\dagger -\mathcal M_x'\mathcal M_x^\dagger)\Big](z)\end{aligned}$\\[2pt]
$C_{\psi V4}$ & $\frac i2(\bar u_{Rp}\gamma^\mu u_{Rr})\braket{TV_\mu}$ & $\begin{aligned}[t]&-\frac83g'^2a_B\mathbf1 -\frac1{v^2}\Big[\mathcal M_u'^\dagger\mathcal M_u' +\left(\frac2{F_\perp}+\frac1{F_\parallel}-\frac{2F_\parallel}{F_\perp^2}\right)\\
&\quad \times\mathcal M_u^\dagger\mathcal M_u -\frac{F_\parallel'}{2F_\parallel}(\mathcal M_u'^\dagger\mathcal M_u +\mathcal M_u^\dagger\mathcal M_u')\Big]\end{aligned}$\\[2pt]
$C_{\psi V5}$ & $\frac i2(\bar d_{Rp}\gamma^\mu d_{Rr})\braket{TV_\mu}$ & $\begin{aligned}[t]&\frac43g'^2a_B\mathbf1 +\frac1{v^2}\Big[\mathcal M_d'^\dagger\mathcal M_d' +\left(\frac2{F_\perp}+\frac1{F_\parallel}-\frac{2F_\parallel}{F_\perp^2}\right)\\
&\quad \times\mathcal M_d^\dagger\mathcal M_d -\frac{F_\parallel'}{2F_\parallel}(\mathcal M_d'^\dagger\mathcal M_d +\mathcal M_d^\dagger\mathcal M_d')\Big]\end{aligned}$\\[2pt]
$C_{\psi V6}$ & $\begin{aligned}[t]&i(\bar u_{Rp}\gamma^\mu d_{Rr})\\
&\quad\braket{U\tau_-U^\dagger V_\mu}\end{aligned}$ & $\begin{aligned}[t]&-\frac{1}{v^2}\Big[\mathcal M_u'^\dagger\mathcal M_d' +\left(\frac2{F_\perp}-\frac1{F_\parallel}\right)\mathcal M_u^\dagger\mathcal M_d\\
&\quad -\frac{F_\perp'}{2F_\perp}(\mathcal M_u'^\dagger\mathcal M_d +\mathcal M_u^\dagger\mathcal M_d')\Big]\end{aligned}$\\[2pt]
$C_{\psi V7}$ & $\frac i2(\bar L_{Lp}\gamma^\mu L_{Lr})\braket{TV_\mu}$ & $\begin{aligned}[t]&\textstyle 2g'^2a_B\mathbf1+\frac{1}{2v^2}\sum_x s_x\Big[ \mathcal M_x'\mathcal M_x'^\dagger +\left(\frac1{F_\parallel}+\frac{2(F_\perp-F_\parallel)}{F_\perp^2}\right)\\
&\textstyle \quad \times\mathcal M_x\mathcal M_x^\dagger -\frac{F_\parallel'}{2F_\parallel}(\mathcal M_x'\mathcal M_x^\dagger +\mathcal M_x\mathcal M_x'^\dagger)\Big]\end{aligned}$\\[2pt]
$C_{\psi V8}$ & $\frac i4(\bar L_{Lp}\gamma^\mu TL_{Lr})\braket{TV_\mu}$ & $\begin{aligned}[t]&(2g^2a_W-4g^2a_T)\mathbf1 +\frac{1}{v^2}\sum_x\Big[\mathcal M_x'\mathcal M_x'^\dagger\\
&\quad +\left(\frac1{F_\parallel}-\frac{2(F_\perp-F_\parallel)}{F_\perp^2}\right) \times\mathcal M_x\mathcal M_x^\dagger\\
&\quad -\frac{F_\parallel'}{2F_\parallel}(\mathcal M_x'\mathcal M_x^\dagger +\mathcal M_x\mathcal M_x'^\dagger)\Big]\end{aligned}$\\[2pt]
$C_{\psi V9}$ & $\begin{aligned}[t]&i(\bar L_{Lp}\gamma^\mu U\tau_+U^\dagger L_{Lr})\\
&\quad\braket{U\tau_-U^\dagger V_\mu}\end{aligned}$ & $\begin{aligned}[t]&g^2a_W\mathbf1 +\frac1{2v^2}\Big[\sum_x(\mathcal M_x'\mathcal M_x'^\dagger +\mathcal M_x\mathcal M_x^\dagger/F_\parallel)\\
&\quad -\frac{F_\perp'}{F_\perp}\mathcal M_e\mathcal M_e'^\dagger\Big]\\
&\quad -\frac1{2v^2}\int_0^\eta dz\,\sum_x s_x\Big[ \mathcal M_x'\mathcal M_x''^\dagger-\mathcal M_x''\mathcal M_x'^\dagger\\
&\quad +\left(\frac1{F_\parallel}-\frac2{F_\perp}\right) \times(\mathcal M_x\mathcal M_x'^\dagger -\mathcal M_x'\mathcal M_x^\dagger)\Big](z)\end{aligned}$\\*[2pt]
$C_{\psi V10}$ & $\frac i2(\bar e_{Rp}\gamma^\mu e_{Rr})\braket{TV_\mu}$ & $\begin{aligned}[t]&4g'^2a_B\mathbf1 +\frac1{v^2}\Big[\mathcal M_e'^\dagger\mathcal M_e' +\left(\frac2{F_\perp}+\frac1{F_\parallel}-\frac{2F_\parallel}{F_\perp^2}\right)\\
&\quad \times\mathcal M_e^\dagger\mathcal M_e -\frac{F_\parallel'}{2F_\parallel}(\mathcal M_e'^\dagger\mathcal M_e +\mathcal M_e^\dagger\mathcal M_e')\Big]\end{aligned}$\\[2pt]
\bottomrule\end{longtable}
\endgroup
\Needspace{0.29\textheight}
\begingroup
\small
\setlength{\tabcolsep}{3pt}
\renewcommand{\arraystretch}{1.35}
\begin{longtable}{@{}>{\raggedright\arraybackslash}p{0.10\textwidth}>{\raggedright\arraybackslash}p{0.29\textwidth}>{\raggedright\arraybackslash}p{0.58\textwidth}@{}}
\caption{Additional Majorana contributions to the LNC vector-current beta functions.}\label{tab:LNC-vector-Majorana-RGE}\\
\toprule $C_i^{pr}(\eta)$ & $\mathcal O_i^{pr}$ & $\Delta\dot C_i^{pr}(\eta)$\\\midrule\endfirsthead
\toprule $C_i^{pr}(\eta)$ & $\mathcal O_i^{pr}$ & $\Delta\dot C_i^{pr}(\eta)$\\\midrule\endhead
$C_{\psi V7}$ & $\frac i2(\bar L_{Lp}\gamma^\mu L_{Lr})\braket{TV_\mu}$ & $\begin{aligned}[t]&\frac1{v^2}\Big[\mathcal N'^\dagger\mathcal N' -\frac{F_\parallel'}{2F_\parallel}(\mathcal N'^\dagger\mathcal N+\mathcal N^\dagger\mathcal N')\\
&\quad +\left(\frac4{F_\parallel}-\frac{2(F_\parallel-2F_\perp)}{F_\perp^2}\right) \times\mathcal N^\dagger\mathcal N\Big]\end{aligned}$\\*[2pt]
$C_{\psi V8}$ & $\frac i4(\bar L_{Lp}\gamma^\mu TL_{Lr})\braket{TV_\mu}$ & $\displaystyle \frac2{v^2}\Big[\mathcal N'^\dagger\mathcal N' -\frac{F_\parallel'}{2F_\parallel}(\mathcal N'^\dagger\mathcal N+\mathcal N^\dagger\mathcal N') +\frac4{F_\parallel}\mathcal N^\dagger\mathcal N\Big]$\\*[2pt]
$C_{\psi V9}$ & $\begin{aligned}[t]&i(\bar L_{Lp}\gamma^\mu U\tau_+U^\dagger L_{Lr})\\
&\quad\braket{U\tau_-U^\dagger V_\mu}\end{aligned}$ & $\begin{aligned}[t]&\textstyle \frac1{v^2}\Big[\frac12\mathcal N'^\dagger\mathcal N' -\frac{F_\perp'}{2F_\perp}\mathcal N'^\dagger\mathcal N +\left(\frac2{F_\perp}+\frac2{F_\parallel}\right)\mathcal N^\dagger\mathcal N\Big]\\
&\textstyle \quad -\frac1{v^2}\int_0^\eta dz\,\Big[ \frac{\mathcal N'^\dagger\mathcal N''-\mathcal N''^\dagger\mathcal N'}2 +\frac{2(\mathcal N^\dagger\mathcal N'-\mathcal N'^\dagger\mathcal N)}{F_\parallel}\Big](z)\end{aligned}$\\[2pt]
\bottomrule\end{longtable}
\endgroup

\paragraph{Scalar, tensor and dipole operators.}
Table~\ref{tab:LNC-scalar-RGE} gives the scalar, tensor and dipole beta functions; the scalar contributions follow from Eq.~\eqref{eq:I30-dirac-2f}. We evaluate $\mathcal C_{A,x}^{\mathcal M}$ in Eq.~\eqref{eq:dirac-scalar-coefficients-main} with $\mathcal M_f=\mathcal M_x$.
\begingroup
\small
\setlength{\tabcolsep}{3pt}
\renewcommand{\arraystretch}{1.12}
\begin{longtable}{@{}>{\raggedright\arraybackslash}p{0.13\textwidth}>{\raggedright\arraybackslash}p{0.52\textwidth}>{\raggedright\arraybackslash}p{0.3\textwidth}@{}}
\caption{LNC scalar, tensor and dipole two-fermion operators and their functional beta functions.}\label{tab:LNC-scalar-RGE}\\
\toprule $C_i^{pr}(\eta)$ & $\mathcal O_i^{pr}$ & $\dot C_i^{pr}(\eta)$\\\midrule\endfirsthead
\toprule $C_i^{pr}(\eta)$ & $\mathcal O_i^{pr}$ & $\dot C_i^{pr}(\eta)$\\\midrule\endhead
$C_{\psi S1}$ & $-(\bar Q_{Lp} UP_+Q_{Rr})\braket{V_\mu V^\mu}$ & $\mathcal C_{V,u}^{\mathcal M}$\\*[0.5pt]
$C_{\psi S2}$ & $-(\bar Q_{Lp} UP_-Q_{Rr})\braket{V_\mu V^\mu}$ & $\mathcal C_{V,d}^{\mathcal M}$\\[0.5pt]
$C_{\psi S3}$ & $-\frac14(\bar Q_{Lp} UP_+Q_{Rr})\braket{TV_\mu}\braket{TV^\mu}$ & $4\mathcal C_{T,u}^{\mathcal M}$\\[0.5pt]
$C_{\psi S4}$ & $-\frac14(\bar Q_{Lp} UP_-Q_{Rr})\braket{TV_\mu}\braket{TV^\mu}$ & $4\mathcal C_{T,d}^{\mathcal M}$\\[0.5pt]
$C_{\psi S5}$ & $-\frac12(\bar Q_{Lp} U\tau_+ Q_{Rr})\braket{TV_\mu}\braket{U\tau_-U^\dagger V^\mu}$ & $4\mathcal C_{VT,d}^{\mathcal M}$\\[0.5pt]
$C_{\psi S6}$ & $-\frac12(\bar Q_{Lp} U\tau_- Q_{Rr})\braket{TV_\mu}\braket{U\tau_+U^\dagger V^\mu}$ & $-4\mathcal C_{VT,u}^{\mathcal M}$\\[0.5pt]
$C_{\psi S7}$ & $-(\bar L_{Lp} UL_{Rr})\braket{V_\mu V^\mu}$ & $\mathcal C_{V,e}^{\mathcal M}$\\[0.5pt]
$C_{\psi S8}$ & $-\frac14(\bar L_{Lp} UL_{Rr})\braket{TV_\mu}\braket{TV^\mu}$ & $4\mathcal C_{T,e}^{\mathcal M}$\\[0.5pt]
$C_{\psi S9}$ & $-\frac12(\bar L_{Lp} U\tau_+ L_{Rr})\braket{TV_\mu}\braket{U\tau_-U^\dagger V^\mu}$ & $4\mathcal C_{VT,e}^{\mathcal M}$\\[0.5pt]
$C_{\psi S10}$ & $-\frac i2(\bar Q_{Lp} UP_+Q_{Rr})\braket{TV_\mu}\partial^\mu\eta$ & $-i(\mathcal C_{hV,u}^{\mathcal M}+2\mathcal C_{hT,u}^{\mathcal M})$\\[0.5pt]
$C_{\psi S11}$ & $-\frac i2(\bar Q_{Lp} UP_-Q_{Rr})\braket{TV_\mu}\partial^\mu\eta$ & $i(\mathcal C_{hV,d}^{\mathcal M}+2\mathcal C_{hT,d}^{\mathcal M})$\\[0.5pt]
$C_{\psi S12}$ & $-i(\bar Q_{Lp} U\tau_+ Q_{Rr})\braket{U\tau_-U^\dagger V_\mu}\partial^\mu\eta$ & $-i\mathcal C_{hV,d}^{\mathcal M}$\\[0.5pt]
$C_{\psi S13}$ & $-i(\bar Q_{Lp} U\tau_- Q_{Rr})\braket{U\tau_+U^\dagger V_\mu}\partial^\mu\eta$ & $-i\mathcal C_{hV,u}^{\mathcal M}$\\[0.5pt]
$C_{\psi S14}$ & $(\bar Q_{Lp} UP_+Q_{Rr})\partial_\mu\eta\,\partial^\mu\eta$ & $-\mathcal C_{h,u}^{\mathcal M}$\\[0.5pt]
$C_{\psi S15}$ & $(\bar Q_{Lp} UP_-Q_{Rr})\partial_\mu\eta\,\partial^\mu\eta$ & $-\mathcal C_{h,d}^{\mathcal M}$\\[0.5pt]
$C_{\psi S16}$ & $-\frac i2(\bar L_{Lp} UL_{Rr})\braket{TV_\mu}\partial^\mu\eta$ & $i(\mathcal C_{hV,e}^{\mathcal M}+2\mathcal C_{hT,e}^{\mathcal M})$\\[0.5pt]
$C_{\psi S17}$ & $-i(\bar L_{Lp} U\tau_+ L_{Rr})\braket{U\tau_-U^\dagger V_\mu}\partial^\mu\eta$ & $-i\mathcal C_{hV,e}^{\mathcal M}$\\[0.5pt]
$C_{\psi S18}$ & $(\bar L_{Lp} UL_{Rr})\partial_\mu\eta\,\partial^\mu\eta$ & $-\mathcal C_{h,e}^{\mathcal M}$\\[0.5pt]
$C_{\psi T1\text{--}12}$ & --- & $0$\\*[0.5pt]
$C_{\psi X1\text{--}11}$ & --- & $0$\\[0.5pt]
\bottomrule\end{longtable}
\endgroup

\subsubsection{Dirac-induced LNC four-fermion coefficients}
Expanding the Dirac four-fermion pole in Eq.~\eqref{eq:I31-dirac-4f}, we collect the coefficients of neutral and charged scalar bilinear products in the flavor tensors $\mathscr S_{xy},\mathscr H_{xy}$ and $\mathscr Q_{xy},\mathscr P_{xy}$, respectively. Within each pair, the first tensor corresponds to two left--right bilinears and the second to a left--right and a right--left bilinear. We obtain
\begin{align}
    \mathscr S_{xy}=&\frac12\mathcal M_x''\otimes\mathcal M_y''+\mathcal D_{\perp,x}\otimes\mathcal D_{\perp,y}+\frac12\mathcal D_{\parallel,x}\otimes\mathcal D_{\parallel,y} -s_xs_y\mathcal T_{\parallel,x}\otimes\mathcal T_{\parallel,y}, \\
    \mathscr H_{xy}=&\mathcal M_x''\otimes(\mathcal M_y'')^*+2\mathcal D_{\perp,x}\otimes\mathcal D_{\perp,y}^*+\mathcal D_{\parallel,x}\otimes\mathcal D_{\parallel,y}^* +2s_xs_y\mathcal T_{\parallel,x}\otimes\mathcal T_{\parallel,y}^*, \\
    \mathscr P_{xy}=&4(\mathcal T_{\perp,x}\otimes\mathcal T_{\perp,y}^*+k^2\mathcal M_x\otimes\mathcal M_y^*), \\
    \mathscr Q_{xy}=&-4(\mathcal T_{\perp,x}\otimes\mathcal T_{\perp,y}+k^2\mathcal M_x\otimes\mathcal M_y).~\label{eq:fourF-Dirac-coefficients}
\end{align}
where $(A\otimes B)^{prst}=A^{pr}B^{st}$, $\mathcal D_{\alpha,x}=\mathcal D_\alpha[\mathcal M_x]$ and $\mathcal T_{\alpha,x}=\mathcal T_\alpha[\mathcal M_x]$, with $\alpha=\perp,\parallel$ and $x,y=u,d,e$. Reducing the scalar products as in Appendix~\ref{subsec:fourF-doublet} gives Tables~\ref{tab:LNC-4F-scalar-RGE} and \ref{tab:LNC-4F-vector-RGE}. The zeros for $ST1$--$ST4$ reflect our choice of operator representatives. Quark color indices are contracted within each scalar bilinear.
\begingroup
\small
\setlength{\tabcolsep}{3pt}
\renewcommand{\arraystretch}{1.20}
\begin{longtable}{@{}>{\raggedright\arraybackslash}p{0.18\textwidth}>{\raggedright\arraybackslash}p{0.48\textwidth}>{\raggedright\arraybackslash}p{0.29\textwidth}@{}}
\caption{LNC scalar and tensor four-fermion operators and their LO-induced functional beta functions.}\label{tab:LNC-4F-scalar-RGE}\\
\toprule $C_i^{prst}(\eta)$ & $\mathcal O_i^{prst}$ & $-v^4\dot C_i^{prst}(\eta)$\\\midrule\endfirsthead
\toprule $C_i^{prst}(\eta)$ & $\mathcal O_i^{prst}$ & $-v^4\dot C_i^{prst}(\eta)$\\\midrule\endhead
$C_{FY1}$ & $(\bar Q_{Lp} UP_+Q_{Rr})(\bar Q_{Ls} UP_+Q_{Rt})$ & $\mathscr S_{uu}^{prst}$\\*[1pt]
$C_{FY3}$ & $(\bar Q_{Lp} UP_-Q_{Rr})(\bar Q_{Ls} UP_-Q_{Rt})$ & $\mathscr S_{dd}^{prst}$\\[1pt]
$C_{FY5}$ & $(\bar Q_{Lp} UP_-Q_{Rr})(\bar Q_{Rs} P_+U^\dagger Q_{Lt})$ & $\mathscr H_{du}^{prts}$\\[1pt]
$C_{FY7}$ & $(\bar Q_{Lp} UP_-Q_{Rr})(\bar L_{Ls} UL_{Rt})$ & $2\mathscr S_{de}^{prst}$\\[1pt]
$C_{FY9}$ & $(\bar L_{Lp} UL_{Rr})(\bar Q_{Rs} P_+U^\dagger Q_{Lt})$ & $\mathscr H_{eu}^{prts}$\\[1pt]
$C_{FY10}$ & $(\bar L_{Lp} UL_{Rr})(\bar L_{Ls} UL_{Rt})$ & $\mathscr S_{ee}^{prst}$\\[1pt]
$C_{FY2,4,6,8,11}$ & --- & $0$\\[1pt]
$C_{ST5}$ & $(\bar Q_{Lp} UP_+Q_{Rr})(\bar Q_{Ls} UP_-Q_{Rt})$ & $2\mathscr S_{ud}^{prst}$\\[1pt]
$C_{ST6}$ & $(\bar Q_{Lp} U\tau_- Q_{Rr})(\bar Q_{Ls} U\tau_+ Q_{Rt})$ & $\mathscr Q_{ud}^{prst}$\\[1pt]
$C_{ST9}$ & $(\bar Q_{Lp} UP_+Q_{Rr})(\bar L_{Ls} UL_{Rt})$ & $2\mathscr S_{ue}^{prst}$\\[1pt]
$C_{ST10}$ & $(\bar Q_{Lp} U\tau_- Q_{Rr})(\bar L_{Ls} U\tau_+ L_{Rt})$ & $\mathscr Q_{ue}^{prst}$\\*[1pt]
$C_{ST1\text{--}4,7,8,11,12}$ & --- & $0$\\[1pt]
\bottomrule\end{longtable}
\endgroup
\begingroup
\small
\setlength{\tabcolsep}{3pt}
\renewcommand{\arraystretch}{1.35}
\begin{longtable}{@{}>{\raggedright\arraybackslash}p{0.13\textwidth}>{\raggedright\arraybackslash}p{0.53\textwidth}>{\raggedright\arraybackslash}p{0.29\textwidth}@{}}
\caption{LNC $LR$ and $RR$ four-fermion operators and their LO-induced functional beta functions.}\label{tab:LNC-4F-vector-RGE}\\
\toprule $C_i^{prst}(\eta)$ & $\mathcal O_i^{prst}$ & $-v^4\dot C_i^{prst}(\eta)$\\\midrule\endfirsthead
\toprule $C_i^{prst}(\eta)$ & $\mathcal O_i^{prst}$ & $-v^4\dot C_i^{prst}(\eta)$\\\midrule\endhead
$C_{LR1}$ & $(\bar Q_{Lp}\gamma_\mu Q_{Lr})(\bar u_{Rs}\gamma^\mu u_{Rt})$ & $-(\mathscr H_{uu}^{ptrs}+\mathscr P_{uu}^{ptrs})/12$\\*[2pt]
$C_{LR2}$ & $(\bar Q_{Lp}\gamma_\mu T_C^A Q_{Lr})(\bar u_{Rs}\gamma^\mu T_C^A u_{Rt})$ & $-(\mathscr H_{uu}^{ptrs}+\mathscr P_{uu}^{ptrs})/2$\\[2pt]
$C_{LR3}$ & $(\bar Q_{Lp}\gamma_\mu Q_{Lr})(\bar d_{Rs}\gamma^\mu d_{Rt})$ & $-(\mathscr H_{dd}^{ptrs}+\mathscr P_{dd}^{ptrs})/12$\\[2pt]
$C_{LR4}$ & $(\bar Q_{Lp}\gamma_\mu T_C^A Q_{Lr})(\bar d_{Rs}\gamma^\mu T_C^A d_{Rt})$ & $-(\mathscr H_{dd}^{ptrs}+\mathscr P_{dd}^{ptrs})/2$\\[2pt]
$C_{LR8}$ & $(\bar L_{Lp}\gamma_\mu L_{Lr})(\bar e_{Rs}\gamma^\mu e_{Rt})$ & $-(\mathscr H_{ee}^{ptrs}+\mathscr P_{ee}^{ptrs})/4$\\[2pt]
$C_{LR9}$ & $(\bar Q_{Lp}\gamma_\mu L_{Lr})(\bar e_{Rs}\gamma^\mu d_{Rt})$ & $-(\mathscr H_{de}^{ptrs}+\mathscr P_{de}^{ptrs})/4$\\[2pt]
$C_{LR10}$ & $(\bar Q_{Lp}\gamma_\mu TQ_{Lr})(\bar u_{Rs}\gamma^\mu u_{Rt})/2$ & $-(\mathscr H_{uu}^{ptrs}-\mathscr P_{uu}^{ptrs})/6$\\[2pt]
$C_{LR11}$ & $(\bar Q_{Lp}\gamma_\mu T_C^A TQ_{Lr})(\bar u_{Rs}\gamma^\mu T_C^A u_{Rt})/2$ & $-(\mathscr H_{uu}^{ptrs}-\mathscr P_{uu}^{ptrs})$\\[2pt]
$C_{LR12}$ & $(\bar Q_{Lp}\gamma_\mu TQ_{Lr})(\bar d_{Rs}\gamma^\mu d_{Rt})/2$ & $(\mathscr H_{dd}^{ptrs}-\mathscr P_{dd}^{ptrs})/6$\\[2pt]
$C_{LR13}$ & $(\bar Q_{Lp}\gamma_\mu T_C^A TQ_{Lr})(\bar d_{Rs}\gamma^\mu T_C^A d_{Rt})/2$ & $\mathscr H_{dd}^{ptrs}-\mathscr P_{dd}^{ptrs}$\\[2pt]
$C_{LR17}$ & $(\bar L_{Lp}\gamma_\mu TL_{Lr})(\bar e_{Rs}\gamma^\mu e_{Rt})/2$ & $(\mathscr H_{ee}^{ptrs}-\mathscr P_{ee}^{ptrs})/2$\\[2pt]
$C_{LR18}$ & $(\bar Q_{Lp}\gamma_\mu TL_{Lr})(\bar e_{Rs}\gamma^\mu d_{Rt})/2$ & $(\mathscr H_{de}^{ptrs}-\mathscr P_{de}^{ptrs})/2$\\[2pt]
$C_{LR5\text{--}7,14\text{--}16}$ & --- & $0$\\*[2pt]
$C_{RR1\text{--}7}$ & --- & $0$\\[2pt]
\bottomrule\end{longtable}
\endgroup

\subsubsection{Majorana-induced LNC four-fermion coefficients}
The reduction of Eq.~\eqref{eq:I31-majorana-LNC} to left-handed currents gives the coefficient tensors $\mathbb G_+,\mathbb G_m,\mathbb G_-$ for neutrino, mixed neutrino--charged-lepton and charged-lepton current products, respectively,
\begin{align}
    \mathbb G_+=&\frac14\Big[\mathcal N''\otimes(\mathcal N'')^*+2\mathcal D_\perp^{\mathcal N}\otimes(\mathcal D_\perp^{\mathcal N})^* +\mathcal D_\parallel^{\mathcal N}\otimes(\mathcal D_\parallel^{\mathcal N})^*+8\mathcal T_\parallel^{\mathcal N}\otimes(\mathcal T_\parallel^{\mathcal N})^*\Big], \\
    \mathbb G_m=&4\left[\mathcal T_\perp^{\mathcal N}\otimes(\mathcal T_\perp^{\mathcal N})^*+\mathcal D_m^{\mathcal N}\otimes(\mathcal D_m^{\mathcal N})^*\right], \\
    \mathbb G_-=&4\mathcal N\otimes\mathcal N^*/F_\perp^2.
\end{align}
The current reduction in Appendix~\ref{app:LL-current-reduction} gives the $LL$ beta functions in Table~\ref{tab:LL-majorana-RGE}.
\Needspace{0.23\textheight}
\begingroup
\small
\setlength{\tabcolsep}{3pt}
\renewcommand{\arraystretch}{1.35}
\begin{longtable}{@{}>{\raggedright\arraybackslash}p{0.13\textwidth}>{\raggedright\arraybackslash}p{0.51\textwidth}>{\raggedright\arraybackslash}p{0.3\textwidth}@{}}
\caption{LNC $LL$ four-fermion operators and their LO-induced functional beta functions.}\label{tab:LL-majorana-RGE}\label{eq:LL-majorana-representatives}\label{eq:LL-majorana-beta}\\
\toprule $C_i^{prst}(\eta)$ & $\mathcal O_i^{prst}$ & $\dot C_i^{prst}(\eta)$\\\midrule\endfirsthead
\toprule $C_i^{prst}(\eta)$ & $\mathcal O_i^{prst}$ & $\dot C_i^{prst}(\eta)$\\\midrule\endhead
$C_{LL5}$ & $(\bar L_{Lp}\gamma_\mu L_{Lr})(\bar L_{Ls}\gamma^\mu L_{Lt})$ & $-\frac{\mathbb G_+^{rtps}+\mathbb G_m^{rtps}+\mathbb G_-^{rtps}}{8v^4}$\\*[2pt]
$C_{LL15}$ & $\frac14(\bar L_{Lp}\gamma_\mu T L_{Lr})(\bar L_{Ls}\gamma^\mu T L_{Lt})$ & $-\frac{\mathbb G_+^{rtps}-\mathbb G_m^{rtps}+\mathbb G_-^{rtps}}{2v^4}$\\*[2pt]
$C_{LL16}$ & $\frac12(\bar L_{Lp}\gamma_\mu T L_{Lr})(\bar L_{Ls}\gamma^\mu L_{Lt})$ & $-\frac{\mathbb G_+^{rtps}-\mathbb G_-^{rtps}}{2v^4}$\\*[2pt]
$C_{LL1\text{--}4,6\text{--}14}$ & --- & $0$\\[2pt]
\bottomrule\end{longtable}
\endgroup
The symmetry of the Majorana mass matrix implies
\begin{align}
    \dot C_{LLi}^{prst}=\dot C_{LLi}^{srpt}=\dot C_{LLi}^{ptsr},\qquad (\dot C_{LLi}^{prst})^*=\dot C_{LLi}^{rpts},\quad i=5,15,16.~\label{eq:LL-majorana-flavor-symmetry}
\end{align}

\subsubsection{LNV two-fermion coefficients}
The vector and scalar contributions follow from Eqs.~\eqref{eq:I34-majorana-DL2-deriv} and \eqref{eq:I30-majorana-2f}, respectively. Table~\ref{tab:LNV-twofermion-RGE} gives the beta functions, with $\sigma_{\mu\nu}=i[\gamma_\mu,\gamma_\nu]/2$.
\begingroup
\small
\setlength{\tabcolsep}{3pt}
\renewcommand{\arraystretch}{1.20}
\begin{longtable}{@{}>{\raggedright\arraybackslash}p{0.15\textwidth}>{\raggedright\arraybackslash}p{0.55\textwidth}>{\raggedright\arraybackslash}p{0.25\textwidth}@{}}
\caption{LNV two-fermion operators and their LO-induced functional beta functions.}\label{tab:LNV-twofermion-RGE}\\
\toprule $C_i^{pr}(\eta)$ & $\mathcal O_i^{pr}$ & $\dot C_i^{pr}(\eta)$\\\midrule\endfirsthead
\toprule $C_i^{pr}(\eta)$ & $\mathcal O_i^{pr}$ & $\dot C_i^{pr}(\eta)$\\\midrule\endhead
$C_{LV}$ & $L_{Lp}^TCS\gamma^\mu V_\mu UL_{Rr}$ & $-i\mathcal K_{LV}/v^2$\\*[1pt]
$C_{LX,B}$ & $L_{Lp}^TCS\sigma_{\mu\nu}L_{Lr} B^{\mu\nu}$ & $0$\\[1pt]
$C_{LX,W}$ & $L_{Lp}^TCS\sigma_{\mu\nu}W^{\mu\nu}L_{Lr}$ & $0$\\[1pt]
$C_{LX,TW}$ & $L_{Lp}^TCS\sigma_{\mu\nu}L_{Lr}\braket{TW^{\mu\nu}}$ & $0$\\[1pt]
$C_{LVV,1}$ & $L_{Lp}^TCSL_{Lr}\braket{V_\mu V^\mu}$ & $\mathcal C_V^{\mathcal N}/2$\\[1pt]
$C_{LVV,2}$ & $L_{Lp}^TCSL_{Lr}\braket{TV_\mu}\braket{TV^\mu}$ & $\mathcal C_T^{\mathcal N}/8$\\[1pt]
$C_{LVV,3}$ & $L_{Lp}^TCSV_\mu L_{Lr}\braket{TV^\mu}$ & $-\mathcal C_{VT}^{\mathcal N}/2$\\[1pt]
$C_{LVV,4}$ & $L_{Lp}^TC\widetilde S L_{Lr}\braket{\epsilon SV_\mu}\braket{\epsilon SV^\mu}$ & $-R_{\perp\perp}\mathcal N$\\[1pt]
$C_{LVV,5}$ & $L_{Lp}^TCS\sigma_{\mu\nu}[V^\mu,V^\nu]L_{Lr}$ & $0$\\[1pt]
$C_{LVV,6}$ & $L_{Lp}^TCS\sigma_{\mu\nu}L_{Lr}\braket{T[V^\mu,V^\nu]}$ & $0$\\[1pt]
$C_{LVV,7}$ & $L_{Rp}^TCU^T\widetilde S UL_{Rr}\braket{\epsilon SV_\mu}\braket{\epsilon SV^\mu}$ & $0$\\[1pt]
$C_{LhDV,1}$ & $L_{Lp}^TCSV_\mu L_{Lr}\partial^\mu h$ & $-\mathcal C_{hV}^{\mathcal N}/(2v)$\\[1pt]
$C_{LhDV,2}$ & $L_{Lp}^TCSL_{Lr}\braket{TV_\mu}\partial^\mu h$ & $i\mathcal C_{hT}^{\mathcal N}/(4v)$\\[1pt]
$C_{LhDV,3}$ & $L_{Lp}^TCS\sigma_{\mu\nu}V^\nu L_{Lr}\partial^\mu h$ & $0$\\*[1pt]
$C_{LhDV,4}$ & $L_{Lp}^TCS\sigma_{\mu\nu}L_{Lr}\braket{TV^\nu}\partial^\mu h$ & $0$\\*[1pt]
$C_{LhhD^2}$ & $L_{Lp}^TCSL_{Lr}\partial_\mu h\partial^\mu h$ & $-\mathcal C_h^{\mathcal N}/(2v^2)$\\[1pt]
\bottomrule\end{longtable}
\endgroup
The symmetry of the Majorana mass function implies $\dot C_i^{pr}=\dot C_i^{rp}$ for $LVV,3$ and $LhDV,1$, even though the corresponding Wilson coefficients need not be symmetric.

\subsubsection{LNV four-fermion coefficients with \texorpdfstring{$|\Delta L|=2$}{|Delta L|=2}}
Expanding the mixed Dirac--Majorana pole in Eq.~\eqref{eq:I31-majorana-DL2}, we obtain the coefficient tensors of neutral and charged scalar bilinear products,
\begin{align}
    \mathbb X_{LR,x}&=\mathcal N''\otimes\mathcal M_x''+2\mathcal D_\perp^{\mathcal N}\otimes\mathcal D_{\perp,x}+\mathcal D_\parallel^{\mathcal N}\otimes\mathcal D_{\parallel,x} \nonumber \\
    &\quad+4s_x\mathcal T_\parallel^{\mathcal N}\otimes\mathcal T_{\parallel,x}, \\
    \mathbb X_{RL,x}&=\mathcal N''\otimes(\mathcal M_x'')^\dagger+2\mathcal D_\perp^{\mathcal N}\otimes\mathcal D_{\perp,x}^\dagger+\mathcal D_\parallel^{\mathcal N}\otimes\mathcal D_{\parallel,x}^\dagger \nonumber \\
    &\quad-4s_x\mathcal T_\parallel^{\mathcal N}\otimes\mathcal T_{\parallel,x}^\dagger, \\
    \mathbb Y_{LR,u}&=4\left(\mathcal T_\perp^{\mathcal N}\otimes\mathcal T_{\perp,u}+k\mathcal D_m^{\mathcal N}\otimes\mathcal M_u\right), \\
    \mathbb Y_{RL,x}&=-4\left(\mathcal T_\perp^{\mathcal N}\otimes\mathcal T_{\perp,x}^\dagger+k\mathcal D_m^{\mathcal N}\otimes\mathcal M_x^\dagger\right),
\end{align}
where $x=u,d,e$ in $\mathbb X$ and $x=d,e$ in $\mathbb Y_{RL,x}$.
The reduction in Appendix~\ref{app:LNV-tensors} gives the four-lepton and semileptonic beta functions in Table~\ref{tab:LNV-fourfermion-RGE}.

\begingroup
\small
\setlength{\tabcolsep}{3pt}
\renewcommand{\arraystretch}{1.15}
\begin{longtable}{@{}>{\raggedright\arraybackslash}p{0.16\textwidth}>{\raggedright\arraybackslash}p{0.53\textwidth}>{\raggedright\arraybackslash}p{0.26\textwidth}@{}}
\caption{$|\Delta L|=2$ four-fermion operators and their LO-induced functional beta functions.}\label{tab:LNV-fourfermion-RGE}\\
\toprule $C_i^{prst}(\eta)$ & $\mathcal O_i^{prst}$ & $-2v^4\dot C_i^{prst}(\eta)$\\\midrule\endfirsthead
\toprule $C_i^{prst}(\eta)$ & $\mathcal O_i^{prst}$ & $-2v^4\dot C_i^{prst}(\eta)$\\\midrule\endhead
$C_{L^3\bar L,1}$ & $(L_{Lp}^TCSL_{Lr})\,(\bar L_{Ls} U L_{Rt})$ & $\mathbb X_{LR,e}^{prst}$\\*[1pt]
$C_{L^3\bar L,2}$ & $(L_{Lp}^TCSL_{Lr})\,(\bar L_{Rs} U^\dagger L_{Lt})$ & $\begin{aligned}[t]&\mathbb X_{RL,e}^{prst}+\mathbb Y_{RL,e}^{prst}\\&-\mathbb Y_{RL,e}^{ptsr}-\mathbb Y_{RL,e}^{rtsp}\end{aligned}$\\*[1pt]
$C_{L^3\bar L,3}$ & $(L_{Lp}^TC\epsilon L_{Lr})\,(\bar L_{Rs} U^\dagger\epsilon S L_{Lt})$ & $\mathbb Y_{RL,e}^{rtsp}-\mathbb Y_{RL,e}^{ptsr}$\\[1pt]
$C_{SQ,LR}^{S,1}$ & $(L_{Lp}^TCSL_{Lr})\,(\bar Q_{Ls} UQ_{Rt})$ & $\frac12(\mathbb X_{LR,u}^{prst}+\mathbb X_{LR,d}^{prst})$\\*[1pt]
$C_{SQ,LR}^{S,T}$ & $(L_{Lp}^TCSL_{Lr})\,(\bar Q_{Ls} TUQ_{Rt})$ & $\frac12(\mathbb X_{LR,u}^{prst}-\mathbb X_{LR,d}^{prst})$\\*[1pt]
$C_{SQ,RL}^{S,1}$ & $(L_{Lp}^TCSL_{Lr})\,(\bar Q_{Rs} U^\dagger Q_{Lt})$ & $\frac12(\mathbb X_{RL,u}^{prst}+\mathbb X_{RL,d}^{prst})$\\*[1pt]
$C_{SQ,RL}^{S,T}$ & $(L_{Lp}^TCSL_{Lr})\,(\bar Q_{Rs} U^\dagger TQ_{Lt})$ & $\frac12(\mathbb X_{RL,u}^{prst}-\mathbb X_{RL,d}^{prst})$\\[1pt]
$C_{TQ,RL}^{S,1}$ & $(L_{Lp}^TC\sigma_{\mu\nu}S L_{Lr})\,(\bar Q_{Rs}\sigma^{\mu\nu}U^\dagger Q_{Lt})$ & $0$\\*[1pt]
$C_{TQ,RL}^{S,T}$ & $(L_{Lp}^TC\sigma_{\mu\nu}S L_{Lr})\,(\bar Q_{Rs}\sigma^{\mu\nu}U^\dagger TQ_{Lt})$ & $0$\\[1pt]
$C_{SQ,LR}^{\epsilon}$ & $(L_{Lp}^TC\epsilon L_{Lr})\,(\bar Q_{Ls}\epsilon S UQ_{Rt})$ & $0$\\*[1pt]
$C_{SQ,LR}^{\epsilon T}$ & $(L_{Lp}^TC\epsilon T L_{Lr})\,(\bar Q_{Ls}\epsilon S UQ_{Rt})$ & $\mathbb Y_{LR,u}^{prst}$\\*[1pt]
$C_{SQ,RL}^{\epsilon}$ & $(L_{Lp}^TC\epsilon L_{Lr})\,(\bar Q_{Rs} U^\dagger\epsilon S Q_{Lt})$ & $0$\\*[1pt]
$C_{SQ,RL}^{\epsilon T}$ & $(L_{Lp}^TC\epsilon T L_{Lr})\,(\bar Q_{Rs} U^\dagger\epsilon S Q_{Lt})$ & $\mathbb Y_{RL,d}^{prst}$\\*[1pt]
$C_{TQ,RL}^{\epsilon}$ & $(L_{Lp}^TC\sigma_{\mu\nu}\epsilon L_{Lr})\,(\bar Q_{Rs}\sigma^{\mu\nu}U^\dagger\epsilon S Q_{Lt})$ & $0$\\*[1pt]
$C_{TQ,RL}^{\epsilon T}$ & $(L_{Lp}^TC\sigma_{\mu\nu}\epsilon T L_{Lr})\,(\bar Q_{Rs}\sigma^{\mu\nu}U^\dagger\epsilon S Q_{Lt})$ & $0$\\[1pt]
$C_{VQ,L}$ & $(L_{Lp}^TC\gamma_\mu\epsilon UL_{Rr})\,(\bar Q_{Ls}\gamma^\mu\epsilon S Q_{Lt})$ & $0$\\*[1pt]
$C_{VQ,R}$ & $(L_{Lp}^TC\gamma_\mu\epsilon UL_{Rr})\,(\bar Q_{Rs} U^\dagger\gamma^\mu\epsilon S UQ_{Rt})$ & $0$\\[1pt]
\bottomrule\end{longtable}
\endgroup

\Needspace{12\baselineskip}
\subsubsection{LNV four-fermion coefficients with \texorpdfstring{$|\Delta L|=4$}{|Delta L|=4}}
The Majorana pole in Eq.~\eqref{eq:I31-majorana-DL4} generates the operator
\begin{align}
    \mathcal O_{L^4}^{prst}=(L_{Lp}^TCSL_{Lr})(L_{Ls}^TCSL_{Lt}),~\label{eq:L4-basis}
\end{align}
with the coefficient tensor
\begin{align}
    \mathbb K=&\mathcal N''\otimes\mathcal N''+2\mathcal D_\perp^{\mathcal N}\otimes\mathcal D_\perp^{\mathcal N}+\mathcal D_\parallel^{\mathcal N}\otimes\mathcal D_\parallel^{\mathcal N}-8\mathcal T_\parallel^{\mathcal N}\otimes\mathcal T_\parallel^{\mathcal N}.~\label{eq:DL4-tensor-main}
\end{align}
Removing the fully symmetric flavor component of $\mathbb K$ using the Schouten identity as in Appendix~\ref{app:DL4-reduction}, we obtain
\begin{align}
    \dot C_{L^4}^{prst}(\eta)=-\frac{2\mathbb K^{prst}-\mathbb K^{psrt}-\mathbb K^{ptsr}}{24v^4}.~\label{eq:beta-L4}
\end{align}

\paragraph{Baryon-number-violating coefficients.}
Since the LO Lagrangian contains no baryon-number-violating interactions, no baryon-number-violating counterterms are generated at one loop with LO insertions. In particular, $\dot C_{\bar L Q^3}(\eta)=\dot C_{LQ^3}(\eta)=0$.

\section{Custodial limit and Majorana contributions~\label{sec:properties}}
\subsection{Effects of custodial breaking and Majorana interactions~\label{subsec:source-selection}}
Compared to the custodial limit, we obtain additional LNC bosonic and scalar two-fermion counterterms. In addition to the LNV coefficients, the Majorana interaction contributes to the running of the LO scalar and mass functions, the LNC lepton-current coefficients and the four-lepton coefficients $LL5$, $LL15$ and $LL16$.

Hypercharge and Majorana interactions generate custodial breaking in the scalar metric. For $F_\perp=F_\parallel=F$, with $\kappa=F'/(2\sqrt F)$, Eqs.~\eqref{eq:dot-Fperp} and \eqref{eq:dot-Fparallel} give
\begin{align}
    \left.(\dot F_\parallel-\dot F_\perp)\right|_{F_\parallel=F_\perp} =\frac53g'^2F(\kappa^2-1)-\frac4{v^2}\operatorname{tr}_f(\mathcal N^\dagger\mathcal N),~\label{eq:custodial-metric-source-check}
\end{align}
Majorana interactions thus generate custodial breaking in the scalar metric even for $g'=0$.

Two Majorana insertions can also generate $|\Delta L|=4$ interactions. For $F_\perp=F_\parallel=1$ and a Higgs-independent Majorana mass matrix $\mathcal N=\mathcal N_0$, Eq.~\eqref{eq:DL4-tensor-main} gives $\mathbb K=24\mathcal N_0\otimes\mathcal N_0$, so that Eq.~\eqref{eq:beta-L4} reduces to
\begin{align}
    \dot C_{L^4}^{prst}=-\frac{1}{v^4}\left(2\mathcal N_0^{pr}\mathcal N_0^{st}-\mathcal N_0^{ps}\mathcal N_0^{rt}-\mathcal N_0^{pt}\mathcal N_0^{rs}\right).
\end{align}
For this Higgs-independent Majorana matrix and scalar metric, at least two nonzero Majorana masses are required to generate $|\Delta L|=4$ four-lepton interactions. More generally, the running also depends on the flavor structures of $\mathcal N'$ and $\mathcal N''$ in Eq.~\eqref{eq:DL4-tensor-main}.

\subsection{Custodial limit without Majorana interactions~\label{subsec:divergence-checks}}
For a custodially symmetric scalar metric without Majorana interactions,
\begin{align}
    \mathcal N=0,\qquad F_\perp=F_\parallel=F,\qquad \kappa_\perp=\kappa_\parallel=\kappa,~\label{eq:custodial-LNC-limit}
\end{align}
our LO Lagrangian reduces to that of Ref.~\cite{Buchalla:2020kdh}, with $L_\mu=-iV_\mu$ and $\tau_L=T/2$ in the notation of that reference. Our one-loop divergences reproduce Ref.~\cite{Buchalla:2017jlu}, including the scalar contributions of Ref.~\cite{Guo:2015isa}. The LO RGEs reproduce Eqs.~(4.31)--(4.35) of Ref.~\cite{Buchalla:2020kdh}, accounting for the normalization of the potential by $v^4$. The custodial-breaking coefficient $\beta_1+F_{\beta_1}$ in that reference corresponds to $-(F_\parallel-F_\perp)/2$, whose running also reproduces Eq.~(5.11) of Ref.~\cite{Buchalla:2020kdh}.

The NLO RGEs in the common BCK representatives agree with Ref.~\cite{Buchalla:2020kdh}, except for the three left-handed lepton-current coefficients $C_{\psi V7}$, $C_{\psi V8}$ and $C_{\psi V9}$. The left-handed current coefficient in Eq.~(5.7) of Ref.~\cite{Buchalla:2020kdh} contains the mass-independent gauge contribution $g^2(\kappa^2-1)\mathbf1/24$. Although the neutrino Dirac mass vanishes, the neutrino still couples to the $SU(2)_L$ gauge fields, and this contribution must be retained in the upper weak block of the lepton doublet. This block appears to be omitted in the projection onto the three lepton-current operators in Eq.~(5.22) of Ref.~\cite{Buchalla:2020kdh}. Restoring it using Eq.~(5.18) of that reference gives the corrections to the printed beta functions,
\begin{align}
    (\dot C_{\psi V7}-\dot C_{\psi V7}^{\rm ref},\ \dot C_{\psi V8}-\dot C_{\psi V8}^{\rm ref},\ \dot C_{\psi V9}-\dot C_{\psi V9}^{\rm ref}) =\frac{g^2(\kappa^2-1)}{24}(1,2,1)\mathbf1,~\label{eq:custodial-lepton-current-differences}
\end{align}
where the Hermitian-conjugate terms in the printed expressions for $\Gamma_{\psi V2}$ and $\Gamma_{\psi V8}$ are understood with the minus sign required by Eq.~(5.4) of Ref.~\cite{Buchalla:2020kdh}. The three differences can thus be accounted for by the operator projection rather than by the underlying one-loop divergence.

\section{SMEFT limit and predictions~\label{sec:SMEFT-limit}}
In this section, we consider the SMEFT limit of the RGEs in Sec.~\ref{sec:RGE}, focusing on the contributions from Majorana interactions. We use the Warsaw basis for the dimension-six operators~\cite{Grzadkowski:2010es} and the conventions of Ref.~\cite{Zhang:2023kvw} for the dimension-five Weinberg operator~\cite{Weinberg:1979sa} and the dimension-seven operators classified in Refs.~\cite{Babu:2001ex,Lehman:2014jma,Liao:2016hru}. The higher-dimensional operators are defined when we discuss their RGEs. The LNC SMEFT reduction in the custodial limit without Majorana interactions can be found in Ref.~\cite{Buchalla:2020kdh}.

\subsection{SMEFT embedding}

The SM scalar metric, Dirac mass functions and Higgs potential are given by
\begin{align}
    F_\perp=F_\parallel=z^2,\qquad \mathcal M_f=\frac{v}{\sqrt2}Y_f z,\qquad V=\frac{m^2v^2}{2}z^2+\frac{\lambda v^4}{4}z^4,~\label{eq:SMEFT-linear-limit}
\end{align}
where $z=1+\eta$, $Y_q=P_+Y_u+P_-Y_d$ and $Y_\ell=P_-Y_e$. In this limit the Higgs doublet in the linear representation is
\begin{align}
    H=\frac{vz}{\sqrt2}Un_-,\qquad \widetilde H\equiv\epsilon H^*=\frac{vz}{\sqrt2}Un_+.
\end{align}
For the Weinberg operator $\mathcal O_5^{pr}=\bar L_{Lp}\widetilde H\widetilde H^T L_{Lr}^c$, we have
\begin{align}
    (\mathcal O_5^\dagger)^{pr} =(\widetilde H^\dagger L_{Lp})^TC(\widetilde H^\dagger L_{Lr}) =(H^\dagger H)L_{Lp}^TCSL_{Lr}.~\label{eq:Weinberg-HEFT-map}
\end{align}
The Weinberg operator and its dimension-seven analogue $\mathcal O_{\ell H}^{(S)pr}=(H^\dagger H)(\mathcal O_5^\dagger)^{pr}$ give $\mathcal N=n_5z^2+n_7z^4+\cdots$, with
\begin{align}
    n_5=-\frac{v^2}{2}C_5^*, \qquad n_7=-\frac{v^4}{2}C_{\ell H}^{(S)},~\label{eq:n5-C5-map}
\end{align}
where the Weinberg interaction includes a factor $1/2$ and the dimension-seven interaction does not. The Weinberg coefficient is symmetric in flavor space, so $C_5^*=C_5^\dagger$.

The dimension-six scalar kinetic operators $(H^\dagger H)\Box(H^\dagger H)$ and $|H^\dagger D_\mu H|^2$ have coefficients $C_{H\Box}$ and $C_{HD}$, respectively. Writing $H=vw\,Un_-/\sqrt2$, where $w=\rho/v$ and $\rho=\sqrt{2H^\dagger H}$, the kinetic term for $w$ is
\begin{align*}
    \frac{v^2}{2}\left[1+v^2w^2\left(-2C_{H\Box}+\frac12 C_{HD}\right)\right](\partial_\mu w)^2.
\end{align*}
To first order in the dimension-six coefficients, canonical Higgs normalization requires
\begin{align}
    \frac{dz}{dw}=1-v^2w^2\left(C_{H\Box}-\frac14 C_{HD}\right).
\end{align}
Integrating with $z(1)=1$ and matching the Goldstone kinetic terms, we obtain
\begin{align}
    w(z) &= z+\frac{v^2}{3} \left(C_{H\Box}-\frac14C_{HD}\right)(z^3-1), \nonumber \\
    F_\perp&=w^2, \qquad F_\parallel=w^2+\frac{v^2}{2}C_{HD}w^4 .~\label{eq:SMEFT-radial-embedding}
\end{align}

In terms of $w$, the potential and mass functions are
\begin{align}
    V&=\frac{m^2v^2w^2}{2}+\frac{\lambda v^4w^4}{4}-\frac{C_Hv^6w^6}{8}, \\
    \mathcal M_f&=\frac{vw}{\sqrt2}\left(Y_f-\frac{v^2w^2}{2}C_{fH}\right),\qquad \mathcal N=n_5w^2+n_7w^4+\cdots,
\end{align}
where $C_{qH}=P_+C_{uH}+P_-C_{dH}$ and $C_{\ell H}=P_-C_{eH}$.

For the potential and mass functions $X=V,\mathcal M_f,\mathcal N$, we extract the SMEFT beta functions at fixed linear Higgs radius $\rho=v\sqrt{F_\perp}$. Differentiating $\rho^2=v^2F_\perp$ and using the chain rule gives, for $F_\perp'\ne0$,
\begin{align}
    \left.\dot X\right|_\rho =\dot X-\frac{X'}{F_\perp'}\left(\dot F_\perp+F_\perp\frac{\dot{(v^2)}}{v^2}\right).~\label{eq:fixed-radius-chain-rule}
\end{align}
The functional RGEs in Eqs.~\eqref{eq:potential-mass-coordinate-running} and \eqref{eq:v-running} give
\begin{align}
    \dot X&=\Gamma_X^{\rm red}+X'\left(I_h-\widetilde\delta+\frac{\eta}{2}\Delta\widetilde Z_\varphi\right), \nonumber \\
    \dot F_\perp+F_\perp\frac{\dot{(v^2)}}{v^2} &=\Gamma_\perp^{\rm red}+F_\perp'\left(I_h-\widetilde\delta+\frac{\eta}{2}\Delta\widetilde Z_\varphi\right).
\end{align}
The terms from the Higgs-field redefinition and the vacuum shift cancel in Eq.~\eqref{eq:fixed-radius-chain-rule}, leaving
\begin{align}
    \left.\dot X\right|_\rho=\Gamma_X^{\rm red}-\frac{X'}{F_\perp'}\Gamma_\perp^{\rm red}.~\label{eq:fixed-radius-N}
\end{align}

\subsection{Weinberg and double-Weinberg contributions~\label{sec:double-Weinberg}}
At order $\Lambda^{-1}$ we use the SM metric, for which the scalar curvatures vanish and $\kappa_\perp=\kappa_\parallel=1$. Keeping the terms linear in $C_5$ in the Majorana RGE and the SM terms in the metric RGE, Eqs.~\eqref{eq:dot-N-complete} and \eqref{eq:dot-Fperp} give
\begin{align}
    \Gamma_{\mathcal N}^{\rm red}&=(4\lambda+3g^2+2g'^2)\mathcal N-\frac32[\mathcal N Y_eY_e^\dagger+(Y_eY_e^\dagger)^T\mathcal N], \nonumber \\
    \Gamma_\perp^{\rm red}&=(6g^2+2g'^2-2T_Y)z^2,~\label{eq:SMEFT-Weinberg-poles}
\end{align}
where $T_Y=\operatorname{tr}_f(3Y_u^\dagger Y_u+3Y_d^\dagger Y_d+Y_e^\dagger Y_e)$. With $\mathcal N'/F_\perp'=n_5$, the hypercharge terms cancel in Eq.~\eqref{eq:fixed-radius-N}. Using $\mathcal N=-\rho^2 C_5^*/2$, we obtain
\begin{align}
    \left.\dot C_5^*\right|_{\Lambda^{-1}}=&-\frac32[C_5^*Y_eY_e^\dagger+(Y_eY_e^\dagger)^TC_5^*]+(4\lambda-3g^2+2T_Y)C_5^*,~\label{eq:beta-n5-physical}
\end{align}
in agreement with the corrected one-loop result of Ref.~\cite{Antusch:2001ck}, accounting for the Higgs-quartic normalization. The contributions at order $\Lambda^{-3}$ are discussed in Sec.~\ref{sec:explicit-HEFT-SMEFT-map}.

For one Weinberg insertion and one insertion of its Hermitian conjugate, Eqs.~\eqref{eq:dot-Fperp} and \eqref{eq:dot-Fparallel} give
\begin{align}
    \dot F_\perp&\supset-\frac{v^2}{3}(z^4-z)\operatorname{tr}_f(C_5C_5^\dagger), \nonumber \\
    \dot F_\parallel-\dot F_\perp&\supset-v^2z^4\operatorname{tr}_f(C_5C_5^\dagger),~\label{eq:double-Weinberg-metric-running}
\end{align}
Comparing with the dimension-six metric in Eq.~\eqref{eq:SMEFT-radial-embedding}, we obtain
\begin{align}
    \dot C_{H\Box}\supset-\operatorname{tr}_f(C_5C_5^\dagger),\qquad \dot C_{HD}\supset-2\operatorname{tr}_f(C_5C_5^\dagger).~\label{eq:double-Weinberg-H4D2-check}
\end{align}
There are no direct double-Weinberg contributions to the potential and quark mass RGEs. However, through the metric term in Eq.~\eqref{eq:fixed-radius-N}, Eqs.~\eqref{eq:dot-potential} and \eqref{eq:dot-M-complete} give
\begin{align}
    \left.\dot V\right|_\rho&\supset\frac12(m^2\rho^4+\lambda\rho^6)\operatorname{tr}_f(C_5C_5^\dagger), \nonumber \\
    \left.\dot{\mathcal M}_x\right|_\rho&\supset\frac{\rho^3}{2\sqrt2}\operatorname{tr}_f(C_5C_5^\dagger)Y_x-\delta_{x,e}\frac{3\rho^3}{4\sqrt2}C_5C_5^\dagger Y_e.
\end{align}
Comparing powers of $\rho$ in the potential and mass functions, we obtain
\begin{align}
    \dot\lambda&\supset2m^2\operatorname{tr}_f(C_5C_5^\dagger),\qquad \dot C_H\supset-4\lambda\operatorname{tr}_f(C_5C_5^\dagger), \nonumber \\
    \dot C_{uH}&\supset-\operatorname{tr}_f(C_5C_5^\dagger)Y_u,\qquad \dot C_{dH}\supset-\operatorname{tr}_f(C_5C_5^\dagger)Y_d, \nonumber \\
    \dot C_{eH}&\supset\frac32 C_5C_5^\dagger Y_e-\operatorname{tr}_f(C_5C_5^\dagger)Y_e.
\end{align}
There is no double-Weinberg contribution to $\dot m^2$ or $\dot Y_f$.

In the lepton-current sector, Table~\ref{tab:LNC-vector-Majorana-RGE} gives
\begin{align*}
    \left(\dot C_{\psi V7},\dot C_{\psi V8},\dot C_{\psi V9}\right) \supset \frac{z^2}{v^2}n_5^\dagger n_5(6,8,4).
\end{align*}
Using the singlet and triplet Higgs currents in Appendix~\ref{app:SMEFT-Weinberg-checks}, we obtain
\begin{align}
    \dot C_{H\ell}^{(1)}\supset-\frac32 C_5C_5^\dagger,\qquad\dot C_{H\ell}^{(3)}\supset C_5C_5^\dagger.~\label{eq:double-Weinberg-current-RGEs}
\end{align}
The four-lepton tensors become $(\mathbb G_+,\mathbb G_m,\mathbb G_-)=(4,8,4)n_5\otimes n_5^*$ in Table~\ref{tab:LL-majorana-RGE}. Only the Warsaw operator $\mathcal O_{\ell\ell}$ (our $LL5$) is generated, with
\begin{align}
    \dot C_{\ell\ell}^{prst}\supset-\frac12 C_5^{ps}C_5^{*rt}.
\end{align}
These double-Weinberg results reproduce Ref.~\cite{Wang:2023bdw}.

\subsection{Dimension-seven LNV operators~\label{sec:explicit-HEFT-SMEFT-map}}
For one insertion of the Hermitian conjugate of the Weinberg operator and a dimension-six scalar kinetic interaction, the scalar two-fermion beta functions in Table~\ref{tab:LNV-twofermion-RGE} give a contribution proportional to the redundant SMEFT operator of Ref.~\cite{Zhang:2023kvw},
\begin{align}
    R_{\ell HD3}^{(S)pr}=B_{mn}^{pr}[D_\mu(\epsilon H)]^m[D^\mu(\epsilon H)]^n,
\end{align}
where $B_{mn}^{pr}=L_{Lp}^{mT}CL_{Lr}^n$ and $m,n$ are weak indices. Appendix~\ref{app:SMEFT-dim7-scalar-derivatives} gives its beta-function coefficient,
\begin{align*}
    (C_5^*)_{pr}(C_{HD}+2C_{H\Box}).
\end{align*}
For a symmetric flavor coefficient, integration by parts and the weak Schouten identity give, up to a total derivative (see Appendix~\ref{app:SMEFT-dim7-scalar-derivatives}),
\begin{align}
    R_{\ell HD3}^{(S)pr}=&\mathcal O_{\ell HD1}^{(S)pr}-2\mathcal O_{\ell HD2}^{(S)pr} \nonumber \\
    &-B_{mn}^{pr}(\epsilon H)^m[D^2(\epsilon H)]^n.~\label{eq:SMEFT-derivative-RGE-map}
\end{align}
The derivative terms therefore give
\begin{align}
    \dot C_{\ell HD1}^{(S)} \supset C_5^*(C_{HD}+2C_{H\Box}), \qquad \dot C_{\ell HD2}^{(S)} \supset -2C_5^*(C_{HD}+2C_{H\Box}).~\label{eq:ClHD12-RGE-SMEFT}
\end{align}
The SM Higgs EOM is
\begin{align}
    D^2H=-m^2H-2\lambda H(H^\dagger H)-J_Y,~\label{eq:SMEFT-Higgs-EOM-quartic}
\end{align}
where $J_Y=\partial V_D/\partial H^*$ and $V_D$ contains the SM Dirac mass interactions with the sign of the potential.
Applying this EOM to the last term of Eq.~\eqref{eq:SMEFT-derivative-RGE-map} gives
\begin{align}
    -B_{mn}^{pr}(\epsilon H)^m[D^2(\epsilon H)]^n =&m^2(\mathcal O_5^\dagger)^{pr}+2\lambda\mathcal O_{\ell H}^{(S)pr} \nonumber \\
    &+B_{mn}^{pr}(\epsilon H)^m(\epsilon J_Y)^n,~\label{eq:HEFT-derivative-EOM-full}
\end{align}
The first two terms give the Higgs-EOM contributions
\begin{align}
    \dot C_5^*&\supset 2m^2 C_5^*(C_{HD}+2C_{H\Box}), \nonumber \\
    \dot C_{\ell H}^{(S)}&\supset 2\lambda C_5^*(C_{HD}+2C_{H\Box}),~\label{eq:SMEFT-Higgs-EOM-beta}
\end{align}
where the factor of two in the first line follows from the normalization of the Weinberg interaction. The last term of Eq.~\eqref{eq:HEFT-derivative-EOM-full}, with coefficient $(C_5^*)_{pr}(C_{HD}+2C_{H\Box})$, generates the four-fermion contributions discussed below.

For the same scalar deformation and the dimension-six charged-lepton Yukawa interaction, the beta function of $C_{LV}$ in Table~\ref{tab:LNV-twofermion-RGE} gives
\begin{align}
    \dot C_{LV}\supset-\frac{iv^3w^3}{2\sqrt2}C_5^\dagger \left[C_{eH}+\left(2C_{H\Box}-\frac32C_{HD}\right)Y_e\right].~\label{eq:KLV-SMEFT-d7}
\end{align}
Using $\mathcal O_{\ell eHD}^{pr}=-iv^3w^3\mathcal O_{LV}^{pr}/(2\sqrt2)$, as derived in Appendix~\ref{app:SMEFT-dim7-vector}, we obtain
\begin{align}
    \dot C_{\ell eHD} \supset \left(2C_{H\Box}-\frac32C_{HD}\right)C_5^\dagger Y_e +C_5^\dagger C_{eH}.~\label{eq:CleHD-RGE-SMEFT}
\end{align}
For the Weinberg and nonderivative dimension-seven Majorana coefficients at order $\Lambda^{-3}$, the fixed-radius projection in Eq.~\eqref{eq:fixed-radius-N} gives the following terms from the scalar kinetic and potential deformations and the dimension-seven Majorana interaction (see Appendix~\ref{app:SMEFT-dim7-nonderivative}):
\begin{align}
    \left.\dot{\mathcal N}\right|_\rho &\supset-\frac{\rho^2}{2}\left[4m^2(3C_{H\Box}-C_{HD})C_5^*+16m^2C_{\ell H}^{(S)}\right],~\label{eq:C5-fixed-radius-subleading}
\end{align}
and
\begin{align}
    \left.\dot{\mathcal N}\right|_\rho \supset{}&-\frac{\rho^4}{2}C_5^*\left[-6C_H+\left(28\lambda-\frac{10}{3}g^2\right)C_{H\Box}\right. \nonumber \\
    &\left.\hspace{15mm}+\left(-8\lambda-\frac32g'^2+\frac32g^2\right)C_{HD}\right].~\label{eq:ClH-direct-SMEFT}
\end{align}
We match the coefficients of $\rho^2$ and $\rho^4$, add the Higgs-EOM contributions in Eq.~\eqref{eq:SMEFT-Higgs-EOM-beta} and conjugate the Weinberg beta function to obtain
\begin{align}
    \left.\dot C_5\right|_{\Lambda^{-3}}&\supset 2m^2\left[C_5(8C_{H\Box}-C_{HD})+8C_{\ell H}^{(S)*}\right],~\label{eq:C5-subleading-HEFT-closed} \\
    \dot C_{\ell H}^{(S)}&\supset C_5^*\left[-6C_H+\left(32\lambda-\frac{10}{3}g^2\right)C_{H\Box} +\left(-6\lambda-\frac32g'^2+\frac32g^2\right)C_{HD}\right].~\label{eq:ClH-physical-C5C6-SMEFT}
\end{align}

For two insertions of the Hermitian conjugate of the Weinberg operator and one insertion of the Weinberg operator, the Majorana-dependent field-redefinition integrals in Eq.~\eqref{eq:dot-N-complete} vanish since $\mathcal N$, $\mathcal N'$ and $\mathcal N''$ are real multiples of the same flavor matrix. The cubic terms in the Majorana RGE and the quadratic Majorana term in the scalar metric RGE give
\begin{align}
    \Gamma_{\mathcal N}^{\rm red} &\supset \frac{z^4}{v^2}(8+2+2-2)n_5n_5^\dagger n_5, \nonumber \\
    -\frac{\mathcal N'}{F_\perp'}\Gamma_\perp^{\rm red} &\supset \frac{4z^4}{v^2}n_5\operatorname{tr}_f(n_5^\dagger n_5).
\end{align}
Using Eq.~\eqref{eq:n5-C5-map} in their sum and comparing the coefficient of $\rho^4$, we obtain
\begin{align}
    \dot C_{\ell H}^{(S)}\supset C_5^*\operatorname{tr}_f(C_5C_5^\dagger)+\frac52 C_5^\dagger C_5 C_5^\dagger.
\end{align}

The dimension-six Yukawa-like contributions follow from Eq.~\eqref{eq:fixed-radius-N}, including the mass products and integrals in Eq.~\eqref{eq:dot-N-complete} (see Appendix~\ref{app:SMEFT-dim7-nonderivative}):
\begin{align}
    \dot C_{\ell H}^{(S)}\supset{}&-2C_5^*\operatorname{tr}_f\!\left(C_{eH}Y_e^\dagger+3C_{dH}Y_d^\dagger+3Y_uC_{uH}^\dagger\right) \nonumber \\
    &+C_5^\dagger C_{eH}Y_e^\dagger+\frac12 C_5^\dagger Y_eC_{eH}^\dagger+\text{transp.},~\label{eq:ClH-fH-HEFT-closed}
\end{align}
where the transpose applies only to the two matrix products on the second line.

The dimension-seven four-fermion coefficients follow from Table~\ref{tab:LNV-fourfermion-RGE} and the last term of Eq.~\eqref{eq:HEFT-derivative-EOM-full}. For example, the three LR operators in the up sector obey
\begin{align}
    {\mathcal O_{SQ,LR}^{S,1}}^{\alpha\beta\gamma\lambda} +{\mathcal O_{SQ,LR}^{S,T}}^{\alpha\beta\gamma\lambda} +{\mathcal O_{SQ,LR}^{\epsilon T}}^{\alpha\beta\gamma\lambda} \longrightarrow \frac{2\sqrt2}{vw}\, \mathcal O_{\bar q u\ell\ell H}^{\gamma\lambda\alpha\beta}.~\label{eq:up-HEFT-SMEFT-polar-map}
\end{align}
For the dimension-six up-type Yukawa interaction, the three beta functions in Table~\ref{tab:LNV-fourfermion-RGE} each contain
\begin{align*}
    -\frac{vw}{\sqrt2}(C_5^*)^{\alpha\beta}(C_{uH})^{\gamma\lambda}.
\end{align*}
This operator identity gives the direct term proportional to $C_{uH}$ in the SMEFT beta function. The scalar-metric contribution and the Higgs-EOM term give
\begin{align*}
    \dot C_{\bar q u\ell\ell H}^{prst}&\supset -C_{HD}Y_u^{pr}C_5^{*st}+(C_{HD}+2C_{H\Box})Y_u^{pr}C_5^{*st}.
\end{align*} Combining these terms and the analogous down-sector reduction in Appendix~\ref{sec:SMEFT-five-open-closure}, we obtain
\begin{align}
    \dot C_{\bar q u\ell\ell H}^{prst}&\supset-2(C_{uH}-C_{H\Box}Y_u)^{pr}C_5^{*st}, \nonumber \\
    \dot C_{\bar d\ell q\ell H1}^{prst}&\supset4(C_{dH}^\dagger-C_{H\Box}Y_d^\dagger)^{ps}C_5^{*rt}, \nonumber \\
    \dot C_{\bar d\ell q\ell H2}^{prst}&\supset-2(C_{dH}^\dagger-C_{H\Box}Y_d^\dagger)^{ps}C_5^{*rt}.~\label{eq:semileptonic-source-restricted-closed}
\end{align}
The corresponding leptonic contributions, in the flavor representations of Ref.~\cite{Zhang:2023kvw}, are
\begin{align}
    \dot C_{\bar e\ell\ell\ell H}^{(S),prst}&\supset\frac23\sum_{\mathrm{cyc}(r,s,t)}(C_{eH}^\dagger-C_{H\Box}Y_e^\dagger)^{pr}C_5^{*st}, \nonumber \\
    \dot C_{\bar e\ell\ell\ell H}^{(M),prst}&\supset\left(\frac12C_{eH}^\dagger-C_{H\Box}Y_e^\dagger\right)^{pr}C_5^{*st} \nonumber \\
    &\quad-\left(\frac12C_{eH}^\dagger-C_{H\Box}Y_e^\dagger\right)^{pt}C_5^{*rs},~\label{eq:eellllH-source-restricted-closed}
\end{align}
where the sum runs over the three cyclic permutations of $(r,s,t)$. These insertions give no contribution to $\dot C_{\bar e\ell\ell\ell H}^{(A)}$, and the $C_{HD}$ terms cancel in all these four-fermion coefficients.

The above dimension-seven contributions agree with Ref.~\cite{Zhang:2023kvw}. For the four-fermion coefficients, we obtain the direct and Higgs-EOM contributions from the HEFT RGEs and use the fermionic EOM reduction of that reference for the additional mixed-flavor term, which remains to be derived independently from HEFT. For the LO insertions considered, the dipole beta functions vanish.

\subsection{Higher-dimensional Majorana self-mixing}
The Majorana function describes the nonderivative SMEFT Majorana tower of Ref.~\cite{Liao:2010ku}, whose dimension-nine member appears in Refs.~\cite{Liao:2020jmn,Li:2020xlh}. We write
\begin{align}
    \mathcal L\supset{}&\frac12(C_5^*)_{pr}(\mathcal O_5^\dagger)^{pr} \nonumber \\
    &+\sum_{d=7,9,\ldots}(C_d)_{pr}(H^\dagger H)^{(d-5)/2}(\mathcal O_5^\dagger)^{pr}+\mathrm{h.c.},~\label{eq:higher-majorana-tower}
\end{align}
where $C_7=C_{\ell H}^{(S)}$. For the beta function of the dimension-five member of the tower, we use $C_{d=5}=C_5^*$, with the factor $1/2$ displayed above.
For the self-mixing of a single Majorana interaction with SM couplings, $\mathcal N=n_dz^{d-3}$, where $n_d=-v^{d-3}C_d/2^{(d-5)/2}$ for $d\ge7$. The mass derivative functions are
\begin{align}
    \mathcal N''&=(d-3)(d-4)n_dz^{d-5}, \nonumber \\
    \mathcal D_\perp^{\mathcal N}&=(d-5)n_dz^{d-5},\qquad \mathcal D_\parallel^{\mathcal N}=(d-7)n_dz^{d-5}.
\end{align}
Keeping the terms proportional to $z^{d-3}$, Eq.~\eqref{eq:dot-N-complete} gives
\begin{align}
    \Gamma_{\mathcal N}^{\rm red}\supset{}&\left[\big(3(d-3)^2-8\big)\lambda+\frac{3d-3}{4}g^2+\frac{d+3}{4}g'^2\right]\mathcal N \nonumber \\
    &-\frac32[\mathcal N Y_eY_e^\dagger+(Y_eY_e^\dagger)^T\mathcal N].
\end{align}
Since $\mathcal N'/F_\perp'=(d-3)\mathcal N/(2z^2)$, the metric term in Eq.~\eqref{eq:fixed-radius-N} is
\begin{align*}
    -\frac{\mathcal N'}{F_\perp'}\Gamma_\perp^{\rm red} =-\frac{d-3}{2}(6g^2+2g'^2-2T_Y)\mathcal N.
\end{align*}
Combining these terms at order $z^{d-3}$ gives
\begin{align}
    \left.\dot C_d\right|_{\rm SM\,self}=&\left[\big(3(d-3)^2-8\big)\lambda+(d-3)T_Y-\frac{9d-33}{4}g^2-\frac{3d-15}{4}g'^2\right]C_d \nonumber \\
    &-\frac32\left[C_dY_eY_e^\dagger+(Y_eY_e^\dagger)^TC_d\right],\qquad d=5,7,9,\ldots .~\label{eq:majorana-tower-self}
\end{align}
For $d=5$ with $C_d=C_5^*$, Eq.~\eqref{eq:majorana-tower-self} reproduces the Weinberg beta function in Eq.~\eqref{eq:beta-n5-physical}; for $d=7$ with $C_d=C_{\ell H}^{(S)}$, it reproduces the self-mixing terms in Eq.~(9) of Ref.~\cite{Zhang:2023ndw}. For odd dimensions $d\geq9$, Eq.~\eqref{eq:majorana-tower-self} predicts the one-loop self-mixing of this nonderivative Majorana tower with SM couplings.

\subsection{Dimension-ten four-lepton LNV operators}
The lowest-dimensional baryon-number-conserving $|\Delta L|=4$ operators in SMEFT with at least two lepton generations belong to the dimension-ten $L_L^4H^4$ class~\cite{Henning:2015alf,Harlander:2023psl,Heeck:2025btc}. Their phenomenological relevance to neutrinoless quadruple beta decay was discussed in Ref.~\cite{Heeck:2013rpa}. We use
\begin{align}
    \mathcal L_{10}\supset \sum_{prst} C_{10}^{prst}(\mathcal O_5^\dagger)^{pr}(\mathcal O_5^\dagger)^{st}+\mathrm{h.c.},\qquad C_{10}=\mathbb P_{22}C_{10},
\end{align}
where $\mathbb P_{22}$ removes the fully symmetric flavor component, as in Eq.~\eqref{eq:DL4-flavor-projector}.

The four-lepton beta function in Eq.~\eqref{eq:beta-L4} is determined by the tensor $\mathbb K$ in Eq.~\eqref{eq:DL4-tensor-main}. For the flat metric, a pair of terms $n_{a+3}z^a$ and $n_{b+3}z^b$ in the Majorana function, with $a,b=2,4,6,\ldots$, contributes to this tensor as
\begin{align}
    &\left[a(a-1)b(b-1)+2(a-2)(b-2)+(a-4)(b-4)-8(a-1)(b-1)\right] \nonumber \\
    &\hspace{35mm}\times z^{a+b-4}n_{a+3}\otimes n_{b+3},
\end{align}
where the ordered pairs of powers are summed. The terms quadratic in $n_5$ and bilinear in $n_5,n_7$ vanish. In particular,
\begin{align}
    \left.\dot C_{L^4}\right|_{C_5^*\otimes C_5^*}=0.~\label{eq:SMEFT-DL4-zero}
\end{align}
The surviving terms through order $\Lambda^{-6}$ are
\begin{align}
    \mathbb K=z^4\left[80n_7\otimes n_7+16(n_5\otimes n_9+n_9\otimes n_5)\right],
\end{align}
where $n_9=-v^6 C_9/4$. Using Eq.~\eqref{eq:Weinberg-HEFT-map}, the four-lepton HEFT beta function in Eq.~\eqref{eq:beta-L4} gives
\begin{align}
    \left.\dot C_{10}\right|_{\rm flat}&=-\frac{\mathbb P_{22}\mathbb K}{2v^8z^4} \nonumber \\
    &=-\mathbb P_{22}\left[10C_7\otimes C_7+C_5^*\otimes C_9+C_9\otimes C_5^*\right].~\label{eq:dim10-flat-source}
\end{align}
The vanishing scalar curvature also implies vanishing LNV scalar derivative beta functions in Table~\ref{tab:LNV-twofermion-RGE}, so no additional contributions arise from their Higgs-EOM reduction. Equation~\eqref{eq:dim10-flat-source} thus gives the one-loop source for the dimension-ten coefficient from the nonderivative Majorana interactions in the flat-metric limit.

Scalar-metric deformations give further contributions to the four-lepton HEFT beta function, as detailed in Appendix~\ref{app:dim10-source}. The dimension-eight scalar kinetic operators belong to the $H^6D^2$ class~\cite{Murphy:2020rsh,Li:2020gnx}, for which we use
\begin{align}
    \mathcal L_8\supset C_{8a}(H^\dagger H)\partial_\mu(H^\dagger H)\partial^\mu(H^\dagger H)+C_{8b}(H^\dagger H)|H^\dagger D_\mu H|^2.~\label{eq:dim8-metric-convention}
\end{align}
With this convention, the direct four-lepton contribution is
\begin{align}
    \left.\dot C_{10}\right|_{\rm metric,dir}=&\mathbb P_{22}\bigg[(C_{HD}-14C_{H\Box})(C_5^*\otimes C_7+C_7\otimes C_5^*) \nonumber \\
    &+\left(C_{8a}-18C_{H\Box}^2+4C_{H\Box}C_{HD}-\frac14 C_{HD}^2\right)C_5^*\otimes C_5^*\bigg].~\label{eq:dim10-metric-source}
\end{align}
Note that the direct contribution does not depend on $C_{8b}$. To obtain the full result at order $\Lambda^{-6}$ for these insertions, we still need to reduce the dimension-seven and dimension-nine LNV two-fermion derivative operators using the Higgs EOM, including the dimension-five and dimension-seven Majorana interactions and the dimension-six scalar kinetic corrections at the corresponding orders.

\section{Conclusions~\label{sec:con}}

In this work, we have calculated the one-loop divergences of LNV HEFT with custodial symmetry breaking at LO and derived the RGEs induced by the LO Lagrangian through $\mathcal O(p^4)$. We have kept the two Goldstone kinetic functions and the Dirac and Majorana mass matrices as general functions of the Higgs field. From our results, one can obtain the RGEs for their individual Taylor coefficients as well as those of the NLO Wilson coefficients.

For a custodial-breaking scalar metric, the electroweak gauge beta functions in our convention differ from those in the custodial limit starting at quadratic order in the deformation. The Majorana interaction renormalizes both the LNC and LNV sectors. In particular, Eq.~\eqref{eq:custodial-metric-source-check} shows that $F_\parallel=F_\perp$ is not preserved by RG evolution in the presence of Majorana masses, even for $g'=0$. Furthermore, even if the $|\Delta L|=4$ four-lepton coefficients vanish at the matching scale, they can be generated by two Majorana insertions. Their running depends on the flavor structures of the Majorana mass matrix and its Higgs derivatives.

In the custodial limit without Majorana interactions, our results agree with Refs.~\cite{Buchalla:2017jlu,Buchalla:2020kdh}, apart from three lepton-current beta functions. The differences can be accounted for by retaining the mass-independent gauge term in the operator projection of Ref.~\cite{Buchalla:2020kdh}. In the SMEFT limit, we recover the Weinberg and double-Weinberg running and the dimension-seven contributions discussed in Sec.~\ref{sec:SMEFT-limit}, with the additional mixed-flavor term taken from the fermionic EOM reduction of Ref.~\cite{Zhang:2023kvw}.

Beyond dimension seven in SMEFT, Eq.~\eqref{eq:majorana-tower-self} gives the one-loop self-mixing with SM couplings of $(H^\dagger H)^{(d-5)/2}\mathcal O_5^\dagger$ for all odd $d\geq9$. For a flat scalar metric, neither two dimension-five Majorana insertions nor mixed dimension-five and dimension-seven Majorana insertions generate $|\Delta L|=4$ four-lepton operators at one loop. The first sources from nonderivative Majorana interactions are the products of two dimension-seven coefficients and of dimension-five and dimension-nine coefficients, which induce the dimension-ten four-lepton operators. We also derive the direct corrections from scalar-metric deformations in Eq.~\eqref{eq:dim10-metric-source}; completing the result requires the higher-order Higgs-EOM reduction described in Sec.~\ref{sec:SMEFT-limit}.

Although the conventional HEFT chiral expansion is organized in even chiral orders according to the loop expansion~\cite{Buchalla:2013eza}, LNV interactions at $\mathcal O(p^3)$ may occur depending on the underlying symmetry-breaking interactions. It would be interesting to investigate how such interactions arise in UV models, how their coefficients run and how they contribute to the RGEs of higher-order operators.

With the RGEs obtained in this work and the matching results of UV models, e.g. the type-II seesaw model in Ref.~\cite{Ge:2026dxh}, one can study the correlations between LNV processes such as neutrinoless double-beta decay and same-sign dilepton production, and Higgs and electroweak precision observables at different scales.

\Needspace{9\baselineskip}
\begin{acknowledgments}
The author thanks ChatGPT (OpenAI) for proofreading and improving the presentation of the manuscript, cross-checking the results of the author's code and identifying sign errors in its original output for the scalar-manifold curvature. The author takes full responsibility for the final results and manuscript. This work is supported by IBS under project code IBS-R018-D1.
\end{acknowledgments}

\appendix

\section{Background-field calculation~\label{subsec:component-data}}
We give the components of the quadratic operators in the orthonormal frame of Sec.~\ref{subsec:quadratic-heft-blocks} and the contractions used in Sec.~\ref{subsec:majorana-mixed-div}.

\subsection{Scalar geometry~\label{subsec:scalar-geometry}}
For the scalar metric in Eq.~\eqref{eq:scalar-metric}, the connection and curvature can be expressed in terms of
\begin{align}
    \kappa_\alpha\equiv\frac{F_\alpha'}{2\sqrt{F_\alpha}},\qquad q\equiv\frac{2F_\perp-F_\parallel}{2F_\perp}, \qquad s\equiv\frac{\sqrt{F_\parallel}}{2\sqrt{F_\perp}},~\label{eq:connection-radial-components}
\end{align}
where $\alpha=\perp,\parallel$ denotes the Goldstone directions $\hat1,\hat2$ and $\hat3$, respectively. The coframe of Sec.~\ref{subsec:quadratic-heft-blocks} obeys the Maurer--Cartan relation $d\vartheta^a=\epsilon_{abc}\vartheta^b\wedge\vartheta^c/2$. Solving the torsion-free condition $de^{\hat a}+\omega^{\hat a}{}_{\hat b}\wedge e^{\hat b}=0$ for the Levi--Civita connection $\omega$, and including the gauge action as in Eq.~\eqref{eq:scalar-pullback-connection}, gives the independent components of $N_{s,\mu}$,
\begin{align}
    (N_{s,\mu})_{\hat 0\hat 1}&=i\frac12\kappa_\perp\braket{\sigma^1 U^\dagger V_\mu U},& (N_{s,\mu})_{\hat 0\hat 2}&=i\frac12\kappa_\perp\braket{\sigma^2 U^\dagger V_\mu U}, \nonumber \\
    (N_{s,\mu})_{\hat 0\hat 3}&=i\frac12\kappa_\parallel\braket{TV_\mu},& (N_{s,\mu})_{\hat 1\hat 2}&=-iq\braket{TV_\mu}+g'B_\mu, \nonumber \\
    (N_{s,\mu})_{\hat 1\hat 3}&=is\braket{\sigma^2 U^\dagger V_\mu U},& (N_{s,\mu})_{\hat 2\hat 3}&=-is\braket{\sigma^1 U^\dagger V_\mu U}.~\label{eq:I34-dirac-N}
\end{align}

We denote the independent components of the curvature two-form $d\omega+\omega\wedge\omega$ by
\begin{align*}
    R_{h\perp}&=R_{\hat 0\hat 1\hat 0\hat 1}=R_{\hat 0\hat 2\hat 0\hat 2},& R_{h\parallel}&=R_{\hat 0\hat 3\hat 0\hat 3}, \\
    R_{\perp\parallel}&=R_{\hat 1\hat 3\hat 1\hat 3}=R_{\hat 2\hat 3\hat 2\hat 3},& R_{\perp\perp}&=R_{\hat 1\hat 2\hat 1\hat 2}, \\
    -R_{\rm mix}&=R_{\hat 0\hat 1\hat 2\hat 3}=R_{\hat 0\hat 2\hat 3\hat 1},& 2R_{\rm mix}&=R_{\hat 0\hat 3\hat 1\hat 2}.
\end{align*}
In terms of the metric functions,
\begin{align}
    R_{h\alpha}&=-\frac{\kappa_\alpha'}{v^2\sqrt{F_\alpha}},\qquad \alpha=\perp,\parallel,\qquad R_{\perp\perp}=\frac{4-3F_\parallel/F_\perp-\kappa_\perp^2}{v^2F_\perp}, \nonumber \\
    R_{\perp\parallel}&=\frac1{v^2F_\perp}\left(\frac{F_\parallel}{F_\perp}-\sqrt{\frac{F_\perp}{F_\parallel}}\kappa_\perp\kappa_\parallel\right),\qquad R_{\rm mix}=\frac1{v^2F_\perp}\left(\sqrt{\frac{F_\parallel}{F_\perp}}\kappa_\perp-\kappa_\parallel\right). ~\label{eq:curvature-components}
\end{align}
The following derivative identities, used in the gauge-EOM reduction in Appendix~\ref{app:gauge-EOM-reduction}, follow from these definitions:
\begin{align}
    \kappa_\perp'&=-v^2\sqrt{F_\perp}R_{h\perp},& \kappa_\parallel'&=-v^2\sqrt{F_\parallel}R_{h\parallel}, \nonumber \\
    s'&=-\frac{v^2}{2}\sqrt{F_\perp}R_{\rm mix},& q'&=v^2\sqrt{F_\parallel}R_{\rm mix}.
\end{align}

\subsection{Scalar quadratic terms~\label{subsec:scalar-hessians}}
\paragraph{Bosonic contribution.}
In Eq.~\eqref{eq:bosonic-endomorphism-content}, the potential Hessian and the gauge-fixing term are diagonal in the orthonormal frame. Thus,
\begin{align*}
    E_{\hat a\hat b}=R_{\hat a\hat c\hat b\hat d}u_\mu^{\hat c}u^{\hat d\mu}+\operatorname{diag}(D_h,D_\perp,D_\perp,D_\parallel)_{\hat a\hat b},
\end{align*}
where
\begin{align}
    D_h&\equiv\frac{V''}{v^2}, & D_\perp&\equiv\frac{F_\perp'V'}{2F_\perp v^2}+\frac{g^2v^2}{4}F_\perp, & D_\parallel&\equiv\frac{F_\parallel'V'}{2F_\parallel v^2}+\frac{(g^2+g'^2)v^2}{4}F_\parallel.~\label{eq:D-functions-final}
\end{align}

\paragraph{Dirac and Majorana contributions.}
To evaluate the Hessians in Eqs.~\eqref{eq:dirac-mass-hessian} and \eqref{eq:majorana-mass-hessian}, we define the following functions for $M=\mathcal M_f$ or $\mathcal M_x$,
\begin{align}
    \mathcal T_\alpha[M]&=\left(\frac{M}{\sqrt{F_\alpha}}\right)',\qquad \mathcal D_\alpha[M]=\frac{F_\alpha'M'/2-M}{F_\alpha}, \nonumber \\
    k&=\frac{F_\parallel-F_\perp}{F_\perp^{3/2}\sqrt{F_\parallel}},~\label{eq:Dirac-Hessian-functions}
\end{align}
For the Majorana Hessian in Eq.~\eqref{eq:majorana-mass-hessian}, we use
\begin{align}
    \mathcal T_\alpha^{\mathcal N}&=\mathcal T_\alpha[\mathcal N],\qquad \alpha=\perp,\parallel, \nonumber \\
    \mathcal D_\perp^{\mathcal N}&=\frac{F_\perp'\mathcal N'/2-2\mathcal N}{F_\perp},\qquad \mathcal D_\parallel^{\mathcal N}=\frac{F_\parallel'\mathcal N'/2-4\mathcal N}{F_\parallel}, \nonumber \\
    \mathcal D_m^{\mathcal N}&=\frac{F_\parallel-2F_\perp}{F_\perp^{3/2}\sqrt{F_\parallel}}\mathcal N.~\label{eq:Majorana-Hessian-components}
\end{align}

For example, the Higgs-direction connection term in $\nabla_{\hat1}\nabla_{\hat1}$ is $F_\perp'\partial_\eta/(2v^2F_\perp)$. The two Goldstone derivatives give, for the Dirac and Majorana functions, respectively,
\begin{align*}
    -\frac{UM}{v^2F_\perp},\qquad -\frac{2U^*(P_++P_-)\mathcal N U^\dagger}{v^2F_\perp}.
\end{align*}
Combining the two terms gives the $\hat1\hat1$ entries below. Factoring out the Goldstone matrices as in Sec.~\ref{subsec:quadratic-heft-blocks}, we obtain
\begin{align*}
    \begin{array}{c|cc}
    \hat a\hat b & v^2 U^\dagger\nabla_{\hat a}\nabla_{\hat b}(UM) & v^2 U^T\nabla_{\hat a}\nabla_{\hat b}(S\mathcal N)U \\[2pt]\hline
    00 & M'' & P_+\mathcal N'' \\[2pt]
    01 & i\sigma_1\mathcal T_\perp[M] & -i\sigma_1\mathcal T_\perp^{\mathcal N} \\[2pt]
    02 & i\sigma_2\mathcal T_\perp[M] & -\sigma_1\mathcal T_\perp^{\mathcal N} \\[2pt]
    03 & i\sigma_3\mathcal T_\parallel[M] & -2iP_+\mathcal T_\parallel^{\mathcal N} \\[2pt]
    11 & \mathcal D_\perp[M] & P_+\mathcal D_\perp^{\mathcal N}-2P_-\mathcal N/F_\perp \\[2pt]
    22 & \mathcal D_\perp[M] & P_+\mathcal D_\perp^{\mathcal N}+2P_-\mathcal N/F_\perp \\[2pt]
    33 & \mathcal D_\parallel[M] & P_+\mathcal D_\parallel^{\mathcal N} \\[2pt]
    12 & 0 & 2iP_-\mathcal N/F_\perp \\[2pt]
    13 & -ik\sigma_2 M & \sigma_1\mathcal D_m^{\mathcal N} \\[2pt]
    23 & ik\sigma_1 M & -i\sigma_1\mathcal D_m^{\mathcal N}
    \end{array}
\end{align*}
The remaining components follow from symmetry under $\hat a\leftrightarrow\hat b$. Contracting these Hessians with $E$ gives the coefficient functions in Eqs.~\eqref{eq:dirac-scalar-coefficients-main}, \eqref{eq:majorana-scalar-coefficients-main} and \eqref{eq:C-majorana-2f}; the products of two mass Hessians give the four-fermion poles in Sec.~\ref{sec:complete-one-loop-divergences}.

\subsection{Fermion connections~\label{subsec:fermion-quadratic-blocks}}
From the fermion kinetic terms in Eq.~\eqref{eq:LO-full}, the quark connections in Eq.~\eqref{eq:general-quadratic-blocks} are
\begin{align*}
    \lambda_{q,\mu}&=g_sG_\mu+gW_\mu+g'B_\mu Y_L^q,\qquad \rho_{q,\mu}=g_sG_\mu+g'B_\mu Y_R^q.
\end{align*}
For the lepton multiplet in Eq.~\eqref{eq:left-Weyl-mass-matrix}, the left-handed connection is
\begin{align*}
    \lambda_{\ell,\mu}=\begin{pmatrix}
    gW_\mu-\frac12g'B_\mu\mathbf1_2&0 \\
    0&g'B_\mu
    \end{pmatrix},
\end{align*}
where flavor identity matrices are implicit and $\rho_{\ell,\mu}=-\lambda_{\ell,\mu}^T$.

\subsection{Majorana contributions to the derivative poles~\label{app:completed-lepton-contractions}}
The additional LNC derivative pole in Eq.~\eqref{eq:completed-lepton-derivative-pole} is quadratic in $\nabla_{\hat a}(S\mathcal N)$, while the $|\Delta L|=2$ pole also contains the derivative of $\mathbf M_D=(Un_-\mathcal M_e)^*$. Since the coframe is invariant under left multiplication of $U$, we can evaluate these derivatives at $U=\mathbf1$ and recover their Goldstone dependence at fixed $h$ by
\begin{align*}
    \nabla_{\hat a}(S\mathcal N)&=U^*\left.\nabla_{\hat a}(S\mathcal N)\right|_{U=\mathbf1}U^\dagger,\qquad \nabla_{\hat a}\mathbf M_D=U^*\left.\nabla_{\hat a}\mathbf M_D\right|_{U=\mathbf1}, \\
    \nabla_{\hat b}\nabla_{\hat a}(S\mathcal N)&=U^*\left.\nabla_{\hat b}\nabla_{\hat a}(S\mathcal N)\right|_{U=\mathbf1}U^\dagger.
\end{align*}
To restore the $U$ dependence, we multiply the diagonal contractions by $U$ from the left and $U^\dagger$ from the right, and the lower-left contractions by $U^\dagger$ from the right. At $U=\mathbf1$, we have
\begin{align}
    v\nabla_{\hat 0}(S\mathcal N)&=P_+\mathcal N',&v\nabla_{\hat 0}\mathbf M_D&=n_-\mathcal M_e'^*, \nonumber \\
    v\nabla_{\hat 1}(S\mathcal N)&=-\frac{i\sigma_1\mathcal N}{\sqrt{F_\perp}},&v\nabla_{\hat 1}\mathbf M_D&=-\frac{i n_+\mathcal M_e^*}{\sqrt{F_\perp}}, \nonumber \\
    v\nabla_{\hat 2}(S\mathcal N)&=-\frac{\sigma_1\mathcal N}{\sqrt{F_\perp}},&v\nabla_{\hat 2}\mathbf M_D&=\frac{n_+\mathcal M_e^*}{\sqrt{F_\perp}}, \nonumber \\
    v\nabla_{\hat 3}(S\mathcal N)&=-\frac{2iP_+\mathcal N}{\sqrt{F_\parallel}},&v\nabla_{\hat 3}\mathbf M_D&=\frac{i n_-\mathcal M_e^*}{\sqrt{F_\parallel}}.~\label{eq:completed-first-variations}
\end{align}
\paragraph{Kinetic residues.}
Summing the scalar directions in Eq.~\eqref{eq:completed-first-variations}, we obtain
\begin{align*}
    \left.v^2[\nabla^{\hat a}(S\mathcal N)]^\dagger\nabla_{\hat a}(S\mathcal N)\right|_{U=\mathbf1} &=\frac{2}{F_\perp}\mathcal N^\dagger\mathcal N+P_+\left(\mathcal N'^\dagger\mathcal N'+\frac{4}{F_\parallel}\mathcal N^\dagger\mathcal N\right), \\
    \left.v^2(\nabla^{\hat a}\mathbf M_D)^\dagger\nabla_{\hat a}(S\mathcal N)\right|_{U=\mathbf1}&=0,
\end{align*}
where the $\hat 0,\hat 3$ cross terms vanish separately and the $\hat 1,\hat 2$ terms cancel. Hermiticity implies that both off-diagonal kinetic blocks vanish. Restoring $P_+\to\Pi_+$ gives Eq.~\eqref{eq:ZN-final}.

\paragraph{LNC currents.}
By Eq.~\eqref{eq:mixed-covariant-chain-rule}, the current in Eq.~\eqref{eq:completed-lepton-normal-contraction} is the first-derivative--Hessian contraction multiplied by $v^2u_\mu^{\hat b}$. Using the Hessians in Appendix~\ref{subsec:scalar-hessians}, we obtain
\begin{align*}
    \begin{array}{c|l}
    \hat b & \left.v^3[\nabla^{\hat a}(S\mathcal N)]^\dagger\nabla_{\hat b}\nabla_{\hat a}(S\mathcal N)\right|_{U=\mathbf1} \\[2pt]\hline
    \hat0 & \displaystyle \frac{2\mathcal N^\dagger\mathcal T_\perp^{\mathcal N}}{\sqrt{F_\perp}}+P_+\left(\mathcal N'^\dagger\mathcal N''+\frac{4\mathcal N^\dagger\mathcal T_\parallel^{\mathcal N}}{\sqrt{F_\parallel}}\right) \\[6pt]
    \hat1 & \displaystyle -i\tau_+\left[\mathcal N'^\dagger\mathcal T_\perp^{\mathcal N}+\frac{4\mathcal N^\dagger\mathcal N}{F_\perp^{3/2}}-\frac{2\mathcal N^\dagger\mathcal D_m^{\mathcal N}}{\sqrt{F_\parallel}}\right]+\frac{i\tau_-\mathcal N^\dagger\mathcal D_\perp^{\mathcal N}}{\sqrt{F_\perp}} \\[6pt]
    \hat2 & \displaystyle -\tau_+\left[\mathcal N'^\dagger\mathcal T_\perp^{\mathcal N}+\frac{4\mathcal N^\dagger\mathcal N}{F_\perp^{3/2}}-\frac{2\mathcal N^\dagger\mathcal D_m^{\mathcal N}}{\sqrt{F_\parallel}}\right]-\frac{\tau_-\mathcal N^\dagger\mathcal D_\perp^{\mathcal N}}{\sqrt{F_\perp}} \\[6pt]
    \hat3 & \displaystyle 2i\left\{P_+\left[-\mathcal N'^\dagger\mathcal T_\parallel^{\mathcal N}+\frac{\mathcal N^\dagger\mathcal D_\parallel^{\mathcal N}}{\sqrt{F_\parallel}}\right]+\frac{\mathcal N^\dagger\mathcal D_m^{\mathcal N}}{\sqrt{F_\perp}}\right\}
    \end{array}
\end{align*}
We contract these expressions with $u_\mu^{\hat b}/v$, where
\begin{align*}
    \frac{u_\mu^{\hat0}}{v}=\partial_\mu\eta,\qquad \frac{u_\mu^{\hat i}}{v}=-\frac{i\sqrt{F_{\alpha(i)}}}{2}\braket{\sigma_i U^\dagger V_\mu U},
\end{align*}
with $\alpha(1)=\alpha(2)=\perp$ and $\alpha(3)=\parallel$. The background derivative is retained at general $U$. Using
\begin{align*}
    U\tau_+U^\dagger\braket{\tau_-U^\dagger V_\mu U}&=\Pi_+V_\mu\Pi_-, \\
    U\tau_-U^\dagger\braket{\tau_+U^\dagger V_\mu U}&=\Pi_-V_\mu\Pi_+,\qquad \braket{\sigma_3U^\dagger V_\mu U}=\braket{TV_\mu},
\end{align*}
we obtain Eq.~\eqref{eq:J-majorana-final}.

\paragraph{$|\Delta L|=2$ current.}
The off-diagonal current blocks are related by the product rule
\begin{align}
    \mathcal J_\mu[X]+\mathcal J_\mu[X]^\dagger=v^2D_\mu\mathcal Z[X].~\label{eq:kinetic-current-identity}
\end{align}
Since the off-diagonal kinetic blocks vanish, the upper-right current block is minus the Hermitian conjugate of the lower-left block. At $U=\mathbf1$, the lower-left contractions are
\begin{align*}
    \begin{array}{c|l}
    \hat b & \left.v^3(\nabla^{\hat a}\mathbf M_D)^\dagger\nabla_{\hat b}\nabla_{\hat a}(S\mathcal N)\right|_{U=\mathbf1} \\[2pt]\hline
    \hat0 & 0 \\[3pt]
    \hat1 & \displaystyle -\frac{i n_+^T}{\sqrt{F_\perp}}\mathcal K_{LV}^T \\[6pt]
    \hat2 & \displaystyle -\frac{n_+^T}{\sqrt{F_\perp}}\mathcal K_{LV}^T \\[6pt]
    \hat3 & 0
    \end{array}
\end{align*}
where
\begin{align*}
    \mathcal M_e'^T\mathcal T_\perp^{\mathcal N}-\frac{\mathcal M_e^T\mathcal D_\perp^{\mathcal N}}{\sqrt{F_\perp}}+\frac{\mathcal M_e^T\mathcal D_m^{\mathcal N}}{\sqrt{F_\parallel}} =\frac{\mathcal K_{LV}^T}{\sqrt{F_\perp}},
\end{align*}
with $\mathcal K_{LV}$ in Eq.~\eqref{eq:KLV-final}. Contracting with $u_\mu^{\hat b}/v^3$ and multiplying by $U^\dagger$ from the right, we use
\begin{align*}
    (P_+U^\dagger V_\mu U n_-)^TU^\dagger=(SV_\mu Un_-)^T
\end{align*}
to obtain
\begin{align}
    (\nabla^{\hat a}\mathbf M_D)^\dagger\mathcal D_\mu\nabla_{\hat a}(S\mathcal N) =-\frac1{v^2}(SV_\mu Un_-)^T\mathcal K_{LV}^T,~\label{eq:completed-offdiag-contraction}
\end{align}
where the two transposes act on weak and flavor indices, respectively. Equation~\eqref{eq:kinetic-current-identity} and charge conjugation then give Eq.~\eqref{eq:I34-majorana-DL2-deriv}.

\section{Field redefinitions and EOM reduction~\label{app:counterterm-reduction}}
We reduce the two-fermion and field-strength poles of Sec.~\ref{sec:complete-one-loop-divergences} to the LO and NLO terms in Sec.~\ref{sec:RGE}. We give the mass and current contributions from field redefinitions, the gauge-EOM reduction and the projection onto the BCK current operators. The Higgs-field and vacuum redefinitions are given in the main text.

\subsection{Field redefinitions~\label{app:field-rotations}}
We remove the Higgs--Goldstone kinetic mixing, normalize the fermion kinetic terms and eliminate the remaining currents proportional to $\partial_\mu\eta$.
\par\nopagebreak[3]
\paragraph{Neutral-Goldstone field redefinition.}
The mixing pole $H_c\partial_\mu\eta\braket{TV^\mu}$ in Eq.~\eqref{eq:I33N-final} can be removed by a neutral-Goldstone rotation,
\begin{align*}
    U\to U\exp\left(\frac{i\theta(\eta)\sigma_3}{64\pi^2\varepsilon}\right),\qquad \theta(0)=0.
\end{align*}
The induced variations are
\begin{align*}
    \delta V_\mu&=\frac{i\theta' T\partial_\mu\eta}{64\pi^2\varepsilon},\qquad \delta T=0,\qquad \delta S=-\frac{i\theta S}{32\pi^2\varepsilon}, \\
    \delta\mathcal L_{2,\rm metric}&=-\frac{iv^2F_\parallel\theta'}{128\pi^2\varepsilon}\partial_\mu\eta\braket{TV^\mu}.
\end{align*}
Cancellation requires
\begin{equation}
    \theta'=-\frac{4iH_c}{v^2F_\parallel},\qquad \theta(\eta)=-\frac{4i}{v^2}\int_0^\eta dz\,H_c(z)/F_\parallel(z),
\end{equation}
where $\theta$ is real since $H_c$ is imaginary. The induced mass beta functions are $-i\theta\sigma_3\mathcal M_f/2$ and $i\theta\mathcal N$, corresponding to the $H_c/F_\parallel$ integrals in Eqs.~\eqref{eq:dot-M-complete} and \eqref{eq:dot-N-complete}.

\paragraph{Fermion kinetic normalization.}
For the kinetic and current terms in Eq.~\eqref{eq:mixed-derivative-decomposition}, we first use the following identity for a Hermitian kinetic residue $Z$ (up to a total derivative),
\begin{align}
    i\bar\psi Z\gamma^\mu D_\mu\psi= \frac i2\bar\psi Z\gamma^\mu\overleftrightarrow D_\mu\psi-\frac i2\bar\psi\gamma^\mu(D_\mu Z)\psi,
\end{align}
where the bidirectional derivative acts on the fermions only. Including the gauge contributions in Eqs.~\eqref{eq:I34-vector-dirac} and \eqref{eq:I34-QCD}, the full kinetic residues in the dressed weak-component frame are
\begin{align}
    Z_L=&U^\dagger(\mathcal Z_L^{\mathcal M}+\delta_{f,\ell}\mathcal Z_L^{\mathcal N})U+\left(\frac32g^2+2g'^2Y_L^2+\frac83g_s^2\delta_{f,q}\right)\mathbf1, \nonumber \\
    Z_R=&\mathcal Z_R^{\mathcal M}+2g'^2Y_R^2+\frac83g_s^2\delta_{f,q}.~\label{eq:fermion-Z-total}
\end{align}
The scalar terms are given in Eqs.~\eqref{eq:Z-dirac-final} and \eqref{eq:ZN-final}. In the original weak basis the kinetic matrices are $UZ_LU^\dagger$ and $Z_R$, with
\begin{align}
    D_\mu(UZ_LU^\dagger)&=UZ_L'U^\dagger\partial_\mu\eta+[V_\mu,UZ_LU^\dagger],\qquad D_\mu Z_R=Z_R'\partial_\mu\eta.
\end{align}
The Hermitian field redefinitions that remove the symmetrized kinetic poles are
\begin{align*}
    \psi_L^{\rm old}&=\left(1-\frac{UZ_LU^\dagger}{64\pi^2\varepsilon}\right)\psi_L^{\rm ren},\qquad \psi_R^{\rm old}=\left(1-\frac{Z_R}{64\pi^2\varepsilon}\right)\psi_R^{\rm ren}.
\end{align*}
The induced mass beta functions are
\begin{align*}
    \left.\dot{\mathcal M}_f\right|_{Z}&=\frac12(Z_L\mathcal M_f+\mathcal M_f Z_R),\qquad \left.\dot{\mathcal N}\right|_{Z}=\frac12(Z_\nu^T\mathcal N+\mathcal N Z_\nu),
\end{align*}
where $Z_\nu$ is the upper weak block of $Z_L$ for $f=\ell$.

The derivative of the kinetic residue in the integration-by-parts identity combines with the original currents by Eq.~\eqref{eq:kinetic-current-identity}. Since the gauge contributions to $Z_{L,R}$ are covariantly constant, the remaining LNC current poles are
\begin{align}
    &\frac{i}{2v^2}\sum_f\Big[\bar\psi_L\gamma^\mu(\mathcal J_{L\mu}^{\mathcal M}-\mathcal J_{L\mu}^{\mathcal M\dagger})\psi_L+\bar\psi_R\gamma^\mu(\mathcal J_{R\mu}^{\mathcal M}-\mathcal J_{R\mu}^{\mathcal M\dagger})\psi_R\Big],~\label{eq:dirac-current-pole} \\
    &\frac{i}{2v^2}\bar L_L\gamma^\mu(\mathcal J_{L\mu}^{\mathcal N}-\mathcal J_{L\mu}^{\mathcal N\dagger})L_L.~\label{eq:canonical-majorana-current-pole}
\end{align}

The LNV derivative pole in Eq.~\eqref{eq:I34-majorana-DL2-deriv} already has the form of the operator $\mathcal O_{LV}$.

\paragraph{Higgs-dependent fermion rotations.}
From Eqs.~\eqref{eq:dirac-current-pole} and \eqref{eq:canonical-majorana-current-pole}, we collect the terms proportional to $\partial_\mu\eta$ as $i\partial_\mu\eta(\bar\psi_L\gamma^\mu Uj_{hL}U^\dagger\psi_L+\bar\psi_R\gamma^\mu j_{hR}\psi_R)$, with the multiplet sum understood. The Dirac and Majorana contributions are
\begin{align}
    j_{hL}^{D}=\frac1{2v^2}\bigg[&\mathcal M'\mathcal M''^\dagger-\mathcal M''\mathcal M'^\dagger+\frac{\mathcal M\mathcal M'^\dagger-\mathcal M'\mathcal M^\dagger}{F_\parallel} \nonumber \\
    &+\frac{2\sigma_1(\mathcal M\mathcal M'^\dagger-\mathcal M'\mathcal M^\dagger)\sigma_1}{F_\perp}\bigg], \\
    j_{hR}^{D}=\frac1{2v^2}\bigg[&\mathcal M'^\dagger\mathcal M''-\mathcal M''^\dagger\mathcal M'+\left(\frac2{F_\perp}+\frac1{F_\parallel}\right)(\mathcal M^\dagger\mathcal M'-\mathcal M'^\dagger\mathcal M)\bigg], \\
    j_{hL}^{N}=\frac1{v^2}\bigg[&\frac{\mathcal N^\dagger\mathcal N'-\mathcal N'^\dagger\mathcal N}{F_\perp}\mathbf1\\[-3pt]
    &+P_+\left(\frac{\mathcal N'^\dagger\mathcal N''-\mathcal N''^\dagger\mathcal N'}{2}+\frac{2(\mathcal N^\dagger\mathcal N'-\mathcal N'^\dagger\mathcal N)}{F_\parallel}\right)\bigg], \nonumber
\end{align}
where $\mathcal M=\mathcal M_f$ and $j_{hL}=j_{hL}^{D}+\delta_{f,\ell}j_{hL}^{N}$, $j_{hR}=j_{hR}^D$. These matrices are anti-Hermitian and weak diagonal. We fix the flavor convention by $\Omega_{L,R}(\eta)=-\int_0^\eta dz\,j_{hL,hR}(z)$, with $\Omega_{L,R}(0)=0$. A nonzero constant in the left-handed rotation would shift both the mass and Goldstone-current counterterms. The unitary field redefinitions are
\begin{align}
    \psi_L^{\rm old}&=(1+\frac{U\Omega_LU^\dagger}{32\pi^2\varepsilon})\psi_L^{\rm ren},& \psi_R^{\rm old}&=(1+\frac{\Omega_R}{32\pi^2\varepsilon})\psi_R^{\rm ren}.
\end{align}
The induced kinetic terms are
\begin{align*}
    \delta\mathcal L_{\rm kin}=&\frac{i}{32\pi^2\varepsilon}\bar\psi_L\gamma^\mu U \left(\Omega_L'\partial_\mu\eta+[U^\dagger V_\mu U,\Omega_L]\right)U^\dagger\psi_L \\
    &+\frac{i}{32\pi^2\varepsilon}\bar\psi_R\gamma^\mu\Omega_R'\psi_R\partial_\mu\eta.
\end{align*}
With this choice of $\Omega_{L,R}$, the currents proportional to $\partial_\mu\eta$ vanish, but the commutator $[U^\dagger V_\mu U,\Omega_L]$ contributes to the dressed left-handed current. The rotations also give the mass beta-function contributions
\begin{align*}
    \left.\dot{\mathcal M}_f\right|_{\rm rotation}&=\Omega_L\mathcal M_f-\mathcal M_f\Omega_R,\qquad \left.\dot{\mathcal N}\right|_{\rm rotation}=-\Omega_\nu^T\mathcal N-\mathcal N\Omega_\nu,
\end{align*}
where $\Omega_\nu$ is the upper weak block of $\Omega_L$ for $f=\ell$. These give the fermion-rotation integrals in Eqs.~\eqref{eq:dot-M-complete} and \eqref{eq:dot-N-complete}. The remaining currents are reduced in Appendix~\ref{app:current-reduction}. The linear redefinitions generate no four-fermion terms; the anomalous measure contributes at the next loop order.

\subsection{Gauge equations of motion and field-strength reduction~\label{app:gauge-EOM-reduction}}
To reduce the field-strength poles in Eq.~\eqref{eq:I30B-final}, we integrate by parts using
\begin{align}
    D_\mu V_\nu-D_\nu V_\mu&=[V_\mu,V_\nu]+igW_{\mu\nu}-\frac{ig'}2 B_{\mu\nu}T, &D_\mu T&=[V_\mu,T].
\end{align}
For example, for a function $b(\eta)$, integration by parts gives, up to a total derivative,
\begin{align*}
    b'\partial_\mu\eta\braket{W^{\mu\nu}V_\nu}=-b\braket{(D_\mu W^{\mu\nu})V_\nu}-\frac b2\braket{W^{\mu\nu}(D_\mu V_\nu-D_\nu V_\mu)}.
\end{align*}
For the $W^{\mu\nu}V_\nu$ term in Eq.~\eqref{eq:I30B-final}, the coefficient of $ig\partial_\mu\eta\braket{W^{\mu\nu}V_\nu}$ is $b'$, where $b=(\kappa_\perp^2+F_\parallel/F_\perp-2)/6$, as follows from Appendix~\ref{subsec:scalar-geometry}. Applying the same reduction to the other two $\partial_\mu\eta$ terms and combining with the original field-strength terms gives gauge-EOM terms, field-strength bilinears and commutators. The bilinears reduce to $-g^2\braket{W_{\mu\nu}W^{\mu\nu}}/6-g'^2 B_{\mu\nu}B^{\mu\nu}/12$, and the commutator terms reduce to
\begin{align*}
    i\zeta(\eta)\left[g'B^{\mu\nu}\braket{T[V_\mu,V_\nu]}-2g\braket{W^{\mu\nu}[V_\mu,V_\nu]}\right],
\end{align*}
where
\begin{align}
    \zeta(\eta)&=-\frac{v^2F_\perp}{12}[\kappa_\parallel R_{\rm mix}+(1-q)R_{\perp\perp}]-\frac{\kappa_\parallel^2+F_\parallel^2/F_\perp^2-2}{24} \nonumber \\
    &=\frac1{12}\left(\frac{F_\parallel}{F_\perp}-1\right)^2+\frac{v^4F_\perp^2 R_{\rm mix}^2}{24},~\label{eq:zeta-definition}
\end{align}
using Eq.~\eqref{eq:curvature-components}. The coefficient of $ig\braket{TW^{\mu\nu}}\braket{T[V_\mu,V_\nu]}$ vanishes. The two terms in $\zeta$ are quadratic in the custodial-breaking deformation of the scalar metric and vanish for $F_\perp=F_\parallel$.

We separate the vacuum value $\zeta(0)$ from $\zeta(\eta)-\zeta(0)$, using the following identity for the constant-coefficient contribution (up to a total derivative):
\begin{align}
    i\left[g'B^{\mu\nu}\braket{T[V_\mu,V_\nu]}-2g\braket{W^{\mu\nu}[V_\mu,V_\nu]}\right]=&4ig\braket{(D_\mu W^{\mu\nu})V_\nu}+2ig'(\partial_\mu B^{\mu\nu})\braket{TV_\nu} \nonumber \\
    &-2g^2\braket{W_{\mu\nu}W^{\mu\nu}}+g'^2 B_{\mu\nu}B^{\mu\nu}.~\label{eq:constant-XU-combination}
\end{align}
We absorb the constant part into gauge kinetic and EOM terms and retain the Higgs-dependent remainder in the NLO basis. The field-strength poles become, up to a total derivative,
\begin{align}
    \left.\mathcal I_S^B\right|_{\text{field strengths}}=&-2ig a_W\braket{(D_\mu W^{\mu\nu})V_\nu} +2ig a_T\braket{T D_\mu W^{\mu\nu}}\braket{TV_\nu} \nonumber \\
    &+2ig'a_B(\partial_\mu B^{\mu\nu})\braket{TV_\nu} \nonumber \\
    &-g^2\left(\frac16+2\zeta(0)\right)\braket{W_{\mu\nu}W^{\mu\nu}} -g'^2\left(\frac1{12}-\zeta(0)\right)B_{\mu\nu}B^{\mu\nu} \nonumber \\
    &+i[\zeta(\eta)-\zeta(0)]\left[g'B^{\mu\nu}\braket{T[V_\mu,V_\nu]} -2g\braket{W^{\mu\nu}[V_\mu,V_\nu]}\right],~\label{eq:gauge-pole-before-EOM}
\end{align}
where
\begin{align}
    a_B(\eta)&=\frac{\kappa_\parallel^2+F_\parallel^2/F_\perp^2-2}{24}+\zeta(0),\qquad a_W(\eta)=\frac{\kappa_\perp^2+F_\parallel/F_\perp-2}{12}-2\zeta(0), \nonumber \\
    a_T(\eta)&=-\frac{\kappa_\parallel^2-\kappa_\perp^2+4-5F_\parallel/F_\perp+F_\parallel^2/F_\perp^2}{24}.~\label{eq:gauge-EOM-coefficients}
\end{align}
The bilinears renormalize the LO gauge kinetic terms, while the last line gives the $XU7$ and $XU8$ counterterms in Table~\ref{tab:bosonic-field-strength-RGE}. Retaining the constant commutator instead gives SM-like gauge beta functions with corresponding shifts in the metric and current counterterms. Constant topological terms are omitted.

The first three terms of Eq.~\eqref{eq:gauge-pole-before-EOM} are reduced using the gauge EOM from Eq.~\eqref{eq:LO-full},
\begin{align}
    D_\mu W^{\mu\nu}&=gT^a\sum_f\bar\psi_L\gamma^\nu T^a\psi_L +\frac{igv^2}{4}\left[F_\perp V^\nu+\frac{F_\parallel-F_\perp}{2}T\braket{TV^\nu}\right], \nonumber \\
    \partial_\mu B^{\mu\nu}&=g'\sum_\chi\bar\psi_\chi\gamma^\nu Y_\chi\psi_\chi -\frac{ig'v^2}{4}F_\parallel\braket{TV^\nu},\qquad \chi=L,R,~\label{eq:LO-gauge-EOM}
\end{align}
where the scalar parts give the metric residues in Eq.~\eqref{eq:gauge-EOM-metric-residues}, while the fermion currents give the additional pole
\begin{align}
    \Delta\mathcal I_{\rm cur}=&-ig^2a_W\sum_f\bar\psi_L\gamma^\mu V_\mu\psi_L +ig^2a_T\sum_f\bar\psi_L\gamma^\mu T\psi_L\braket{TV_\mu} \nonumber \\
    &+2ig'^2a_B\sum_\chi\bar\psi_\chi\gamma^\mu Y_\chi\psi_\chi\braket{TV_\mu}.~\label{eq:gauge-EOM-current-pole}
\end{align}

\Needspace{12\baselineskip}
\subsection{Reduction to the NLO fermion-current operators~\label{app:current-reduction}}
We decompose the $V_\mu$ terms from Eqs.~\eqref{eq:dirac-current-pole}, \eqref{eq:canonical-majorana-current-pole} and \eqref{eq:gauge-EOM-current-pole}, together with the contribution from the left-handed rotation, into neutral and charged currents in the dressed weak frame,
\begin{align}
    J_{\chi\mu}=&\begin{pmatrix}
    \frac12\braket{TV_\mu}d_+^\chi & \braket{\tau_- U^\dagger V_\mu U}j_\chi \\
    \braket{\tau_+ U^\dagger V_\mu U}j_\chi^\dagger & -\frac12\braket{TV_\mu}d_-^\chi
    \end{pmatrix},\qquad \chi=L,R,
\end{align}
where $d_+^\chi$ and $d_-^\chi$ are Hermitian flavor matrices multiplying the neutral currents of the upper and lower weak components, respectively, and $j_\chi$ is a general complex flavor matrix multiplying the charged current. The dependence of these matrices on $\eta$ and the fermion multiplet $f=q,\ell$ is suppressed. For right-handed leptons, only the lower-right block is present, with $d_-^{eR}\equiv d_-^R|_{f=\ell}$. The resulting $J_{\chi\mu}$ is anti-Hermitian, and the current pole is $i\bar\psi_L\gamma^\mu UJ_{L\mu}U^\dagger\psi_L+i\bar\psi_R\gamma^\mu J_{R\mu}\psi_R$, with the multiplet sum understood. Using $\dot C_i=-\Gamma_i$, we match to the BCK operators in Table~\ref{tab:LNC-vector-RGE} and obtain
\begin{align}
    \dot C_{\psi V i_1}&=-\frac12(d_+^L-d_-^L),&\dot C_{\psi V i_2}&=-(d_+^L+d_-^L),&\dot C_{\psi V i_3}&=-j_L, \\
    \dot C_{\psi V4}&=-d_+^R,&\dot C_{\psi V5}&=d_-^R,&\dot C_{\psi V6}&=-j_R,\qquad \dot C_{\psi V10}=d_-^{eR},
\end{align}
where $(i_1,i_2,i_3)=(1,2,3)$ for $f=q$ and $(7,8,9)$ for $f=\ell$, and $d_\pm^R$ and $j_R$ in the second line refer to $f=q$.
For example, the left-handed gauge-EOM pole in Eq.~\eqref{eq:gauge-EOM-current-pole} gives $d_\pm^L=(-g^2a_W+2g^2a_T\pm4g'^2a_B Y_L)\mathbf1$ and $j_L=-g^2a_W\mathbf1$. The above projection gives the gauge terms $-4g'^2a_BY_L\mathbf1$, $(2g^2a_W-4g^2a_T)\mathbf1$ and $g^2a_W\mathbf1$ in the singlet, triplet and charged-current beta functions, respectively. The Dirac and Majorana current terms are projected in the same way, including the left-handed rotation contribution, giving Tables~\ref{tab:LNC-vector-RGE} and \ref{tab:LNC-vector-Majorana-RGE}.

\section{Four-fermion operator reduction~\label{app:LNC-beta}}
In this appendix, we reduce the four-fermion poles to the operators in Sec.~\ref{sec:LNV-running} using four-dimensional Fierz and Schouten identities, with the same flavor conventions as in the main text.

\subsection{Dirac-induced LNC four-fermion contributions~\label{subsec:fourF-doublet}}
For two left--right bilinears in Eq.~\eqref{eq:I31-dirac-4f}, the neutral products have coefficients $\mathscr S_{xx}$ and $2\mathscr S_{xy}$ for identical and distinct species, respectively, while the charged products have coefficient $\mathscr Q_{xy}$. We factor out $1/v^4$ and use the tensors of Eq.~\eqref{eq:fourF-Dirac-coefficients}. In the BCK list~\cite{Buchalla:2012qq}, $\epsilon_{ij}=U_{i1}U_{j2}-U_{i2}U_{j1}$ implies $\mathcal O_{ST1}=\mathcal O_{ST5}-\mathcal O_{ST6}$ and analogously $ST2=ST7-ST8$, $ST3=ST9-ST10$ and $ST4=ST11-ST12$, with the same flavor order. The zeros for $ST1$--$ST4$ in Table~\ref{tab:LNC-4F-scalar-RGE} thus reflect the choice of representatives.

For products of left--right and right--left bilinears, we use
\begin{align}
    (\bar a_L^\alpha b_R^\alpha)(\bar c_R^\beta d_L^\beta)&=-\frac12(\bar a_L^\alpha\gamma_\mu d_L^\beta)(\bar c_R^\beta\gamma^\mu b_R^\alpha), \\
    \delta_{ml}\delta_{kn}&=\frac1{N_c}\delta_{mn}\delta_{kl}+2(T_C^A)_{mn}(T_C^A)_{kl},
\end{align}
where $\alpha,\beta,m,n,k,l$ are fundamental color indices and $N_c=3$. For example, the neutral up-quark product gives
\begin{align}
    &(\bar Q_{Lp} UP_+Q_{Rt})(\bar Q_{Rs} P_+U^\dagger Q_{Lr})=-\frac1{12}\mathcal O_{LR1}^{prst}-\frac12\mathcal O_{LR2}^{prst}-\frac16\mathcal O_{LR10}^{prst}-\mathcal O_{LR11}^{prst}.
\end{align}
The source is $\mathscr H_{uu}^{ptrs}$, with $(r,s)$ on the conjugated mass matrix. In the charged product, $P_+$ and its conjugate are replaced by $\tau_-$ and $\tau_+$, respectively. Its source is $\mathscr P_{uu}^{ptrs}$, and the last two signs reverse by $UP_\pm U^\dagger=\Pi_\pm$. The singlet coefficient therefore involves the sum of the neutral and charged sources and the triplet coefficient their difference. The triplet sign is reversed for down-type fermions. For lepton currents there is no color factor; mixed lepton--quark products give $-\mathcal O_{LR9}^{prst}/4\mp\mathcal O_{LR18}^{prst}/2$ for upper and lower weak components, respectively. This gives Table~\ref{tab:LNC-4F-vector-RGE} with the overall beta-function sign. The scalar operators $FY5$ and $FY9$ have direct sources $\mathscr H_{du}^{prts}$ and $\mathscr H_{eu}^{prts}$.

\paragraph{Scalar flavor projections.~\label{app:source-flavor}}
For $FY1,FY3,FY10$ ($x=u,d,e$), we separate the barred and unbarred flavor pairs $(p,s)$ and $(r,t)$ using
\begin{align}
    \mathscr F_\pm[X]^{prst}&=\frac12(X^{pr}X^{st}\pm X^{pt}X^{sr}).
\end{align}
With $P_{ps}$ and $P_{rt}$ exchanging the indicated flavor labels, the normalized projections $P_{\pm\pm}=(1\pm P_{ps})(1\pm P_{rt})/4$ give
\begin{align}
    P_{\pm\pm}[\mathscr S_{xx}^{prst}]=&\frac12\mathscr F_\pm[\mathcal M_x'']^{prst} +\mathscr F_\pm[\mathcal D_{\perp,x}]^{prst} +\frac12\mathscr F_\pm[\mathcal D_{\parallel,x}]^{prst} -\mathscr F_\pm[\mathcal T_{\parallel,x}]^{prst}.
\end{align}
Opposite-symmetry projections vanish by bilinear exchange. The two projected beta functions are $-P_{\pm\pm}[\mathscr S_{xx}^{prst}]/v^4$.
For example, $FY10$ contains the two flavor projections separated as operators 61 and 63 in Eq.~(5.27) of Ref.~\cite{Sun:2022ssa}. The antisymmetric projection contains
\begin{align}
    P_{--}[\Gamma_{FY10}^{prst}]\supset\frac{(\mathcal M_e'')^{pr}(\mathcal M_e'')^{st}-(\mathcal M_e'')^{pt}(\mathcal M_e'')^{sr}}{4v^4}.
\end{align}
Thus the unrestricted tensors in Table~\ref{tab:LNC-4F-scalar-RGE} retain both projections.

\subsection{Majorana-induced LNC four-fermion contributions~\label{app:LL-current-reduction}}
For Eq.~\eqref{eq:I31-majorana-LNC}, the Fierz identity for left-handed spinors $w_i$ is
\begin{align}
    (w_r^TCw_t)(w_p^TCw_s)^\dagger=\frac12(\bar w_p\gamma_\mu w_r)(\bar w_s\gamma^\mu w_t),
\end{align}
which fixes the source flavor order $rtps$. Using the components of $U^\dagger L_L$ gives the currents $J_{\pm,\mu}^{pr}=\bar L_{Lp}\gamma_\mu\Pi_\pm L_{Lr}$. With the tensors $\mathbb G_+,\mathbb G_m,\mathbb G_-$ of Sec.~\ref{sec:LNV-running}, the negative of the pole is
\begin{align}
    \left.\sum_{i=5,15,16}\dot C_{LLi}^{prst}\mathcal O_{LLi}^{prst}\right|_{\mathcal N\mathcal N^\dagger} =&-\frac{1}{2v^4}\Big[\mathbb G_+^{rtps}J_{+,\mu}^{pr}J_+^{st,\mu} +\mathbb G_-^{rtps}J_{-,\mu}^{pr}J_-^{st,\mu} \nonumber \\
    &\qquad+\mathbb G_m^{rtps}J_{+,\mu}^{pr}J_-^{st,\mu}\Big].~\label{eq:LL-independent-current-beta}
\end{align}
The operator representatives are
\begin{align}
    \mathcal O_{LL5}^{prst}&=(J_++J_-)^{pr}(J_++J_-)^{st}, \nonumber \\
    4\mathcal O_{LL15}^{prst}&=(J_+-J_-)^{pr}(J_+-J_-)^{st}, \\
    2\mathcal O_{LL16}^{prst}&=(J_+-J_-)^{pr}(J_++J_-)^{st},
\end{align}
where Lorentz indices are contracted. For pair-exchange-symmetric coefficients the mixed products coincide after flavor summation. Matching gives Table~\ref{tab:LL-majorana-RGE}.

\subsection{\texorpdfstring{$|\Delta L|=2$}{|Delta L|=2} four-fermion contributions~\label{app:LNV-tensors}}
The scalar and tensor lepton bilinears obey
\begin{align*}
    L_{Lr}^T C A L_{Lp}&=L_{Lp}^T C A^T L_{Lr},\qquad L_{Lr}^T C\sigma_{\mu\nu} A L_{Lp}=-L_{Lp}^T C\sigma_{\mu\nu} A^T L_{Lr},
\end{align*}
where $A$ is a weak matrix, $C^T=-C$ and $(C\sigma_{\mu\nu})^T=C\sigma_{\mu\nu}$. Since $S^T=S$, $\epsilon^T=-\epsilon$ and $(\epsilon T)^T=\epsilon T$, the scalar flavor pairs are symmetric for $S,\epsilon T$ and antisymmetric for $\epsilon$, with the opposite symmetries for tensor bilinears. The individual multiplicities of $TQ_{RL}^{\epsilon}$ and $TQ_{RL}^{\epsilon T}$ in Table~1 of Ref.~\cite{Ge:2026dxh} are thus interchanged, with their sum unchanged.

For the four-lepton products in Eq.~\eqref{eq:I31-majorana-DL2}, we use the two-component Schouten identity
\begin{align}
    b_{ij}b_{kl}+b_{ik}b_{jl}+b_{il}b_{jk}=0,\qquad b_{ij}=w_i^TCw_j=b_{ji},~\label{eq:fourF-schouten-v65}
\end{align}
where $w_i$ are left-handed spinor components including internal labels. Using the components of $U^\dagger L_L$ and $e_R^c$ retains the Goldstone dependence, since $U^T S U=P_+$, $U^T\epsilon U=\epsilon$ and $U^T\epsilon T U=-\sigma_1$. The charged leptonic product reduces to
\begin{align}
    &(L_{Lp}^TCU^*\sigma_1U^\dagger L_{Lr})(\bar L_{Rs}\tau_-U^\dagger L_{Lt}) \nonumber \\
    &\quad=\mathcal O_{L^3\bar L,2}^{prst}-\mathcal O_{L^3\bar L,2}^{ptsr}-\mathcal O_{L^3\bar L,2}^{rtsp}-\mathcal O_{L^3\bar L,3}^{rtsp}-\mathcal O_{L^3\bar L,3}^{ptsr},~\label{eq:L3Lbar-charged-reduction}
\end{align}
Using the symmetry $\mathbb Y_{RL,e}^{prst}=\mathbb Y_{RL,e}^{rpst}$ and relabeling the summed indices, the charged source is $\mathbb Y_{RL,e}^{prst}-\mathbb Y_{RL,e}^{ptsr}-\mathbb Y_{RL,e}^{rtsp}$ for $L^3\bar L,2$. For $L^3\bar L,3$ we obtain $-2\mathbb Y_{RL,e}^{ptsr}$, whose antisymmetric part in $(p,r)$ is $\mathbb Y_{RL,e}^{rtsp}-\mathbb Y_{RL,e}^{ptsr}$. The neutral sources complete the $-2v^4\dot C_i$ entries in Table~\ref{tab:LNV-fourfermion-RGE}.

For the neutral semileptonic products, the identity
\begin{align*}
    &\mathbb X_{LR,RL,u}^{prst}P_++\mathbb X_{LR,RL,d}^{prst}P_-=\frac{\mathbb X_{LR,RL,u}^{prst}+\mathbb X_{LR,RL,d}^{prst}}2\mathbf1 +\frac{\mathbb X_{LR,RL,u}^{prst}-\mathbb X_{LR,RL,d}^{prst}}2\sigma_3,
\end{align*}
combined with $U\sigma_3=TU$, gives the $S,1$ and $S,T$ coefficients. For the charged products, $\epsilon T=-U^*\sigma_1U^\dagger$ and $\epsilon S=-U\tau_-U^\dagger$ give directly the $\epsilon T$ representatives with sources $\mathbb Y_{LR,u}$ and $\mathbb Y_{RL,d}$.

\subsection{\texorpdfstring{$|\Delta L|=4$}{|Delta L|=4} four-fermion contributions~\label{app:DL4-reduction}}
With $b_{pr}=L_{Lp}^TCSL_{Lr}$, the pole in Eq.~\eqref{eq:I31-majorana-DL4} is
\begin{align*}
    \mathcal I_S^{4F,\mathcal N\mathcal N;4}=\frac{1}{8v^4}\sum_{prst}\mathbb K^{prst}b_{pr}b_{st}+\mathrm{h.c.},
\end{align*}
where $\mathbb K$ is defined in Eq.~\eqref{eq:DL4-tensor-main}. The fully symmetric flavor component drops out by Eq.~\eqref{eq:fourF-schouten-v65}. For a tensor $X$ symmetric within and under exchange of the flavor pairs, the remaining component is selected by
\begin{align}
    (\mathbb P_{22}X)^{prst}=\frac{2X^{prst}-X^{psrt}-X^{ptsr}}{3}.~\label{eq:DL4-flavor-projector}
\end{align}
With $C_{L^4}=\mathbb P_{22}C_{L^4}$, the projected pole gives $\dot C_{L^4}=-\mathbb P_{22}\mathbb K/(8v^4)$, as in Eq.~\eqref{eq:beta-L4}.

In an independent-monomial normalization, the Schouten identity gives the residues
\begin{align}
    \Gamma[b_{ii}b_{jj}]&=\frac{\mathbb K^{iijj}-\mathbb K^{ijij}}{4v^4},\qquad i<j, \nonumber \\
    \Gamma[b_{ii}b_{jk}]&=\frac{\mathbb K^{iijk}-\mathbb K^{ijik}}{2v^4},\qquad j<k,\quad i\ne j,k, \nonumber \\
    \Gamma[b_{ij}b_{kl}]&=\frac{\mathbb K^{ijkl}-\mathbb K^{iljk}}{v^4},\qquad \Gamma[b_{ik}b_{jl}]=\frac{\mathbb K^{ikjl}-\mathbb K^{iljk}}{v^4},\qquad i<j<k<l.~\label{eq:DL4-independent-doublet}
\end{align}
The beta function of each independent monomial is minus its corresponding residue above, rather than an individual component of the projected tensor. Products with three or more equal labels vanish, leaving $\binom{n_g}{2}+n_g\binom{n_g-1}{2}+2\binom{n_g}{4}=n_g^2(n_g^2-1)/12$ independent complex monomials.

\section{SMEFT reduction~\label{app:SMEFT-detail}}
We give the operator identities and intermediate expressions used in Sec.~\ref{sec:SMEFT-limit}, where $z=1+\eta$ for the flat metric and $w=\rho/v$ for the deformed metric. For the potential and mass functions we use Eq.~\eqref{eq:fixed-radius-N}, i.e. the RGEs at fixed $\rho$.
\subsection{Weinberg and double-Weinberg reduction~\label{app:SMEFT-Weinberg-checks}}
For the flat metric in Eq.~\eqref{eq:SMEFT-linear-limit} and $\mathcal N=n_5z^2$, the mass derivatives entering Eq.~\eqref{eq:dot-N-complete} and the NLO tensors are
\begin{align}
    \mathcal N''=2n_5,\qquad \mathcal D_\perp^{\mathcal N}=0,\qquad \mathcal D_\parallel^{\mathcal N}=-2n_5, \nonumber \\
    \mathcal T_\perp^{\mathcal N}=\mathcal T_\parallel^{\mathcal N}=n_5,\qquad \mathcal D_m^{\mathcal N}=-n_5.~\label{eq:SMEFT-majorana-kernels}
\end{align}

\paragraph{Single Weinberg insertion.}
At linear order in $C_5$, the scalar-Hessian contribution to Eq.~\eqref{eq:dot-N-complete} becomes $2n_5(D_h-D_\parallel)/v^2=[4\lambda-(g^2+g'^2)/2]\mathcal N$, and the integrals vanish. The reduced pole coefficients are given in Eq.~\eqref{eq:SMEFT-Weinberg-poles}.

\paragraph{Double-Weinberg scalar sector.}
For one Weinberg insertion and one insertion of its Hermitian conjugate, Eqs.~\eqref{eq:Ph-explicit}--\eqref{eq:Gamma-parallel-explicit} and \eqref{eq:gauge-EOM-metric-residues} give
\begin{align}
    \Gamma_h&=\frac{8z^2}{v^2}\operatorname{tr}_f(n_5^\dagger n_5),\qquad \Gamma_\perp^{\rm red}&=-\frac{4z^4}{v^2}\operatorname{tr}_f(n_5^\dagger n_5),\qquad \Gamma_\parallel^{\rm red}=-\frac{8z^4}{v^2}\operatorname{tr}_f(n_5^\dagger n_5).
\end{align}
At this order $\Gamma_V=0$ and $\widetilde\delta=0$, while
\begin{align*}
    I_h&=\frac{4(z^3-1)}{3v^2}\operatorname{tr}_f(n_5^\dagger n_5),\qquad \Delta\widetilde Z_\varphi=-\frac{4}{v^2}\operatorname{tr}_f(n_5^\dagger n_5).
\end{align*}
Substituting into the metric RGEs and using Eq.~\eqref{eq:n5-C5-map} gives Eq.~\eqref{eq:double-Weinberg-metric-running}.
Expanding the metric in Eq.~\eqref{eq:SMEFT-radial-embedding} to first order in the dimension-six coefficients gives
\begin{align}
    F_\perp=z^2+\frac{2v^2}{3}\left(C_{H\Box}-\frac14C_{HD}\right)(z^4-z),\qquad F_\parallel-F_\perp=\frac{v^2}{2}C_{HD}z^4.
\end{align}
At $F_\perp=F_\parallel=z^2$, comparison with the metric running gives Eq.~\eqref{eq:double-Weinberg-H4D2-check}.

\paragraph{Double-Weinberg fermion currents.}
Writing $H^\dagger\overleftrightarrow D_\mu H=H^\dagger D_\mu H-(D_\mu H)^\dagger H$ (and inserting $\sigma^a$ for the triplet current), we have
\begin{align*}
    H^\dagger i\overleftrightarrow D_\mu H=-\frac{i\rho^2}{2}\braket{TV_\mu},\qquad (H^\dagger i\overleftrightarrow D_\mu^{\,a}H)\sigma^a=i\rho^2 V_\mu.
\end{align*}
The corresponding Warsaw operators are
\begin{align*}
    \mathcal O_{H\ell}^{(1)pr}&=(H^\dagger i\overleftrightarrow D_\mu H)(\bar L_{Lp}\gamma^\mu L_{Lr}),\qquad \mathcal O_{H\ell}^{(3)pr}=(H^\dagger i\overleftrightarrow D_\mu^{\,a}H)(\bar L_{Lp}\sigma^a\gamma^\mu L_{Lr}).
\end{align*}
Thus, $\mathcal O_{H\ell}^{(1)pr}=-\rho^2\mathcal O_{\psi V7}^{pr}$ and $\mathcal O_{H\ell}^{(3)pr}=\rho^2[2\mathcal O_{\psi V8}^{pr}+\mathcal O_{\psi V9}^{pr}+(\mathcal O_{\psi V9}^{rp})^\dagger]$. Matching the currents in Table~\ref{tab:LNC-vector-Majorana-RGE} gives Eq.~\eqref{eq:double-Weinberg-current-RGEs}.

\paragraph{Double-Weinberg four-lepton sector.}
Using the tensors in Sec.~\ref{sec:double-Weinberg}, the surviving coefficient is $\dot C_{LL5}^{prst}=-2(n_5\otimes n_5^*)^{rtps}/v^4$ for these insertions. Its operator coincides with the Warsaw operator $\mathcal O_{\ell\ell}^{prst}=(\bar L_{Lp}\gamma_\mu L_{Lr})(\bar L_{Ls}\gamma^\mu L_{Lt})$, giving the four-lepton beta function in Sec.~\ref{sec:double-Weinberg}.

\subsection{Dimension-seven two-fermion operators and Weinberg mixing~\label{app:SMEFT-dim7}}
\subsubsection{Scalar derivative operators~\label{app:SMEFT-dim7-scalar-derivatives}}
The scalar derivative sources in Sec.~\ref{sec:explicit-HEFT-SMEFT-map} combine into $R_{\ell HD3}^{(S)}$. We reduce this operator to the symmetric flavor parts of the dimension-seven operators in Ref.~\cite{Zhang:2023kvw},
\begin{align*}
    \mathcal O_{\ell HD1}^{pr}&=\epsilon_{mn}\epsilon_{kl}(L_{Lp}^{mT}C D_\mu L_{Lr}^n) H^k D^\mu H^l, \\
    \mathcal O_{\ell HD2}^{pr}&=\epsilon_{mk}\epsilon_{nl}(L_{Lp}^{mT}C D_\mu L_{Lr}^n) H^k D^\mu H^l,
\end{align*}
where $\mathcal O_{\ell HDi}^{(S)pr}=(\mathcal O_{\ell HDi}^{pr}+\mathcal O_{\ell HDi}^{rp})/2$. The dimension-six metric deformation in Eq.~\eqref{eq:SMEFT-radial-embedding} gives the linearized curvatures
\begin{align}
    R_{h\perp}=R_{\perp\parallel}&=-2C_{H\Box}+\frac12C_{HD}, \nonumber \\
    R_{h\parallel}=R_{\perp\perp}&=-2C_{H\Box}-C_{HD},\qquad R_{\rm mix}=-\frac12C_{HD}.~\label{eq:SMEFT-linearized-curvatures}
\end{align}
Substituting these curvatures and the Weinberg mass derivatives into Table~\ref{tab:LNV-twofermion-RGE} gives
\begin{align}
    \dot C_{LVV,2}&\supset-\frac{v^2w^2}{8}C_5^*(C_{HD}+2C_{H\Box}),& \dot C_{LVV,3}&\supset\frac{v^2w^2}{2}C_5^*(C_{HD}+2C_{H\Box}), \nonumber \\
    \dot C_{LVV,4}&\supset-\frac{v^2w^2}{2}C_5^*(C_{HD}+2C_{H\Box}),& \dot C_{LhDV,1}&\supset-vw C_5^*(C_{HD}+2C_{H\Box}), \nonumber \\
    \dot C_{LhhD^2}&\supset\frac12 C_5^*(C_{HD}+2C_{H\Box}).~\label{eq:SMEFT-derivative-kernels-QH}
\end{align}
For these insertions, the other scalar two-fermion beta functions vanish. In the terms linear in the deformation we can set $w=z$.

Using $\epsilon H=vwU^*n_+/\sqrt2$ and the covariant derivative of $U^*$, the redundant operator becomes
\begin{align}
    R_{\ell HD3}^{(S)pr}&=\frac{v^2}{2}L_{Lp}^TC\Big[S(\partial w)^2-w\,\partial_\mu w\,(SV^\mu+V^{\mu T}S)+w^2 V_\mu^TSV^\mu\Big]L_{Lr},~\label{eq:HEFT-linear-derivative-map}
\end{align}
where
\begin{align}
    V_\mu^TSV^\mu=&-\frac14\braket{TV_\mu}\braket{TV^\mu}S+\frac12\braket{TV_\mu}(SV^\mu+V^{\mu T}S) -\braket{\epsilon SV_\mu}\braket{\epsilon SV^\mu}\widetilde S.
\end{align}
For a symmetric flavor coefficient, to the order required,
\begin{align}
    R_{\ell HD3}^{(S)pr}=&\frac12\mathcal O_{LhhD^2}^{pr}-vw\mathcal O_{LhDV,1}^{pr}-\frac{v^2w^2}{8}\mathcal O_{LVV,2}^{pr} \nonumber \\
    &+\frac{v^2w^2}{2}(\mathcal O_{LVV,3}^{pr}-\mathcal O_{LVV,4}^{pr}).
\end{align}
Comparison with Eq.~\eqref{eq:SMEFT-derivative-kernels-QH} gives the source $(C_5^*)_{pr}(C_{HD}+2C_{H\Box})$. Its reduction by integration by parts and the Higgs EOM is given in Eqs.~\eqref{eq:SMEFT-derivative-RGE-map} and \eqref{eq:HEFT-derivative-EOM-full}.

\subsubsection{Mixed Majorana--Dirac derivative operator~\label{app:SMEFT-dim7-vector}}
For the $\mathcal O_{\ell eHD}$ source in Eq.~\eqref{eq:CleHD-RGE-SMEFT}, we start from $\mathcal K_{LV}$ in Eq.~\eqref{eq:KLV-final}. For the flat metric, the kernel of $\dot C_{LV}$ in Table~\ref{tab:LNV-twofermion-RGE} factorizes as
\begin{align}
    \left.\mathcal K_{LV}\right|_{\rm flat}=\frac{(z\mathcal N'-\mathcal N)(z\mathcal M_e'-\mathcal M_e)}{z^2}.~\label{eq:KLV-flat-factorization}
\end{align}
The contribution proportional to the renormalizable charged-lepton Yukawa coupling cancels for $\mathcal M_e\propto z$.

For the dimension-six Yukawa contributions, write $\mathcal M_f=m_fw+c_fw^3$, with
\begin{align}
    m_f=\frac{v}{\sqrt2}Y_f,\qquad c_f=-\frac{v^3}{2\sqrt2}C_{fH},~\label{eq:SMEFT-N-Me-embedding-leHD}
\end{align}
where $m_x,c_x$ denote the corresponding species blocks. The flat-metric kernel is $\mathcal K_{LV}^{\rm flat}=2n_5c_e w^3$ by Eq.~\eqref{eq:KLV-flat-factorization}.
Keeping the dimension-six deformation in Eq.~\eqref{eq:SMEFT-radial-embedding} and expanding to first order in $C_{H\Box}$ and $C_{HD}$ gives
\begin{align}
    \mathcal K_{LV} = w^3\left[ 2n_5c_e -2n_5m_ev^2C_{H\Box} +\frac32n_5m_ev^2C_{HD} \right] +\cdots .
\end{align}
Substituting the matching coefficients into $\dot C_{LV}=-i\mathcal K_{LV}/v^2$ gives Eq.~\eqref{eq:KLV-SMEFT-d7}.

The dimension-seven operator
\begin{align}
    \mathcal O_{\ell eHD}^{pr} = \epsilon_{mn}\epsilon_{kl} \big[(L_{Lp}^m)^T C\gamma_\mu e_{Rr}\big]H^nH^k\,iD^\mu H^l
\end{align}
is related to the HEFT operator by
\begin{align}
    \mathcal O_{\ell eHD}^{pr} = -\frac{i v^3w^3}{2\sqrt2}\,\mathcal O_{LV}^{pr}, \qquad i w^3\mathcal O_{LV}^{pr} = -\frac{2\sqrt2}{v^3}\mathcal O_{\ell eHD}^{pr}.~\label{eq:OleHD-polar-map}
\end{align}
This identity gives Eq.~\eqref{eq:CleHD-RGE-SMEFT} without further EOM reduction.

\subsubsection{Nonderivative Majorana operators~\label{app:SMEFT-dim7-nonderivative}}
\paragraph{Scalar kinetic and potential sources.}
With one dimension-six scalar insertion, we need the part of $\Gamma_{\mathcal N}^{\rm red}$ linear in $C_5$ and the part of $\Gamma_\perp^{\rm red}$ independent of $C_5$. From Eqs.~\eqref{eq:dot-N-complete} and \eqref{eq:gauge-EOM-metric-residues}, we obtain
\begin{align}
    \Gamma_{\mathcal N}^{\rm red}&\supset 4m^2n_5w^2(6C_{H\Box}-C_{HD}) \nonumber \\
    &\quad+v^2n_5w^4\left[-6C_H+(48\lambda+3g^2+g'^2)C_{H\Box}\right. \nonumber \\
    &\qquad\left.+\left(-10\lambda-\frac14g^2+\frac14g'^2\right)C_{HD}\right], \nonumber \\
    \Gamma_\perp^{\rm red}&\supset 12m^2w^2 C_{H\Box} \nonumber \\
    &\quad+v^2w^4\left[\left(20\lambda+\frac{19}{3}g^2+g'^2\right)C_{H\Box}\right. \nonumber \\
    &\qquad\left.+\left(-2\lambda-\frac74g^2+\frac74g'^2\right)C_{HD}\right].
\end{align}
Using $\mathcal N'/F_\perp'=n_5$ for the Weinberg insertion in Eq.~\eqref{eq:fixed-radius-N}, the $w^4$ terms give Eq.~\eqref{eq:ClH-direct-SMEFT}, while the $w^2$ terms give $4m^2(3C_{H\Box}-C_{HD})n_5w^2$. A single dimension-seven Majorana insertion gives the additional term $16m^2 n_7 w^2/v^2$ from the potential-dependent mass derivatives in Eq.~\eqref{eq:dot-N-complete}. Converting their sum with Eq.~\eqref{eq:n5-C5-map} gives Eq.~\eqref{eq:C5-fixed-radius-subleading}.

\paragraph{Dimension-six Yukawa sources.}
With the dimension-six Yukawa-like interactions, the local mass products in Eq.~\eqref{eq:dot-N-complete} and the integral of $(\mathcal M_e\mathcal M_e'^\dagger-\mathcal M_e'\mathcal M_e^\dagger)/F_\perp$ give, respectively, the contributions
\begin{align}
    \frac34 C_5^\dagger(C_{eH}Y_e^\dagger+Y_eC_{eH}^\dagger)+\text{transp.},\qquad \frac14 C_5^\dagger(C_{eH}Y_e^\dagger-Y_eC_{eH}^\dagger)+\text{transp.}
\end{align}
to $\dot C_{\ell H}^{(S)}$. The trace contribution follows from the Dirac mass trace in $\Gamma_\perp^{\rm red}$ and the $H_c/F_\parallel$ integral in the Majorana RGE. The former gives the trace of the Hermitian sum of the Yukawa products, with a coefficient $-C_5^*$; the latter gives the trace of their difference weighted by $2T^3$. Their sum is
\begin{align}
    -2C_5^*\operatorname{tr}_f(C_{eH}Y_e^\dagger+3C_{dH}Y_d^\dagger+3Y_uC_{uH}^\dagger).
\end{align}
Combining the trace and matrix contributions, we obtain Eq.~\eqref{eq:ClH-fH-HEFT-closed} at order $w^4$.

\subsection{Dimension-seven four-fermion operators~\label{sec:SMEFT-five-open-closure}}
The $\psi^4H$ coefficients in Eqs.~\eqref{eq:semileptonic-source-restricted-closed} and \eqref{eq:eellllH-source-restricted-closed} receive direct contributions from Table~\ref{tab:LNV-fourfermion-RGE}, Higgs-EOM contributions from Eq.~\eqref{eq:HEFT-derivative-EOM-full} and an additional mixed-flavor term from the fermionic EOM.

In the conventions of Ref.~\cite{Zhang:2023kvw}, the operator structures are
\begin{align*}
    \mathcal O_{\bar q u\ell\ell H}^{prst}&=\epsilon_{mn}(\bar Q_{Lp}^k u_{Rr})(L_{Ls}^{kT}C L_{Lt}^m)H^n, \\
    \mathcal O_{\bar d\ell q\ell H1}^{prst}&=\epsilon_{mn}\epsilon_{kl}(\bar d_{Rp}L_{Lr}^m)(Q_{Ls}^{nT}C L_{Lt}^k)H^l, \\
    \mathcal O_{\bar d\ell q\ell H2}^{prst}&=\epsilon_{mk}\epsilon_{nl}(\bar d_{Rp}L_{Lr}^m)(Q_{Ls}^{nT}C L_{Lt}^k)H^l, \\
    \mathcal O_{\bar e\ell\ell\ell H}^{prst}&=\epsilon_{mn}\epsilon_{kl}(\bar e_{Rp}L_{Lr}^m)(L_{Ls}^{nT}C L_{Lt}^k)H^l,
\end{align*}
where the color indices are contracted between the two quark fields. The superscripts $(S)$, $(A)$ and $(M)$ of the last operator denote the symmetric, antisymmetric and mixed flavor representations of Ref.~\cite{Zhang:2023kvw}.

\paragraph{Dimension-six Yukawa sources.}
Using the flat metric and the mass functions in Eq.~\eqref{eq:SMEFT-N-Me-embedding-leHD}, the HEFT four-fermion kernels give
\begin{align}
    \mathbb X_{LR,e}=0, \qquad \mathbb X_{RL,e}=16w\, n_5\otimes c_e^\dagger, \qquad \mathbb Y_{RL,e}=-8w\, n_5\otimes c_e^\dagger,~\label{eq:flat-leptonic-CeH-kernels}
\end{align}
and in the quark sector,
\begin{align}
    \begin{array}{lll}
    \mathbb X_{LR,u}=16w\, n_5\otimes c_u, & \mathbb X_{LR,d}=0, & \mathbb Y_{LR,u}=8w\, n_5\otimes c_u,\\[2mm]
    \mathbb X_{RL,u}=0, & \mathbb X_{RL,d}=16w\, n_5\otimes c_d^\dagger, & \mathbb Y_{RL,d}=-8w\, n_5\otimes c_d^\dagger.
    \end{array}~\label{eq:flat-semileptonic-CfH-kernels}
\end{align}
In the order $(S,1),(S,T),(\epsilon T)$, the up-sector beta functions are all $-4w(n_5\otimes c_u)/v^4$, while the down-sector ones are $4w(n_5\otimes c_d^\dagger)/v^4$ times $(-,+,+)$. The up-sector map is given in Eq.~\eqref{eq:up-HEFT-SMEFT-polar-map}; the down-sector map is
\begin{align}
    -{\mathcal O_{SQ,RL}^{S,1}}^{\alpha\beta\gamma\lambda} +{\mathcal O_{SQ,RL}^{S,T}}^{\alpha\beta\gamma\lambda} +{\mathcal O_{SQ,RL}^{\epsilon T}}^{\alpha\beta\gamma\lambda} \longrightarrow \frac{\sqrt2}{vw} \left( 4\mathcal O_{\bar d\ell q\ell H1}^{\gamma\alpha\lambda\beta} -2\mathcal O_{\bar d\ell q\ell H2}^{\gamma\alpha\lambda\beta} \right).~\label{eq:down-HEFT-SMEFT-polar-map}
\end{align}
For the purely leptonic class, the reduction in Appendix~\ref{app:LNV-tensors} gives the direct source in the HEFT basis,
\begin{align*}
    \left.\dot C_{L^3\bar L,2}^{prst}\right|_{C_{eH}}&=-\frac{4w}{v^4}\left[(n_5\otimes c_e^\dagger)^{prst}+(n_5\otimes c_e^\dagger)^{ptsr}+(n_5\otimes c_e^\dagger)^{rtsp}\right], \\
    \left.\dot C_{L^3\bar L,3}^{prst}\right|_{C_{eH}}&=-\frac{4w}{v^4}\left[(n_5\otimes c_e^\dagger)^{ptsr}-(n_5\otimes c_e^\dagger)^{rtsp}\right].
\end{align*}
The $L^3\bar L,1$ source vanishes. Projecting onto the flavor representations of Ref.~\cite{Zhang:2023kvw} gives the $C_{eH}^\dagger$ terms in Eq.~\eqref{eq:eellllH-source-restricted-closed}, with no antisymmetric contribution.

\paragraph{Scalar kinetic sources.}
Expanding the same four-fermion tensors to first order in the dimension-six metric deformation gives
\begin{align}
    \mathbb X_{LR,u}&\supset-4v^2w C_{HD}\,n_5\otimes m_u,& \mathbb Y_{LR,u}&\supset-2v^2w C_{HD}\,n_5\otimes m_u, \nonumber \\
    \mathbb X_{RL,x}&\supset-4v^2w C_{HD}\,n_5\otimes m_x^\dagger,& \mathbb Y_{RL,x}&\supset 2v^2w C_{HD}\,n_5\otimes m_x^\dagger,\qquad x=d,e.
\end{align}
The other $\mathbb X$ tensors vanish. Equivalently, we can obtain the metric contributions from Eqs.~\eqref{eq:flat-leptonic-CeH-kernels} and \eqref{eq:flat-semileptonic-CfH-kernels} by $c_x\to-v^2 C_{HD}m_x/4$. Inserting these tensors into Table~\ref{tab:LNV-fourfermion-RGE} gives a contribution to the structure $(C_5^*)_{pr}B_{mn}^{pr}(\epsilon H)^m(\epsilon J_Y)^n$ with beta-function coefficient $-C_{HD}$. The Higgs EOM in Eq.~\eqref{eq:HEFT-derivative-EOM-full} adds $C_{HD}+2C_{H\Box}$, so the $C_{HD}$ terms cancel. The combined contribution is
\begin{align}
    2C_{H\Box}(C_5^*)_{pr}B_{mn}^{pr}(\epsilon H)^m(\epsilon J_Y)^n+\mathrm{h.c.}~\label{eq:SMEFT-net-scalar-4F}
\end{align}

\paragraph{Fermionic EOM contribution.}
For the additional mixed-flavor term, we use the counterterm for the redundant SMEFT derivative operator from Ref.~\cite{Zhang:2023kvw},
\begin{align}
    \delta G_{\ell HD3}^{(S)}=\frac{1}{16\pi^2\varepsilon}C_5^\dagger C_{H\Box},~\label{eq:lHD3-CHBox-source}
\end{align}
where $\delta G_{\ell HD3}^{(S)}$ includes the loop factor. Combining the fermionic EOM reduction of Ref.~\cite{Zhang:2023kvw} with our direct and Higgs-EOM contributions gives Eqs.~\eqref{eq:semileptonic-source-restricted-closed} and \eqref{eq:eellllH-source-restricted-closed}. An independent HEFT derivation of the additional mixed-flavor term remains outstanding.

\subsection{Dimension-ten four-lepton LNV operators~\label{app:dim10-source}}
To obtain the direct contribution in Eq.~\eqref{eq:dim10-metric-source}, we substitute the scalar metric through dimension eight into Eq.~\eqref{eq:beta-L4}, without the additional Higgs-EOM reduction discussed in Sec.~\ref{sec:SMEFT-limit}. At fixed scale, $d\eta/dw=\sqrt{A(w)}$, $F_\perp=w^2$, and $F_\parallel=w^2 B(w)$, with $A(w)=1+a w^2+c w^4$ and $B(w)=1+b w^2+d w^4$. The metric-expansion coefficients are
\begin{align}
    a&=v^2(-2C_{H\Box}+C_{HD}/2), & b&=v^2 C_{HD}/2, \nonumber \\
    c&=v^4(C_{8a}+C_{8b}/4), & d&=v^4 C_{8b}/4,
\end{align}
where we use Eq.~\eqref{eq:dim8-metric-convention}, with no additional independent Higgs kinetic operator. Writing $\mathcal N=n_5w^2+n_7w^4+n_9w^6+\cdots$ as in Eq.~\eqref{eq:higher-majorana-tower}, we use $\partial_\eta=A^{-1/2}\partial_w$ in Eq.~\eqref{eq:Majorana-Hessian-components}. The mass derivatives become
\begin{align}
    \mathcal N''&=\frac{\mathcal N_{ww}}{A}-\frac{A_w\mathcal N_w}{2A^2}, & \mathcal D_\perp^{\mathcal N}&=\frac{\mathcal N_w}{wA}-\frac{2\mathcal N}{w^2}, \nonumber \\
    \mathcal D_\parallel^{\mathcal N}&=\left(\frac1w+\frac{B_w}{2B}\right)\frac{\mathcal N_w}{A}-\frac{4\mathcal N}{w^2 B}, & \mathcal T_\parallel^{\mathcal N}&=\frac1{\sqrt A}\frac{d}{dw}\frac{\mathcal N}{w\sqrt B},
\end{align}
where subscripts $w$ and $ww$ denote first and second derivatives with respect to $w$. Inserting these derivatives into $\mathbb K$ in Eq.~\eqref{eq:DL4-tensor-main}, we obtain, through order $\Lambda^{-6}$,
\begin{align}
    \frac{\mathbb K}{w^4}=&80 n_7\otimes n_7+16(n_5\otimes n_9+n_9\otimes n_5) \nonumber \\
    &+(-56a+40b)(n_5\otimes n_7+n_7\otimes n_5) \nonumber \\
    &+(36a^2-40ab+12b^2-8c+8d)n_5\otimes n_5+\mathcal O(\Lambda^{-8}).~\label{eq:dim10-K-expansion}
\end{align}
The terms of order $\Lambda^{-2}$ and $\Lambda^{-4}$ cancel before flavor projection. The first line reproduces the flat-metric source, while the remaining terms give the direct metric contribution. Since $(\mathcal O_5^\dagger)^{pr}(\mathcal O_5^\dagger)^{st}=v^4w^4\mathcal O_{L^4}^{prst}/4$, the conversion at $C_{10}=0$ is
\begin{align*}
    \left.\dot C_{10}\right|_{\rm dir}=-\frac{\mathbb P_{22}\mathbb K}{2v^8w^4},
\end{align*}
where the conversion factor gives no running contribution. Substituting $n_5=-v^2C_5^*/2$, $n_7=-v^4C_7/2$ and $n_9=-v^6C_9/4$ gives Eqs.~\eqref{eq:dim10-flat-source} and \eqref{eq:dim10-metric-source}.

\bibliography{references}

\end{document}